\documentclass[3p]{elsarticle}

\usepackage[utf8]{inputenc}
\usepackage{xcolor}
\usepackage{xspace}
\usepackage{hyperref}
\usepackage{verbatim}
\usepackage{amsmath, amssymb, amsthm, mathtools}
\usepackage[algoruled, linesnumbered, vlined]{algorithm2e}
\usepackage{enumitem}
\usepackage{subcaption}
\usepackage{aligned-overset}

\DontPrintSemicolon
\SetNoFillComment

\newcommand{\leqphantom}{\mkern\thickmuskip\phantom{\leq}\mkern\thickmuskip}

\newcommand{\R}{\mathbb{R}}
\newcommand{\N}{\mathbb{N}}
\newcommand{\C}{\mathbb{C}}
\newcommand{\Sph}{\mathbb{S}}

\newcommand{\LO}[1]{\mathcal{O}\left(#1\right)}
\newcommand{\Norm}[1]{\left\lVert#1\right\rVert}
\newcommand{\Vector}[1]{\mathbf{#1}} %
\newcommand{\Op}[1]{\mathbf{#1}} %
\newcommand{\Diff}[1]{\ \textup{\textrm{d}}#1}
\DeclareMathOperator*{\esssup}{ess\,sup}

\newcommand{\eqnlab}[1]{\label{eqn:#1}}
\newcommand{\eqnref}[1]{\eqref{eqn:#1}}

\newcommand{\defnlab}[1]{\label{defn:#1}}
\newcommand{\defnref}[1]{Definition~\ref{defn:#1}}
\newcommand{\remlab}[1]{\label{rem:#1}}
\newcommand{\remref}[1]{Remark~\ref{rem:#1}}
\newcommand{\lemlab}[1]{\label{lem:#1}}
\newcommand{\lemref}[1]{Lemma~\ref{lem:#1}}
\newcommand{\thmlab}[1]{\label{thm:#1}}
\newcommand{\corrlab}[1]{\label{cor:#1}}
\newcommand{\corrref}[1]{Corollary~\ref{cor:#1}}
\newcommand{\thmref}[1]{Theorem~\ref{thm:#1}}
\newcommand{\seclab}[1]{\label{sec:#1}} %
\newcommand{\secref}[1]{\S~\ref{sec:#1}}
\newcommand{\figlab}[1]{\label{fig:#1}}
\newcommand{\figref}[1]{Figure~\ref{fig:#1}}
\newcommand{\alglab}[1]{\label{alg:#1}}
\newcommand{\algref}[1]{Algorithm~\ref{alg:#1}}

\newtheorem{thm}{Theorem}[section]
\newtheorem{lem}[thm]{Lemma}
\newtheorem{rem}[thm]{Remark}
\newtheorem{cor}[thm]{Corollary}
\newtheorem{defn}[thm]{Definition}

\begin{document}

    \begin{frontmatter}
         \title{A $N\log^2 N$ Radiosity Method for Global Illumination\\
                with Provably Convergent Negative-Light Occlusion}

        \author[1]{Tim Griesbach}
        \corref{cor1}
        \ead{tim.griesbach@uni-bonn.de}

        \author[1]{Carsten Burstedde}
        \ead{burstedde@ins.uni-bonn.de}

        \affiliation[1]{organization={Institute for Numerical Simulation,\ %
                     University of Bonn},%
                     city={Bonn},%
                     postcode={53115},%
                     state={North Rhine-Westphalia},%
                     country={Germany}}

        \cortext[cor1]{Corresponding author.}

        \begin{abstract}
            The radiosity equation describes an energy equilibrium of radiative
            exchange between diffuse surfaces in closed scenes.
            It has various applications, such as visualization and radiative
            heat transfer.
            We present two new deterministic methods of increasing efficiency
            for solving the radiosity equation.
            One key feature of both is error-tunable occlusion approximation.
            They rely on occlusion by negative light.
            Our new formulation provides this occlusion as explicit geometric
            representation.
            The methods share an occlusion-free pass employing a tailored fast
            multipole method (FMM) and adaptive cross approximation.
            Omitting the occlusion enables a higher compression.
            The initial method extracts a low-rank sparsity pattern from
            this pass.
            A top-down search of the FMM octree then finds the matching
            low-rank shadow regions.
            This results in an $\LO{N^{3/2}\log^2 N}$ method.
            For the improved method, we establish a deterministic quantitative
            error bound for the QMC integration of the negative-light transport
            from an admissible source to a target.
            Consequently, our improved method achieves provable mesh-uniform
            point-wise convergence of the negative-light occlusion,
            assuming reasonable regularity of the mesh and geometry.
            Moreover, the method reduces the runtime further to $\LO{N \log^2
            N}$.
            We test both methods extensively on scenes with occlusion.
            On scenes with analytical solutions, we quantify the
            error against them, including for approximate scene geometry.
            On complex scenes, we record the runtime and work counts.
            All measurements align with our predictions.
        \end{abstract}

        \begin{keyword}
            radiosity, hierarchical low-rank approximation,
            fast multipole method, quasi-Monte Carlo, implicit occlusion,
            global illumination, visualization
        \end{keyword}
    \end{frontmatter}

    \biboptions{sort&compress}
    \bibliographystyle{elsarticle-num}

    \section{Introduction}

    The radiosity equation describes an energy equilibrium through pairwise
    radiation exchange in a closed scene with diffuse surfaces.
    Consequently, it provides a way to compute viewpoint-independent global
    illumination, i.e.\ indirect light that results from multiple bounces.
    Solving the radiosity equation efficiently enables a variety of
    applications, such as visualization \cite{GoralTorranceGreenbergEtAl84},
    radiative heat transfer
    \cite{Voigt04, BohecLemonnierSaury23},
    planetary-thermal modeling \cite{HelbigLoeweLehning09,
    PotterBertoneSchoerghoferEtAl23}, and free-molecular flow \cite{Araki20}.
    The main challenge lies in the occlusion term of the integrand, which
    introduces non-locality and a loss of regularity.
    We apply our method to visualization, but our theory
    as well as the algorithms are not limited to this particular purpose.

    In this work, we present a new reformulation of the radiosity equation in
    which the occlusion is isolated into a separate operator that depends
    explicitly on the shadow geometry.
    This reformulation is the key to two increasingly efficient methods for
    solving the radiosity equation.
    Both rely on a hierarchical low-rank approximation of the occlusion-free
    radiosity transport employing a tailored fast multipole method (FMM)
    \cite{GreengardRokhlin87}, developed in this work, as well as adaptive
    cross approximation (ACA) \cite{Bebendorf00}.
    Omitting the occlusion term yields higher compression because
    the transport becomes more regular.
    This compression comes with a runtime and memory footprint of
    $\LO{N \log N}$ for $N$ being the number of input surfaces.
    Occlusion is then restored by adding a negative-light term that compensates
    for the omitted occlusion \cite{Pellegrini99}.
    This compensation is computed using the same low-rank structure
    employed in the occlusion-free pass.

    The initial method exploits our explicit geometric formulation of
    occlusion to generate a low-rank sparsity pattern from the occlusion-free
    pass.
    This sparsity pattern is then applied via a top-down search of the FMM
    octree for matching low-rank shadow regions and applying target
    clustering to the search matches.
    Resolving the sparsity pattern means to resolve the shadow boundaries, and
    costs $\LO{N^{1/2}}$ for each of the $\LO{N \log N}$ low-rank geometric
    objects.
    Thus, the overall runtime, including additional tree-traversal work,
    is $\LO{N^{3/2} \log^2 N}$, which is close to the
    optimum of $\LO{N^{3/2}}$, which \cite{AtkinsonChien06} argues for methods
    that explicitly resolve shadow boundaries.

    The improved method is faster by a factor of $N^{1/2}$ by using
    quasi-Monte Carlo integration (QMC) \cite{Niederreiter92} to compute the
    occlusion compensation.
    Our reformulation again provides the key ingredient,
    this time serving as the theoretical basis to prove convergence of QMC
    for the considered integrand.
    The proof exploits the explicit geometric terms in our reformulation.
    Moreover, the QMC convergence result holds independently of the particular
    low-rank approach we employ, or even of using our reformulation in the
    method.
    It applies to any scene that satisfies reasonable geometric and mesh
    regularity assumptions.

    \subsection{Contributions}
    The main contributions of our paper are listed below.
    \begin{itemize}
        \item A \textbf{new reformulation of the radiosity equation} with
        occlusion by negative light that comes with an explicit geometric
        representation of the occlusion.
        \item A new low-rank approximation of the occlusion-free transport
        incorporating the back-face culling
        enabling an \textbf{$\LO{N \log N}$ low-rank geometric representation of
        the occlusion} as sparsity pattern.
        \item An \textbf{$\LO{N^{3/2} \log^2 N}$ shadow boundary
        resolving radiosity
        solver} using the low-rank sparsity pattern, and with tunable accuracy
        for the geometric shadow approximation.
        \item A \textbf{deterministic quantitative error bound for QMC
        integration of occlusion/visibility} independent of mesh refinement
        for a reasonable geometric and mesh regularity.
        \item An \textbf{$\LO{N \log^2 N}$ radiosity solver with provable
        deterministic point-wise visibility convergence} employing hierarchical
        low-rank approximation and QMC.
    \end{itemize}

     In particular, we provide numerical evidence for all contributions, which
     exactly match the predictions.

    \subsection{Related work}
    Regarding our new reformulation, \cite{Pellegrini99} is the closest prior
    work since it introduces the idea of realizing implicit occlusion by
    negative light.
    It reformulates the rendering equation into a single equation that
    accounts for occlusion through a modified bidirectional
    reflectance distribution function (BRDF).
    The paper provides neither an implementation nor a solver.

    The authors of \cite{DachsbacherStammingerDrettakisEtAl07}, who cite
    \cite{Pellegrini99}, introduce the
    directional quantity antiradiance and provide a hierarchical solver
    supporting additional non-diffuse surfaces.
    Antiradiance serves a similar role to our \emph{antiradiosity} as
    compensation quantity, but it is computed iteratively,
    whereas our antiradiosity is computed by explicit evaluation.
    Their hierarchical solver uses an iteration whose convergence is not
    guaranteed and initializes direct illumination including the shadows,
    computed outside of the method using shadow maps.
    Moreover, the hierarchical aggregation does not prevent excessive creation
    of links, i.e.\ light exchange, motivating heuristic link pruning
    \cite{MuecklDachsbacher11}.
    In contrast our method includes the direct light, and its uncompressed
    iterations coincide with the classical radiosity method, while our low-rank
    compression provides complexity bounds, and a deterministic point-wise
    error bound for the QMC-based occlusion approximation, and alternatively an
    error-tunable frustum-based shadow approximation.

    In computer graphics, the hierarchical $\LO{N \log N}$ radiosity
    method \cite{HanrahanSalzmanAupperle91} assumes a small number of coarse
    input polygons on which its runtime is quadratic.
    The visibility is solved by casting a fixed number of stochastic rays
    without any guarantee on accuracy.
    The authors of \cite{SmitsArvoGreenberg94, Sillion95,
    ChristensenLischinskiStollnitzEtAl97, WillmottHeckbertGarland99} overcome
    the issue of coarse input polygons by clustering the input surfaces, which
    removes the quadratic step but the visibility remains uncontrolled by
    accuracy.
    \cite{SillionDrettakis95} tunes visibility by a shadow feature size,
    replacing clustered surfaces with an extinction coefficient assuming
    isotropic clusters of small objects.
    This means they tune which shadows are resolved but not the visibility
    error.
    In contrast, the visibility/occlusion parameter of our shadow boundary
    resolving solver handles the occlusion geometrically with tunable
    parameters, and alternatively our QMC-based method controls a deterministic
    mesh-uniform error bound.

    The work in \cite{KarapurkarGoelChandran04} applies FMM to the
    occlusion-free radiosity transport, while visibility is resolved
    for pairs of octree nodes using ray casting, leading to a runtime in
    $\LO{N^2 \log N}$.
    They introduce a quadrature-based discretization with exact accumulation of
    discrete surface normals, and use spherical harmonics for their multipole
    expansion.
    We use a similar discretization, but develop a new plug-in approach such
    that any multipole expansion applicable to the kernel $1/r^4$ can be
    employed.
    Our exact treatment of the normals is also more compact as we
    reduce the embedded source dimension from $16$ to $15$, and from $19$ to
    $6$ on the target side.
    Finally, we apply our plug-in approach to solve our new antiradiosity
    formulation, which even for the occlusion-free part differs from their
    setup, since they handle back-face culling by explicit visibility
    computations, while we employ ACA for these light exchanges.

    In a theoretical and experimental study \cite{AtkinsonChien06}, the
    authors apply clustering to the occlusion-free radiosity transport,
    while they assume the occlusion information, including back facing, as
    input.
    They argue that for a quasi-uniform mesh even a simple shadow line
    crosses $\LO{N^{1/2}}$ leaves and thus deduce a lower bound
    of $\LO{N^{3/2}}$ for fast matrix-vector methods that resolve the shadow
    boundary.
    Our frustum-based method matches this count up to logarithmic factors,
    while our method also includes the visibility computations.
    Our QMC-based method achieves linear order $\LO{N \log^2 N}$.

    \cite{Kaehler07} introduces an $\mathcal{H}^2$-wavelet radiosity method,
    which constructs the system matrix in $\LO{N^{3/2}}$ runtime, resulting in
    a compressed matrix of $\LO{N \log^2 N}$ non-zero entries,
    where both require assumptions on the concrete partial visibility
    configurations that can appear.
    In contrast to our method, their method does not include visibility
    computations but assumes an exact oracle.

    The most recent work, which also has a similar scope is
    \cite{PotterBertoneSchoerghoferEtAl23}.
    The authors introduce a hierarchical low-rank approximation for the
    occluded radiosity system, where the accuracy of this compression is
    tunable.
    However, the construction of their compressed matrix requires $\LO{N^2}$
    runtime and its application is only empirically $\LO{N}$ for moderate
    accuracies, while this linear scaling is observed to degrade to
    $\LO{N^2}$ for higher accuracies.
    By our reformulation, our method avoids the quadratic pairwise visibility
    check.
    Moreover, increasing the accuracy of the occlusion approximation does not
    change the asymptotic runtime in either of our methods.
    For the QMC-based method it only increases the runtime constant and for the
    frustum-based method it only delays the start of the asymptotic regime to
    finer meshes.

    Regarding QMC for the radiosity equation,
    \cite{Keller97, Keller96} employ quasi-random walks, i.e.\ low-discrepancy
    points used for a particle simulation of light paths, whose dimension grows
    with each reflection. Both papers do not provide an error bound in presence
    of occlusion.
    In contrast, we apply QMC to the two-dimensional occlusion integral for
    which we prove a deterministic mesh-uniform error bound.
    This bound applies to direct lighting in \cite{Keller97}, which is
    gathered from virtual point lights.
    Another related work is \cite{Szirmay-KalosForisNeumannEtAl97}, which
    applies QMC to radiosity
    with an error bound but at the price that the visibility must be considered
    separately and integrated exactly before QMC can be applied, whereas our
    QMC-based method gives a mesh-uniform error bound, where QMC samples the
    visibility itself.

    One may summarize that our result is an $\LO{N \log^2 N}$ method
    with a provably tunable occlusion error realized by various conceptual
    innovations.

    \subsection{Problem statement}
    \seclab{radiosity}
    The concrete physical model that we consider to compute global
    illumination is the radiosity
    equation~\cite{GoralTorranceGreenbergEtAl84} that follows from the
    rendering
    equation~\cite{Kajiya86} by assuming Lambertian, i.e.\ diffuse, surfaces.
    The radiosity equation is a Fredholm integral equation of the second kind
    that describes a radiative power balance in a closed scene, i.e.\ in
    the context of global illumination no
    light leaves the scene.
    For such a disjoint union $S =
    \cup_{i=1}^N X_i \subset \R^3$ of smooth surfaces $X_i$
    with a well-defined outside, the radiosity equation for $x \in S$ is
    \begin{equation}
        B(x) = B_e(x) + \rho(x) \int_{S}
        B(y) V(x,y)
        \underbrace{\frac{\cos({\measuredangle(\Vector{n}(x),y-x))
                    \cos({\measuredangle(\Vector{n}(y),x-y}}))}{\pi\Norm{x-y}^2}}_{\eqqcolon
            k(x,y)} \Diff{\mathcal{S}(y)},
        \eqnlab{radiosity}
    \end{equation}
     where $B(x)$ is the radiosity $\left(\frac{W}{m^2}\right)$,
     $B_e(x)$ the
    emittance, $\rho(x)\in\R_{\geq 0}$ the reflectance factor and
    $\Vector{n}(x)$ the surface normal in point $x\in S$, while
    $V(x,y)\in\{0,1\}$
    is the
    mutual
    visibility of the points $x,y$. The visibility function requires casting
    a ray between $x$ and $y$ called $r_\Omega(x,y) \coloneqq \{(1-\lambda) x +
    \lambda
    y \colon \lambda\in \Omega\}$ and is defined as
    \begin{equation}
        V(x,y) \coloneqq \begin{cases}
            1, \quad\text{if}\ r_{(0,1)}(x,y) \cap S = \emptyset,
            \langle \Vector{n}(x),y-x\rangle > 0,
            \langle \Vector{n}(y),x-y\rangle > 0,\\
            0, \quad\text{otherwise}.
        \end{cases}
        \eqnlab{visibility}
    \end{equation}
    This means that the radiosity equation has a discontinuous integrand and its
    discontinuities depend on the entire scene $S$.
    Hence, taming the non-local visibility features is a major mathematical
    and algorithmic
    challenge for solving the radiosity equation.
    More information on the radiosity equation and its physical meaning can be
    found in \cite{CohenWallace93, DutreKavitaBekaertEtAl06}.

    In the remainder of this paper, we use the operator formulation of the
    radiosity equation
    given by
    \begin{equation}
        B = B_e + \Op{R} \Op{K} B \quad \text{with} \quad
        (\Op{K}f)(x) \coloneqq \int_{S} f(y)\,V(x,y)\,k(x,y)
        \Diff{\mathcal{S}(y)},\
        (\Op{R}f)(x) \coloneqq \rho(x)\,f(x),
        \eqnlab{op_formu}
    \end{equation}
    which is equivalent to
    \begin{equation}
        (\Op{Id}- \Op{R}\Op{K})B = B_e
        \eqnlab{radiosity_op}
    \end{equation}
    for the identity $\Op{Id}$, which is, as well as $\Op{R}$ and
    $\Op{K}$, in the space of linear and bounded operators on $L^\infty(S)$.

    \section{Implicit Occlusion by Antiradiosity} %

    In this section, we introduce a new reformulation of the radiosity equation
    employing implicit occlusion.
    Our formulation builds on an approach in
    \cite{Pellegrini99}, where the author proposes a reformulation of the
    rendering equation that considers the light exchange without occlusion and
    then compensates for the introduced error by emitting light on the back
    face of
    surfaces.
    In \cite{Pellegrini99}, this is
    mathematically realized by introducing a modified BRDF.
    Thus, occlusion-free and occluded transport are part of one integral
    equation.
    Our approach differs in computing an occlusion-free solution first,
    and then compensating for the error by a
    second quantity based on emitting light on the surfaces' back faces
    called \emph{antiradiosity}.
    The solution of the second, occluded pass uses data retrieved from
    the first occlusion-free pass.
    We do this for each step of an iterative scheme.
    The numerical idea behind this formulation is that we can solve not only the
    occlusion-free case using a hierarchical low-rank approximation, like an
    FMM-type method, but
    exploit this
    low-rank structure for the occlusion part as well.

    \subsection{Analytical formulation}
    \seclab{analy_formu}
    For our reformulation we start by iteratively solving the radiosity
    equation. To this end, we use that $\Norm{\Op{K}} =1$ for a closed scene as
    introduced in \secref{radiosity}, cf.~\cite{AtkinsonChien06}.
    If $\Norm{\rho}_\infty < 1$, we obtain $\Norm{\Op{R}\Op{K}} < 1$ and hence
    we can express the solution of \eqnref{radiosity_op} using a Neumann series
    \begin{equation}
        B = (\Op{Id}- \Op{R}\Op{K})^{-1}B_e =
        \left(\sum_{i=0}^{\infty} (\Op{R}\Op{K})^i\right)
        B_e.
        \eqnlab{neumann}
    \end{equation}
    The assumption on the reflectance factors is physically sensible since
    there are no real-world physical surfaces that reflect incoming light
    entirely. $\Norm{\Op{K}} = 1$ can be physically interpreted as well since
    the transport operator in a closed scene should neither lose nor create
    light.
    The Neumann series form of the solution gives
    us the iterative solution method
    \begin{equation}
        B_{\mathrm{occ}}^{(k+1)} = B_e +
        \Op{R}\Op{K}B_{\mathrm{occ}}^{(k)},\quad
        B_{\mathrm{occ}}^{(0)} = B_e
        \quad\Longrightarrow\quad
        B_{\mathrm{occ}}^{(k+1)} - B_{\mathrm{occ}}^{(k)} = (\Op{R}\Op{K})^{k+1}
        B_e,
        \eqnlab{iter}
    \end{equation}
    where the convergence speed increases for smaller $\Norm{\rho}_\infty$.
    Physically speaking the iterations in \eqnref{iter} are just
    light bounces in the scene until all light is absorbed.

    Now our idea is to replace the occluded transport operator $\Op K$ by an
    occlusion-free transport operator $\Op K_\mathrm{free}$ and then compute
    and correct the occlusion error for each iteration.
    The occlusion-free radiosity
    transport operator
    is obtained by replacing $V(x,y)$ in \eqnref{radiosity} by the indicator
    function that ensure $x$ and $y$ face each
    other, namely
    \begin{equation}
        H(x,y) \coloneqq
        \begin{cases}
            1, \quad \text{if}\ \langle\Vector{n}(x),y-x\rangle > 0\
            \text{and}\  \langle \Vector{n}(y),x-y\rangle > 0,\\
            0, \quad \text{otherwise}.
        \end{cases}
        \eqnlab{faces}
    \end{equation}
    The indicator function is necessary to ensure that the kernel
    function $k$ does not attain negative values.
    Thus, the occlusion-free pass becomes
    \begin{equation}
        B^{(k+1)} = B_e + \Op{R} \Op{K}_\mathrm{free} B_{\mathrm{occ}}^{(k)},
        \eqnlab{radiosity_free}
    \end{equation}
    where we need to compute and subtract the occlusion error $B^{(k+1)} -
    B_\mathrm{occ}^{(k+1)} $ afterwards.
    This correction must take place after each iteration to ensure the
    convergence of the iterative method.
    The crucial step is to formulate a numerically tractable second equation
    that
    describes
    the error by ignoring the occlusion, i.e.\ the shadows.
    Two major requirements for the second equation are that (a) it must depend on
    the current occlusion-free iterate and (b) it must respect that occlusion
    is a directional phenomenon.

    Our idea is to emit a compensating quantity at the surfaces' back faces as
    in \cite{Pellegrini99}, but without computing a directional
    quantity since radiosity is non-directional as well.
    However, we cannot remove the directionality completely since a given
    source would cast shadows on its entire half space.
    Hence, we
    need to restrict the half space to the region where a certain surface
    blocks light.
    This is just the shadow region for a
    certain pair of source and blocker surfaces.
    The shadow region only exists if the source and the blocker
    face each other,
    which is equivalent to a non-zero light exchange in the occlusion-free
    radiosity as a consequence of \eqnref{faces}.
    For simplicity of the shadow shapes and our surface discretization to
    be described, we restrict ourselves to planar surfaces from here on.

    Therefore, we know that if there is light exchange in the occlusion-free
    case,
    we need to radiate the shadow region with the source
    of the respective occlusion-free surface interaction.
    The shadow region indicator function for a source surface $Y$ and a blocker
    surface $X$ with $x\in X$, $y\in Y$ is
    \begin{equation}
        F_{X,Y}(z;x,y) \coloneqq
        1_{\{u\in\R^3\colon |X \cap r_{(0,\infty)}(y,u)| =
        1\}}(z)1_{\{u\in\R^3 \colon \langle-\Vector{n}(x),u-x\rangle > 0\}}(z),
        \eqnlab{frustum}
    \end{equation}
    i.e.\ the ray from the source point to the test point $z$
    intersects the blocker surface
    exactly once and $z$ lies behind the blocker,
    cf.\ \figref{frustum}.
    The condition of exactly one intersection can be relaxed to at least one
    intersection if we assume $\langle\Vector{n}(x),y-x\rangle > 0$ to rule out
    a parallel blocker $x$, which implies no or exactly one intersection.
    However, we proceed with the derivation without this assumption.

    From an analytical perspective, we move the directional occlusion
    information to different terms, i.e.\ \eqnref{frustum},
    this will enable us to reuse the first pass'
    (occlusion-free) low-rank structure.
    If we restrict the surfaces
    to planar and convex polygons, we will be able to encode the shadow
    region as a
    simple frustum defined by its corners and $y$ independent of any notion
    of rays.

    Due to the case of light being blocked multiple times along a ray, we
    introduce a
    function that
    ensures we do not overcompensate in intersecting
    shadow regions.
    For this purpose we must ensure that a pair of points
    $(y,z)\in\R^3\times\R^3$ can only appear once in the shadow pass.
    Hence, we introduce the measurable function  %
    \begin{equation}
        \varphi(y,z) \coloneqq
        \begin{cases}
            (1-\lambda^\ast)y + \lambda^\ast z, \hspace{0.05em}\ &\text{if}\
            \lambda^\ast\coloneqq
            \inf\{\lambda\in (0,1) \colon
            (1-\lambda)\,y+\lambda\,z \in
            S\}
            <
            \infty,\\
            y, \hspace{0.05em} &\text{otherwise},
        \end{cases}
          \eqnlab{dedup}
    \end{equation}
    that gives us the first blocker in the scene, i.e.\ the first scene point
    strictly between $y$ and $z$, if $\lambda^\ast < \infty$.
    On the other hand, $\lambda^\ast=\infty$ means that the open segment
    between $y$ and $z$ contains no scene point, i.e.\ $z$ is unoccluded or in
    the back-face space of $y$ cf.\ \figref{frustum}.
    In the remainder, we assume that the scene $S$ is modeled such that every
    blocker \eqnref{dedup} is hit from the outside, and that there
    are no exactly parallel ray hits.
    These two assumptions sum up in
    \begin{equation}
        \langle \Vector{n}(\varphi(y,z)), y - \varphi(y,z) \rangle > 0,\qquad
        \text{for}\
        y,\, z\in S\ \text{with}\ H(z,y)=1 \quad \text{and} \quad \lambda^\ast
        < \infty.
        \eqnlab{outer_hits}
    \end{equation}
    This is reasonable to assume because a scene should be modeled without
    non-covered invisible back faces, and exact parallel ray hits can be
    ignored since they
    come with no radiosity contribution \eqnref{radiosity}.
    \begin{figure}
        \centering%
        \includegraphics[width=0.5\textwidth]{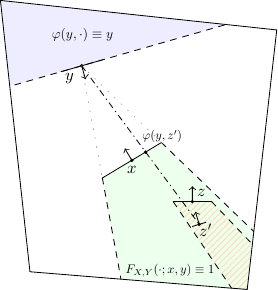}%
        \caption{A cross section of a (closed) scene with a source surface
        $Y\ni
        y$ and
            a blocker surface $X\ni x$.
            All surfaces are oriented by the depicted normal and not
            visible from behind.
            We omit the back sides for clarity.
            The shaded regions illustrate the values of the frustum
            indicator function $F_{X,Y}(\cdot;x,y)$
        \eqnref{frustum} and the measurable function $\varphi(y,\cdot)$
        \eqnref{dedup}, respectively.
        The hatched area is the shadow frustum of $z$, which is contained
        in the shadow frustum of $x$.
        The antiradiosity $A(z')$ in \eqnref{antirad} does not depend on
        whether the shadow frustum of $x$ or $z$ occludes $z'$, since
        the latter lies in both.%
        }%
        \figlab{frustum}%
    \end{figure}

    Using \eqnref{frustum} and \eqnref{dedup} we can compute a quantity $A$
    that we call
    \emph{antiradiosity}, to compensate for light radiated to shadow regions
    for the $(k+1)$-th occlusion-free iteration, for a disjoint union $S =
    \cup_{i=1}^N X_i$ as
    \begin{equation}
        A^{(k+1)}(z) \coloneqq \sum_{i=1}^{N}\int_{X_i}
        B^{(k)}_\mathrm{occ}(y)
        H(z,y)
        k(z,y)
        F_{\hat{X},X_i}(z;\hat{x},y) \Diff{\mathcal{S}(y)}
        \eqqcolon (\Op{A}B^{(k)}_\mathrm{occ})(z),
        \eqnlab{antirad}
    \end{equation}
    for $\hat{x} \coloneqq \varphi (y,z)$ and $\hat{X}$ being the unique
    surface
    with $\hat{x}\in \hat{X}$,
    and $\Op{A}$ is a linear and bounded operator on $L^\infty(S)$.
    Note that for $\lambda^\ast = \infty$ in \eqnref{dedup},
    we have $\varphi(y,z) = y$, and hence $\hat{X}=X_i$, which implies
    $F_{\hat{X},X_i}(z;\hat{x},y)=F_{X_i,X_i}(z;\hat{x},y)=0$.
    Thus, the value of $\varphi$ is irrelevant if $z$ lies in the back-face
    space of $y$ or if there is no blocker.
    Moreover, it is important that our formulation only requires a unique
    blocker
    per interaction but not necessarily the first hit, cf.\
    \figref{frustum}.
    Therefore, in practice we do not compute $\varphi(y,z)$ but integrate
    for
    all possible blockers while tracking interaction pairs to prevent
    duplicates.

    By \eqnref{antirad} it holds $B^{(k+1)}_\mathrm{occ} = B^{(k+1)} -
    \Op{R}A^{(k+1)}$.
    We continue
    the iteration method by plugging
    $B^{(k)}_\mathrm{occ}$ in for $B^{(k)}$ in \eqnref{iter}.
    The overall iteration is
    \begin{equation}
        B^{(k+1)} = B_e + \Op{R} \Op{K}_\mathrm{free}B^{(k)}_\mathrm{occ},\quad
        B^{(k+1)}_\mathrm{occ} = B^{(k+1)} -
        \Op{R}\Op{A}B^{(k)}_\mathrm{occ},\quad
        \text{and} \quad B^{(0)} = B^{(0)}_\mathrm{occ} = B_e.
        \eqnlab{antirad_iter}
    \end{equation}

    As we can see in \eqnref{antirad} the non-locality of the integrand
    is made
    explicit by
    $F_{X,Y}(z;x,y)$ with its coupling of the radiosity source $y$, the
    radiosity
    target/blocker $x$ and the antiradiosity target $z$.
    The frusta (plural of frustum) can be constructed from the traversal
    information of the
    directly preceding occlusion-free iteration.
    Then the subsequent computation of the antiradiosity is essentially
    again an occlusion-free radiosity pass but restricted
    to occlusion-induced sparsity patterns given by the frusta.
     Moreover, we can extract the frusta from low-rank occlusion-free
     interactions and this way derive a low-rank occlusion of suitable
    accuracy, cf.\ \secref{solver}.
    An advantage of our formulation compared to the one in
    \cite{DachsbacherStammingerDrettakisEtAl07} is that we avoid
    computing the shadow compensation quantity iteratively and hence we do
    not get the maximal number of occlusions along a ray as a linear factor in
    the runtime, which persists in \cite{DachsbacherStammingerDrettakisEtAl07}
    even for the discretized hierarchical method.
    The proof that \eqnref{antirad_iter} is equivalent to \eqnref{iter}
    is provided in \secref{equivalence}.

    \subsection{Discrete Formulation}
    \seclab{antirad_disc}
    After deriving a new analytical formulation that is suitable to employ
    low-rank occlusion, we need to discretize the obtained equations to
    put us in a position to actually formulate a practical hierarchical low-rank
    method.
    To this end, we consider a quadrature rule $\{(x_i,\omega_i)\}_{i=1}^q$
    applied to each surface $X_i$ in the scene $S=\cup_{i=1}^N X_i$.
    Finite element discretization is more usual in the radiosity
    literature~\cite{GoralTorranceGreenbergEtAl84,CohenGreenberg85,CohenWallace93},
    but for clustering surfaces without a known surface
    hierarchy, which might be exploited for cluster creation, it is useful to
    cluster quadrature points instead of surfaces as, e.g., illustrated in
    \cite{KarapurkarGoelChandran04}. %

    For the discrete formulation we assume that each surface $X_i$ is
    a planar and convex polygon, which is a reasonable assumption
    considering, e.g., triangulated 3D models.
    Since by \eqnref{radiosity} the radiosity kernel $k$ has a singularity for
    $x=y$, we need to choose the quadrature rule carefully to avoid
    singularities
    for shared edges and corners.
    For instance, one can use a midpoint rule per surface conforming to
    the piecewise constant finite element approach in classical
    radiosity~\cite{GoralTorranceGreenbergEtAl84}.
    In the remainder of this section, we will derive the discrete formulation
    of our new antiradiosity formulation for an arbitrary quadrature rule,
    knowing that there are practical restrictions with respect to singularities
    and desired quadrature accuracy.

    While the discrete formulation does not improve the asymptotic complexity
    over the naive $\LO{N^3}$, we will see that it makes the
    evaluation of the shadow indicator function
    more tractable, enabling us to move on
    towards constructing the hierarchical low-rank method that reuses and
    extends the occlusion-free low-rank structure for the occlusion pass.

    Our objective is to discretize the iteration method that we derived in
    \eqnref{antirad_iter}, implying that we need to discretize the appearing
    infinite-dimensional operators and the functions
    $B$ and $B_e$ to obtain matrices and vectors, respectively.
    For notational convenience, we assume a global quadrature
    rule $\{(x_i,\omega_i)\}_{i=1}^Q$ of the entire scene
    $S=\cup_{i=1}^N X_i$ with $Q = qN$.
    Then the functions become the following vectors in $\R^Q$,
    \begin{equation}
        \tilde{B}_e \coloneqq (B_e(x_i))_{i=1}^Q, \quad\tilde{B} \coloneqq
        (B(x_i))_{i=1}^Q,\quad\text{and}\quad
        \tilde{B}_\mathrm{occ} \coloneqq
        (B_\mathrm{occ}(x_i))_{i=1}^Q.
        \eqnlab{vector_funcs}
    \end{equation}
   For the occlusion-free iteration operators we obtain
    \begin{equation}
        \tilde{\Op{R}} \coloneqq
        \operatorname{diag}(\rho(x_1),\ldots,\rho(x_Q)) \quad
        \text{and}\quad
        \tilde{\Op{K}}_\mathrm{free} \coloneqq
        \left(\begin{cases}
            H(x_i,x_j)k(x_i,x_j)\omega_j, \hspace{0.5em} &\text{if}\
            i\neq j,\\
            0, \hspace{0.5em}&\text{if}\ i=j,
        \end{cases}\right)_{i,j=1}^Q
        \eqnlab{occ_free_mats}
    \end{equation}
    both becoming matrices in $\R^{Q\times Q}$.  The zero
    diagonal of $\Op{K}_\mathrm{free}$ suffices since there are no
    self-interactions for planar polygons and all other inner planar polygon
    interactions are 0 by the cosine terms in the kernel $k$.

    The only object that remains to discretize is the operator to compute
    the antiradiosity $\Op{A}$ \eqnref{antirad}.
    For the discretization of this operator, we first consider
    the frustum indicator function $F_{X,Y}$ and the helper function to avoid
    overshadowing, i.e.\ $\varphi$.
    The function $F_{X,Y}$ is defined in \eqnref{frustum}, since we only
    consider planar and convex polygons we can simplify the set of the
    first factor.
    We consider function arguments
    $x$, $y$ and $z$ as in \eqnref{frustum}, where we can think of $x$ as a
    point in a blocker surface $X$, of $y$ as a source point in the source
    surface
    $Y$ and of $z$ as the evaluation point, i.e.\ the point where we want to
    decide if it is shadowed.
    For the blocker surface, let
    $\{v_i\}_{i=1}^m\subset\R^3$ denote the vertices of the polygon $X$,
    ordered  counter-clockwise  when $X$ is viewed from the side to which
    the normal vector $\Vector{n}(x)$ points.
    Then we want the set described by all rays starting in $y$ going through
    $X$.
    We can make use of the fact that the polygon edges $e_i=(v_i,v_{i+1})$
    induce
    $m$ planes that form a pyramid's boundary using cyclic vertex indexing.
    An example of such a plane is shown in \figref{frustum_plane}.
    \begin{figure}
      \centering%
      \includegraphics[width=0.5\textwidth]{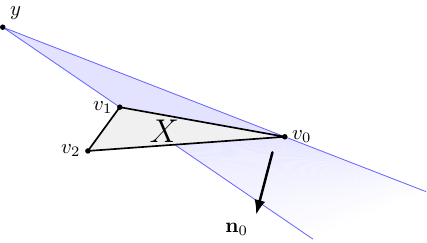}%
      \caption{A pyramid side plane (violet) for a source point $y$ and a
      blocker surface
        $X$. Any $x\in X$ is on the same side of the pyramid plane and
        defines the half space
        $H_0(x,y)$ \eqnref{halfspace}.
        The remaining two pyramid planes are defined analogously and the volume
        enclosed by these
        three planes intersected with the half space
        behind $X$ forms the convex frustum set
        $\mathcal{F}_{X,Y}(x,y)$, i.e.\
        the shadowed region as defined in \eqnref{frustum_set}.
        The theory of this work is not restricted to triangular blockers and
        applies to all planar and convex polygons.%
      }%
      \figlab{frustum_plane}%
    \end{figure}
    After
    intersecting the pyramid with the half space described in the second factor
    of the
    function we obtain the desired frustum. The half spaces induced by the pyramid
    side planes
    for a blocker $x\in X$, a source $y\in Y$ and
    $i\in\{1,\ldots,m\}$ are
    \begin{equation}
        H_i(x,y) \coloneqq \{z\in\R^3 \colon \langle \Vector{n}_i,
        z-y\rangle\geq 0\},\
        \text{where}\
        \Vector{n}_i \coloneqq \begin{cases}
            (v_{i+1}-v_i) \times (v_i -y)\eqqcolon \bar{\Vector{n}}_i, \quad
            &\text{if}\
            \langle \bar{\Vector{n}}_i,x-y\rangle \geq 0,\\
            -\bar{\Vector{n}}_i, \quad &\text{otherwise}.
        \end{cases}
        \eqnlab{halfspace}
    \end{equation}
    Note that we conditionally flip the sign of $\bar{\Vector{n}}_i$ to ensure
    that its direction always faces the polygon $X$.
    Since \eqnref{halfspace} is mathematically valid without normalization
    of $\bar{\Vector{n}}_i$,
    we omit normalization.
    By intersecting with the half space induced by the back face of $X$, we
    obtain the convex frustum set as intersections of half spaces
    \begin{equation}
        \mathcal{F}_{X,Y}(x,y) \coloneqq
        \bigcap_{i=1}^m H_i(x,y) \cap
        \{z\in\R^3 \colon \langle \Vector{n}(x),z-x\rangle < 0\},
        \eqnlab{frustum_set}
    \end{equation}
    which enables us to check whether $z$ is in a certain frustum in $\LO{m} = \LO{1}$
    operations.

    The next step is to consider the function
    $\varphi$ \eqnref{dedup} used to prevent overshadowing.
    As mentioned above, defining this function using the ray operator is not
    necessary since it suffices that $\varphi$ maps a pair of radiosity source
    and antiradiosity target to a unique blocker if there is any.
    For the mathematical formulation it even suffices that there exists a
    blocker.
    Thus, we define the set of indices of valid blockers for the antiradiosity
    source index $j$ and target index $l$,
    \begin{equation}
        \mathcal{B}_{lj} \coloneqq \{i\in\{1,\ldots,Q\} \colon \langle
        \Vector{n}(x_i), x_j - x_i \rangle > 0,\ x_l \in
        \mathcal{F}_{X_i,X_j}(x_i,x_j)\},
        \eqnlab{blocker_set}
    \end{equation}
    i.e.\ each valid blocker faces the source point $x_j$ and the target point
    $x_l$ lies in the shadow frustum of each valid blocker.
    For the practical implementation, it suffices to assign each occluded
    interaction to a unique valid blocker index in $\mathcal{B}_{lj}$ to avoid
    multiple compensation.

    Now we are in the position to write the discrete form of the antiradiosity
    operator $\Op{A}$, i.e.\
    \begin{equation}
        \tilde{\Op{A}} \coloneqq
        \left(\begin{cases}
        H(x_l,x_j)k(x_l,x_j)
        1_{\mathcal{B}_{lj}\neq\emptyset}(l,j)
        \omega_j, \hspace{0.5em} &\text{if}\
        l\neq j,\\
        0, \hspace{0.5em}&\text{if}\ l=j,
        \end{cases}\right)_{l,j=1}^Q
        \eqnlab{antirad_op_mat}
    \end{equation}
    $\tilde{\Op{A}}$ is nonnegative in each component if the quadrature weights
    $\omega_j$
    are all
    positive. This holds since
    by the factor $H(x_l,x_j)$, i.e.\
    $x_l$ and $x_j$ face each other, implying $k(x_l,x_j) \geq 0$.
    The observation that the resulting discrete iteration is equivalent to
    the discretization of \eqnref{iter}, i.e.\ the classical radiosity
    iteration, is provided in \remref{equiv_disc}.

    All in all, we derived a discretization of the iteration method
    \eqnref{antirad_iter} by replacing the functions by their discrete vector
    versions
    \eqnref{vector_funcs} and the operators by their discrete matrix versions
    \eqnref{occ_free_mats} and \eqnref{antirad_op_mat}.
    Thereby we establish three crucial preparations for
    the hierarchical low-rank approximation in \secref{solver}.
    First, our reformulation absorbs the visibility function $V$ into the
    frustum indicator.
    This function is a sparsity filter for which we will see that it
    can be computed from the occlusion-free pass.
    This is particularly useful
    if the occlusion-free pass is approximated with a hierarchical low-rank
    method since we obtain a low-rank sparsity filter and hence a low-rank
    visibility approximation.
    Second, the valid blocker set $\mathcal{B}_{lj}$
    is expressed by the frustum geometry, which will give us a natural way
    of evaluating the low-rank structure of the occlusion pattern.
    Third, using \eqnref{frustum_set}, the frusta can be computed as sets
    occupying only
    $\LO{1}$ storage and $\LO{1}$ computational cost per containment check.

    \section{An Antiradiosity Solver}
    \seclab{solver}
    In this section, we derive a hierarchical low-rank method of FMM-type
    to solve the discrete antiradiosity formulation introduced in
    \secref{antirad_disc}.
    To this end, we start by introducing a multipole-expansion-based
    clustering approach for the occlusion-free radiosity accompanied
    by the computation of the associated frusta, cf.~\secref{occ_free}.
    Then we make use of these low-rank frusta in a tailored sparsity-filtered
    FMM employing clustering on source and target side,
    cf.~\secref{occ}.
    For reusing the occlusion-free low-rank structure in the occluded
    pass, it is crucial that we use the same octree hierarchy of
    approximations for the occlusion-free and occluded pass.

    \subsection{First pass: A hierarchical method for occlusion-free radiosity}
    \seclab{occ_free}
    The objective of this section is to reduce the asymptotic complexity of
    computing the occlusion-free iterate $\tilde{B}^{(k)}$ from  $\LO{Q^2}$ for
    the application
    of the full $\R^{Q\times Q}$ matrix $\tilde{\Op{R}}
    \tilde{\Op{K}}_\mathrm{free}$ to $\LO{Q \log Q}$ for applying a
    hierarchical low-rank approximation of this matrix.
    In addition, we discuss the computation of the frustum sets as defined
    in \eqnref{frustum_set}, which costs $\LO{Q \log Q}$ in terms of both the
    runtime complexity and the memory footprint.

    First, we need to discuss how to cluster radiosity sources.
    For spatial clustering we employ an adaptive octree to group quadrature
    points that are close to each other.
    This is done by refining the octree root until each leaf contains
    $\LO{1}$ quadrature points. In addition, by further refinement it is
    ensured that two octants that share a corner, edge or face can differ
    at most
    by one level of refinement.
    This is called 2:1 balance and is a usual condition in FMM
    \cite{BeatsonGreengard97} and efficient algorithms are available
    \cite{SundarSampathBiros08,IsaacBursteddeGhattas12}.
    The 2:1 balance is crucial for the asymptotic complexity since it
    restricts the number of octants in the direct neighborhood of an octant.

    Now the idea is to approximate the potential of the quadrature points
    for each leaf and compute approximations for coarser clusters by
    using the child approximations in a bottom-up fashion.
    This follows the usual upward pass in FMM \cite{GreengardRokhlin87}.
    Hence, we need a multipole expansion for the system matrix
    $\tilde{\Op{R}}\tilde{\Op{K}}_\mathrm{free}$, i.e.\ an expansion
    of the kernel function of the system matrix that allows us to add up
    potentials by summing the coefficients of each expansion and that can
    be efficiently translated from the children cluster coordinate system
    to the parent cluster coordinate system.
    To this end, we need an expansion linear in the
    source.
    In addition, in \secref{occ} we need clustering on the target side as well.
    Since we want to use the same expansion for the occlusion-free and
    occluded pass, our requirement is to obtain an expansion of the kernel
    separable in the source and the target.

    \subsubsection{Multipole expansion of the radiosity kernel}
    \seclab{multipole}
    The matrix under consideration is given by the product of the two
    matrices in \eqnref{occ_free_mats}.
    We can separate the matrix $\tilde{\Op{R}}$ since it only depends on
    the
    target, as well as the quadrature weight in $\tilde{\Op{K}}_\mathrm{free}$,
    which only depends on the source.
    Moreover, we ignore the two $H$ half-space indicator functions because
    we will only consider the expansion in cases of surfaces facing each
    other by our admissibility condition introduced below.
    This leaves us with the task to derive a separable expansion of the
    radiosity kernel as defined in \eqnref{radiosity}.

    As in \cite{KarapurkarGoelChandran04} we split the kernel in a radial
    and angular part and employ a higher-dimensional mapping for the angular
    part. Our approach is computationally cheaper than in
    \cite{KarapurkarGoelChandran04} since our mapping has dimension 15
    instead of 16 on the source side and dimension 6 instead of 19 on the
    target side.
    Furthermore, it is more general since we derive a new plug-in approach that
    is agnostic to the concrete choice of the separable expansion of the radial
    kernel part.

    Let us rewrite the cosine terms in \eqnref{radiosity} as scalar
    products,
    considering the numerator and denominator separately:
    \begin{equation}
        k(x,y) = \underbrace{\frac{1}{\pi\Norm{x-y}^4}}_{\eqqcolon
        k_r(\Norm{x-y})\ \text{``radial part''}}
        \underbrace{\langle \Vector{n}(x),y-x\rangle \langle \Vector{n}(y),
        x-y\rangle}_{\eqqcolon k_a(x,y)\ \text{``angular part''}}.
    \end{equation}
    We first focus on the angular part $k_a$.
    Here it is important to notice that $k_a$ does not have
    a singularity and hence we can derive an expansion that is valid in the
    entire domain.
    Therefore, it is sufficient that the angular expansion is linear in
    the source.
    This holds because the reason for the requirement of linearity in the
    target is to be able to accumulate at target clusters,
    which is only required if we cannot accumulate contributions globally
    due to singularity-dependent coordinate systems of the respective
    expansions.
    In this case the contributions are accumulated in target clusters for
    target-cluster-dependent coordinate systems.

    The idea for the angular part is to
    map $(x,\Vector{n}(x))$ and $(y,\Vector{n}(y))$ to a higher-dimensional
    space such that we can define a map $J$ on the mapped source and target
    such that $J$ is linear in the mapped source.
    These three maps can be found by expanding the products in $k_a$, i.e.\
    \begin{equation}
        \begin{aligned}
        k_a(x,y)=
        \Vector{n}(x)^\top (y \Vector{n}(y)^\top) x - \Vector{n}(x)^\top (y
        \Vector{n}(y)^\top y) -
        (\Vector{n}(y)^\top) x \Vector{n}(x)^\top x
        + \Vector{n}(x)^\top x (\Vector{n}(y)^\top y),
        \end{aligned}
        \eqnlab{expand_ka}
    \end{equation}
    where we collect all terms depending on $y$ and note that $k_a$
    is linear in the vector of these terms.
    Among these terms we remove $\Vector{n}(y)^\top y$ since due to
    $\operatorname{trace}(y\Vector{n}(y)^\top) = \Vector{n}(y)^\top y$
    it is linearly dependent on the first $y$ dependent term in the expanded
    form of $k_a$.
    All in all, we obtain the following maps for the target $x$ and source $y$
    \begin{equation}
        \psi_t(x) \coloneqq
        \Op{Vec}(x,\Vector{n}(x))\in\R^6,\quad\text{and}\quad
        \psi_s(y) \coloneqq
        \Op{Vec}(y\Vector{n}(y)^\top , \Vector{n}(y)^\top, y
        \Vector{n}(y)^\top y) \in\mathbb{R}^{15}.
    \end{equation}
    where the operator $\Op{Vec}$ transforms each vector or matrix argument
    into a column
    vector by
    stacking the respective columns and then stacking all of these
    vectors into one column vector.
    Together with \eqnref{expand_ka} we obtain a map $J : \mathbb{R}^{6}
    \times \mathbb{R}^{15} \to \mathbb{R}$ such that $y \mapsto J(x,y)$ is
    linear for all $x\in\R^{6}$ and hence our desired angular expansion is
    $k_a(x,y) = J(\psi_t(x), \psi_s(y))$. Note that since we do not require
    linearity in $J$'s first
    argument, the target-dependent terms in \eqnref{expand_ka} are
    allowed to
    be non-linear in $\psi_t(x)$'s components.

    These mappings put us in the position to formulate a fast summation for the
    angular part $k_a$ for sources, i.e.\ quadrature points of source surfaces
    $\{y_k\}_{k=1}^K$ and source densities
    $\{\sigma_k\}_{k=1}^K\subset\R_{>0}$, i.e.\
    emittance in $y_k$,
    we obtain
    \begin{equation}
        \sum_{k=1}^{K}k_a(x,y_k) \sigma_k = \sum_{k=1}^K J(\psi_t(x),
        \psi_s(y_k))
        \sigma_k
        = J\left(\psi_t(x),\sum_{k=1}^K \psi_s(y_k)\sigma_k\right)
        \eqnlab{fast_angular}
    \end{equation}
    for some target quadrature point $x$.
    This illustrates how the angular expansion contributes to the fast summation
    since we can compute the sum on the right-hand side in
    \eqnref{fast_angular} once independent of the target point $x$ in
    $\LO{K}$ and then use it for each target, which reduces the complexity of
    the summation from $\LO{K^2}$ to $\LO{K}$ if we assume to evaluate the
    sum for $K$ target points.
    In contrast to classical multipole expansions, which can be understood as
    higher-dimensional mappings as well in the sense that they are usually
    truncated infinite-dimensional mappings/infinite series,
    the summation in \eqnref{fast_angular} is exact and holds globally.

    Next we consider the radial part $k_r$ that has a singularity at $x=y$.
    Therefore, the expansion must depend on an expansion center.
    Since there are already several expansions for $k_r$
    \cite{Hausner97, MoriceMerKongaBachelot06, Ying06, FongDarve09}
    we formulate our radiosity expansion as a general plug-in approach that
    can use different expansions of $k_r$ to create different expansions of
    the radiosity kernel. For this purpose we consider a general expansion
    \begin{equation}
        k_r(x,y) \approx \sum_{i,j=1}^M \alpha_{i,j}(c) f_i(x;c) g_j(y;c)
        \eqnlab{radial_expansion}
    \end{equation}
    for an expansion center $c\in\R^3$, coefficients
    $\alpha_{i,j}(c)\in\C$
    and complex-valued basis functions $\{f_i\}_{i=1}^M$, $\{g_i\}_{i=1}^M$
    under the assumption that $x$ and $y$ are well-separated, i.e.\
    $x$ and $y$ are sufficiently far apart.
    In practice, this criterion usually depends on the size of the clusters
    containing $x$ and $y$, respectively.
    The expansion's accuracy is controlled by $M\in\N$ and converges in the
    limit $M\to\infty$.
    Note that we do not exploit the translation invariance of $k_r$ in
    \eqnref{radial_expansion} to not impose this as a condition on plug-in
    methods for $k_r$.
    Moreover, we allow complex-valued coefficients and functions to include
    the spherical harmonics expansion in \cite{Hausner97}.

    All in all, we have the following fast summation method for the radial
    part
    \begin{equation}
        \sum_{k=1}^K k_r(x,y_k)\sigma_k \approx
        \sum_{k=1}^K \sum_{i,j=1}^M \alpha_{i,j}(c) f_i(x;c) g_j(y_k;c) \sigma_k
        = \sum_{i=1}^M f_i(x;c) \sum_{j=1}^M \alpha_{i,j}(c)
        \left(\sum_{k=1}^K g_j(y_k;c) \sigma_k\right)
        \eqnlab{fast_far_radial}
    \end{equation}
    for $x$ being well-separated from all $\{y_k\}_{k=1}^K$ and notation
    as above and in \eqnref{fast_angular}.
    Analogously to the angular part \eqnref{fast_angular} this gives us a
    fast summation method in $\LO{K}$ for considering $K$ targets if
    $M$ is considered to be constant, i.e.\ fixed expansion accuracy.
    In contrast to the angular expansion, the radial expansion is only an
    approximation and it only
    holds for well-separated points.

    The step missing to a global method is exactly the FMM.
    The cluster expansions are computed recursively following the classical
    FMM workflow.
    For this purpose, we formulate the abstract translation of the expansion
    center
    as matrices
    $T^{(f)}(c_\mathrm{old},c_\mathrm{new})$,
    $T^{(g)}(c_\mathrm{old},c_\mathrm{new})\in\C^{M\times M}$ such that
   for the vector-valued functions $f(x;c)
    \coloneqq
    (f_j(x;c))_{j=1}^M$ and
    $g(x;c)
    \coloneqq
    (g_j(x;c))_{j=1}^M$
    \begin{equation}
        f(x;c_\mathrm{new}) \approx T^{(f)}
                (c_\mathrm{old}, c_\mathrm{new})\, f(x;c_\mathrm{old})\quad
        \text{and}\quad
        g(x;c_\mathrm{new}) \approx T^{(g)}
        (c_\mathrm{old}, c_\mathrm{new})\, g(x;c_\mathrm{old}).
        \eqnlab{translate}
    \end{equation}
    These translation matrices are provided by the plug-in method.
    The translation is not always an
    approximation, e.g.\ \cite{Hausner97} provides an expansion with exact
    translations.
    Using these translations as building blocks, we formulate the classical FMM
    workflow for global fast summation.
    \begin{description}
        \item[P2M] Compute the multipole coefficients of the sources in
        each leaf using the sum in brackets in \eqnref{fast_far_radial}, i.e.\
        $m_j(c) \coloneqq \sum_{k=1}^{K_L} g_j(y_k;c) \sigma_k$ for
        $j\in\{1,\ldots,M\}$ and $K_L$ sources in a given leaf.
        \item[M2M] Translate the child expansion to the parent cluster using
        \eqnref{translate} and sum their contributions to obtain
        the multipole coefficients of the parent $m(c) \coloneqq
        (m_j(c))_{j=1}^M$,
        \begin{equation}
        m(c_\mathrm{parent}) \approx \sum_{l=1}^8 T^{(g)} (c_{\mathrm{child}_l},
        c_\mathrm{parent})\, m(c_{\mathrm{child}_l}).
        \eqnlab{m2m}
        \end{equation}
        \item[M2L] Let $c_s$ be the center of a source cluster and $c_t$ the
        center of a target cluster and let these clusters be well-separated.
        Then we want to compute the $\alpha$ sum in \eqnref{fast_far_radial}
        using
        the already computed $g$ sum in form of the source multipole
        coefficients.
        We define the coefficient matrix $C(c)~\coloneqq~
        (\alpha_{i,j}(c))_{i,j=1}^M$, and
        we call the mentioned second sum local coefficients
        $\ell(c_t) \coloneqq (\ell_i(c_t))_{i=1}^M$
        for target center
        $c_t$,
        \begin{equation}
            \ell(c_t) \coloneqq \left(\sum_{j=1}^M \alpha_{i,j}(c_t) \left(
            \sum_{k=1}^{K_s} g_j(y_k;c_t) \sigma_k \right)\right)_{i=1}^M
            = C(c_t) \, m(c_t)
            \overset{\eqnref{translate}}{\approx}
            C(c_t)\,T^{(g)}(c_s,c_t)\, m(c_s),
            \eqnlab{m2l}
        \end{equation}
        where $\{y_k\}_{k=1}^{K_s}$ are the sources in the source cluster.
        Thus, we translate and accumulate in the target for different source
        clusters.
        \item[L2L] Translate the local coefficients from the parent to its
        children for $l\in\{1,\ldots,8\}$, i.e.\
        translating the $f$ sum \eqnref{fast_far_radial} to evaluate it in
        the children using the local coefficients of the parent.
        We obtain
        \begin{equation}
            \begin{aligned}
            \sum_{j=1}^{M} f_j(x;c_\mathrm{parent})
            \ell_j(c_\mathrm{parent})
            &= f(x;c_\mathrm{parent})^\top\, \ell(c_\mathrm{parent})\\
            &\approx
            (T^{(f)}(c_{\mathrm{child}_l},c_\mathrm{parent})\,
            f(x;c_{\mathrm{child}_l}))^\top \, \ell(c_\mathrm{parent})\\
            &= f(x;c_{\mathrm{child}_l})^\top \,
            (\underbrace{T^{(f)}(c_{\mathrm{child}_l},c_\mathrm{parent})^\top\,
            \ell(c_\mathrm{parent})
            }_{\eqqcolon\ell(c_{\mathrm{child}_l})})
            \vphantom{\sum_{j=1}^{M}}.
           \end{aligned}
        \end{equation}
        \item[L2T] Finally, we can evaluate the local expansions at the target
        points in each leaf, i.e.\ performing the $f$ sum in
        \eqnref{fast_far_radial}
        $\sum_{k=1}^{\hat{K}} k_r(x,\hat{y}_k) \hat{\sigma}_k \approx
        \sum_{i=1}^M
        f_i(x;c_t)
        \ell_i(c_t)$
        for sources $\{\hat{y}_k\}_{k=1}^{\hat{K}}$ and densities
        $\{\hat{\sigma}_k\}_{k=1}^{\hat{K}}$ in the
        clusters that are well-separated from $x$'s leaf cluster, and $c_t$ is
        the center of the leaf cluster containing $x$.
        \item[P2P] It remains to add the contributions that were not added by
        the M2L path due to their inadmissibility.
        Let $\{\bar{y}_k\}_{k=1}^{\bar{K}}$ and
        $\{\bar{\sigma}_k\}_{k=1}^{\bar{K}}$ be the sources and their
        densities in non-admissible
        clusters with respect to the cluster containing the target point $x$.
        Then we
        compute
        $\sum_{k=1}^{\bar{K}} k_r(x,\bar{y}_k) \bar{\sigma}_k$ and since
        $\{\hat{y}_k\}_{k=1}^{\hat{K}} \cup \{\bar{y}_k\}_{k=1}^{\bar{K}}
        = \{y_k\}_{k=1}^{K}$ we can simply sum the L2T and P2P results to obtain
        the overall sum.
        Note that by the choice of the admissibility condition and the 2:1
        balance condition $\bar{K} = \LO{1}$.
    \end{description}
    Together with the translations above we have all parts for full fast
    summation for the radial part as well.
    They can be performed in a bottom-up tree traversal (P2M and M2M) followed
    by accumulating M2L
    contributions in a top-down traversal and a final top-down traversal
    (L2L and L2T).
    Together with the P2P contributions, this gives the fast summation method, cf.\
    \cite{BeatsonGreengard97} for more details on FMM.

    Now we can combine the radial expansion with the
    angular expansion as in \eqnref{fast_angular} to obtain an expansion,
    and thereby a fast summation method, for the radiosity kernel
    \begin{equation}
        \sum_{k=1}^K k(x,y_k)\sigma_k = \sum_{k=1}^K k_r(x,y_k)
        k_a(x,y_k)\sigma_k
        \approx
        J\left(\psi_t(x), \sum_{k=1}^K \sum_{i,j=1}^{M} \alpha_{i,j}(c)
        f_i(x;c) g_j(y_k;c)
        \psi_s(y_k) \sigma_k\right),
        \eqnlab{fast_combined}
    \end{equation}
    where we note that the sums in the second argument of $J$ are as
    in \eqnref{fast_far_radial} but scaled by $\psi_s(y_k)\in\R^{15}$.
    Thus, we compute the sums in the second argument of $J$ in $\LO{K}$ by
    setting $\sigma_k$ to $\sigma_k \psi_s(y_k)$ in the fast summation for the
    radial kernel part introduced above.
    This means that the multipole coefficients $m_j(c)$ are not scalar anymore
    but in $\R^{15}$ and the multipole coefficient vector $m(c)\in\C^{M}$
    becomes a matrix $X(c)\in\C^{M\times 15}$, i.e.\ we have fifteen columns
    containing the usual multipole coefficients for the respective component
    $\psi_s(y_k)\sigma_k$ and its linear combination's component, respectively.
    This can be understood as performing the fast summation method for the
    radial kernel part for 15 different source densities per source.
    Hence, it is natural that the application of the translation matrices
    \eqnref{translate} to a multipole coefficients matrix just performs the
    translation for each column of the multipole coefficient matrix.
    For example
    for M2M in \eqnref{m2m} we obtain
    \begin{equation}
       \underbrace{ X(c_\mathrm{parent})}_{\in\C^{M\times15}} \approx
       \sum_{l=1}^8
       \underbrace{T^{(g)}
       (c_{\mathrm{child}_l},
        c_\mathrm{parent})}_{\in \C^{M \times M}}\,
        \underbrace{X(c_{\mathrm{child}_l})}_{\in\C^{M\times 15}}.
    \end{equation}
    The method is analogous for M2L and L2L, where the local
    coefficients become matrices of the same dimensions as the multipole
    coefficient matrices.
    The steps L2T and P2P work componentwise as described above
    resulting in an $\R^{15}$-valued potential.
    Then we compute $\psi_t(x)$ for each target point $x$.
    Only after all traversals, $J(\psi_t(x), \cdot)$ is evaluated at every leaf.
    Our method only comes with a constant factor overhead compared to the
    radial fast summation, where the factor depends on the dimensionality of
    $\psi_s$ and $\psi_t$.
    This fast summation method will constitute the basis for both the
    occlusion-free and the occluded radiosity passes.

    \subsubsection{Admissibility condition: background}
    \seclab{admissibility}
    The fast summation method for the radiosity kernel still requires
    a proper definition of two clusters being well-separated.
    Since we derived the method by combining two kernel expansions, we can
    deduce the admissibility condition from these two expansions.
    Let us start with the radial part for which we already reasoned that
    two clusters must be sufficiently far apart. This is a standard condition
    for FMM \cite{GreengardRokhlin87} being usually implemented by interaction
    lists. The concrete condition can be phrased as that two clusters, i.e.\
    octants in a 2:1 balanced octree, are well-separated if the clusters are not
    in each other's equal-sized direct neighbor region, where being a
    neighbor means sharing a face, edge or
    corner.
    The admissibility condition ensures that
    the kernel is smooth for the cluster interaction by avoiding the singularity
    and thereby ensures the convergence of the series
    \eqnref{fast_far_radial} for $M\to\infty$.
    The criterion is then evaluated in a top-down fashion to perform
    M2L translations at tree levels as coarse as possible.

    For the angular kernel part, we do not have a singularity and hence do not
    need a distance condition to ensure smoothness.
    However, as already mentioned during the derivation of $k_r$'s expansion
    we assumed the indicator function $H$ to be $1$ for any
    interaction considered. Hence, we need to extend the standard FMM
    admissibility condition by a normal-dependent term.
    The octree clusters points based on spatial location, while we will
    formulate reasonable assumptions on the normal field
    to bound the number of
    P2P interactions. %
    Note that we absorb the half-space indicator functions
    into the
    admissibility condition due to their lack of smoothness, which would make
    it difficult otherwise to separate the source and target in a way that
    allows for a controlled expansion error.
    Within each octant, we group triangles into six bins according to
    which of the six unit directions is closest to their normal.
    Throughout the algorithm, each nonempty bin forms a separate cluster with
    its own normal cone, which are usual bounding objects in computer graphics
    \cite{ShirmanAbiEzzi93}.

    By \eqnref{faces} we know that we need to ensure that all points in the
    source and target cluster face each other.
    Since this depends on the normals, we require per-cluster information on the
    normals.
    We approximate this by an enclosing circle
    on the unit sphere defined by a middle point $u\in\Sph^2$, the cone axis,
    and a radius $\theta\in[0,\pi]$, the half angle of the cone; see
    \figref{adm_setup}.
    These values can be computed in a bottom-up fashion, e.g.\ by computing the
    mean unit normal and from that the maximal angle deviation.
    One may also choose more sophisticated methods like a principal
    component analysis or computing the actual minimal enclosing circle.
    A tighter enclosing circle means that the following admissibility condition
    is also tighter.
    Large errors arise when the normals are wide-spread and cancel each other.
    This leads to a large radius and hence likely to a classification as
    non-admissible, which is the desired outcome in such a case.

    \subsubsection{Admissibility condition: preparation}
    \seclab{adm_prep}
    Let us consider two octants $A$ and $B$ containing points with
    normals.
    The octant centers of the respective octants are called
    $c_A$, $c_B\in\R^3$.
    The half side lengths of the octants are called $r_A^{(o)}$,
    $r_B^{(o)}\in\R_{> 0}$,
    $d \coloneqq c_A - c_B$ is the
    connection vector of the two clusters, and
    $R_\infty \coloneqq\Norm{d}_\infty$ and $R_2 \coloneqq \Norm{d}_2$
    the associated norms.
    Moreover, both clusters have a normal cone each, given by
    $u_A$, $u_B\in\Sph^2$ and $\theta_A$, $\theta_B\in[0,\pi]$.
    \begin{figure}
        \centering%
        \includegraphics[width=0.9\textwidth]{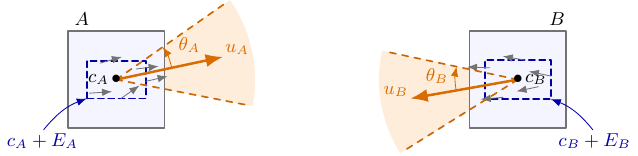}%
        \caption{A cross section of two octants $A$ and $B$ with centers
            $c_A$ and $c_B$.
            The gray arrows indicate the positions and normal vectors of
            some points in the respective octant. The offsets of these point
            positions to the octant center are bounded by the %
            symmetric axis-aligned bounding
            boxes $E_A$ and $E_B$ %
	    \eqnref{aabb}.
            The normal cones of the octants are depicted in orange with
	    axes $u_A, u_B \in \Sph^2$ and half angles
            $\theta_A, \theta_B \in [0,\pi]$.
            Note that in the figure the length of the axes is scaled
            to improve visual clarity.%
        }%
        \figlab{adm_setup}%
    \end{figure}
    For the view of the respective cluster we project by
    \begin{equation}
        a_A \coloneqq \langle -d, u_A\rangle, \quad b_A \coloneqq \sqrt{R_2^2 -
        a_A^2}
        \quad \text{and}\quad
        a_B \coloneqq \langle d,u_B\rangle, \quad b_B \coloneqq \sqrt{R_2^2 -
        a_B^2}.
        \eqnlab{proj}
    \end{equation}
    With these definitions we can specify a set of variables
    to bound the cosine terms in the kernel, namely
    \begin{equation}
        \begin{gathered}
        U_A \coloneqq a_A \cos \theta_A + b_A \sin
        \theta_A,\qquad
        L_A \coloneqq a_A \cos \theta_A - b_A \sin \theta_A,\\
        U_B \coloneqq a_B \cos \theta_B + b_B \sin \theta_B,\qquad
        L_B \coloneqq a_B \cos \theta_B - b_B \sin \theta_B.
        \end{gathered}
        \eqnlab{bounds}
    \end{equation}
    The preparation of the admissibility condition is completed by
    defining direction-dependent bounds for the spatial extent of the
    clusters' points.
    For a cluster $D\in\{A,B\}$, let the points of the cluster be
    represented relative to the octant center.
    We choose a zero-centered, symmetric axis-aligned box (AABB) for these
    offsets.
    Given the points in cluster $D$, we compute the half widths with respect to
    the octant center $c_D$ for this AABB,
    \begin{equation}
        s_i^{c_D} \coloneqq \max_{x\in D} | x_i - (c_D)_i |\quad \text{for}\quad
        i\in\{1,2,3\}.
        \eqnlab{half_widths}
    \end{equation}
    Thus, the AABB of the offsets is
    \begin{equation}
        E_{c_D} \coloneqq \{\delta \in \R^3\ \colon |\delta_i| \leq s_i^{c_D}\}.
        \eqnlab{aabb}
    \end{equation}
   We denote the vertices of $E_{c_D}$ by
   $w_b \coloneqq (b_1 s_1^{c_D},b_2 s_2^{c_D}, b_3 s_3^{c_D})^\top$ for
    $b \coloneqq (b_1,b_2,b_3)^\top \in
    \{\pm1\}^3$.
   Then we can compute the extent of cluster $D$ in the directions
   relevant to cluster $C$,
    \begin{equation}
        h_{D,C} \coloneqq \max_{b\in \{\pm 1\}^3} \begin{cases}
            \Norm{w_b}_2, \quad &\text{if}\ \langle u_C, w_b \rangle
            \geq \Norm{w_b}_2 \cos \theta_C,\\
            \langle u_C, w_b \rangle \cos \theta_C
            + \sqrt{\Norm{w_b}_2^2 - \langle u_C, w_b \rangle^2} \sin \theta_C,
            \ &\text{otherwise}.
        \end{cases}
        \eqnlab{extent}
    \end{equation}
    The intuition behind this formula is that $h_{D,C}$ is about maximizing
    a linear projection of the offset AABB, which is always attained at a
    corner. For non-zero corners, the first case in \eqnref{extent} is that the
    corner direction
    $w_b / \Norm{w_b}_2$ is
    inside
    $C$'s
    normal cone, and in the second case the corner direction is outside the
    normal cone and thus we take the projection onto the closest cone direction.
    The formal proof of \eqnref{extent} is given in \secref{proof_adm}.
    With $h_{D,C}$ we can formulate the actual terms used
    for estimating the relevant cluster extents
    \begin{equation}
        r_A \coloneqq h_{A, A} + h_{B,A} \qquad\text{and}\qquad
        r_B \coloneqq h_{A, B} + h_{B,B}.
        \eqnlab{comb_extents}
    \end{equation}

    \subsubsection{Admissibility condition: formulation}
    \seclab{adm_formu}
    The admissibility check starts by checking if $\theta_A \geq \frac{\pi}{2}$
    or $\theta_B \geq \frac{\pi}{2}$. In this case, the normal spread is too
    high
    and the interaction is not admissible.
    The cluster-cluster interaction is culled if we already
    know that there is no interaction since the normals do not face each other
    if
    \begin{equation}
        U_A + r_A \leq 0 \qquad\text{or}\qquad U_B + r_B \leq 0.
        \eqnlab{non_facing}
    \end{equation}
    Then we check if the clusters are too close by
    \begin{equation}
        3 \max{(r_A^{(o)}, r_B^{(o)})} > \eta R_\infty
        \eqnlab{dist}
    \end{equation}
    for some parameter $\eta \in \R_{> 0}$. For $\eta = 1$, this gives the
    standard FMM condition used in the remainder.
    Finally, we check whether full mutual facing cannot be certified,
    i.e.\
    \begin{equation}
        L_A \leq r_A \qquad\text{or}\qquad L_B  \leq r_B ,
        \eqnlab{facing_mix}
    \end{equation}
    holds.
    All in all, the interaction between the clusters $A$ and $B$ is admissible
    if  $\theta_A < \frac{\pi}{2}$
    and $\theta_B <\frac{\pi}{2}$ and if none of the non-admissibility
    conditions \eqnref{non_facing}, \eqnref{dist} and \eqnref{facing_mix} holds.
    This ensures that the two clusters are well-separated and that the normals
    face each other, which is essential to ensure that the cosine terms in the
    radiosity kernel \eqnref{radiosity} do not attain negative values.
    Therefore, we can apply the fast summation method for the radiosity kernel
    that we derived in \secref{multipole}.
    Note that the admissibility condition, like the radiosity kernel, is
    symmetric.
    We provide the proof of the admissibility condition in \secref{proof_adm}.

    For the efficiency of the fast summation method, it is crucial that for each
    cluster/octant the
    number of non-admissible, not culled clusters/octants is bounded.
    As already discussed for the distance-based admissibility condition
    \eqnref{dist}, an $\LO{1}$ bound follows from the 2:1 balance of the octree.
    Since the octree only clusters by position and not by normals, the
    normal-dependent admissibility condition introduced above requires special
    consideration.
    To make a statement for the normal-dependent admissibility conditions,
    we impose the assumption that the normal field $\Vector{n} \colon \R^3 \to
    \Sph^2$ is piecewise Lipschitz continuous, i.e.\ there exists a Lipschitz
    constant $L \in\R_{> 0}$ such that
    \begin{equation}
        \Norm{\Vector{n}(x) - \Vector{n}(y)} \leq L\, \Norm{x-y}
    \end{equation}
    for all $x$ and $y$ in the same patch.
    Inside such patches, the cone half angle of a cluster is proportional to its
    size $s$.
    Hence, for a fixed cluster and a cluster of comparable size, the facing
    tests have $\LO{s}$ of uncertainty in the signed dot products.
    Under uniformly transverse grazing, their zeros form a curve, and
    normal-dependent refinement is then confined to $\LO{s}$ bands around these
    curves and patch boundaries.
    On a quasi-uniform mesh this gives $\LO{N^{1/2}}$ non-admissible clusters
    for each cluster.
    Of course, practical scenes are not globally Lipschitz continuous but it is
    reasonable to assume that they consist of $\LO{1}$ connected components
    that have an (approximately) Lipschitz continuous normal field, whose
    boundaries are one-dimensional as well.
    This assumption usually holds when the geometry is not fractal or otherwise
    recursive.
    In practice this means that the runtime of the algorithm depends
    on the geometric complexity of the visualized scene, which is reasonable
    since a sensible algorithm should be faster for a highly refined planar
    light blocker than for a curved blocker approximated by
    the same number of polygons.

    We conclude this section by pointing out that we can employ this
    admissibility condition for point-to-cluster interactions as well.
    By symmetry it does not matter which cluster we replace by a point.
    Let us say we replace cluster $A$ by a point $x\in\R^3$ with normal
    $\Vector{n}(x)\in\Sph^2$.
    The normal $\Vector{n}(x)$ replaces the cone axis $u_A$, the position $x$
    replaces the center, and the directional cluster
    extents become $r_A = h_{B,A}$ and $r_B = h_{B,B}$, while
    $r^{(o)}_A = 0$ and $\theta_A=0$.
    The cluster bound parameters in \eqnref{bounds} become
    $U_A = L_A =\langle -d, \Vector{n}(x)\rangle$.

    \subsubsection{Algorithm for low-rank occlusion-free radiosity}
    \seclab{low_rank_occ_free}
    The admissibility condition derived in the preceding section was the
    last piece missing to formulate our algorithm to apply the discrete
    occlusion-free operators from \eqnref{occ_free_mats} using a
    hierarchical low-rank approximation.
    This step is important since it enables us to speed up the occlusion-free
    part of our antiradiosity iteration \eqnref{antirad_iter}.
    Our method is thus to modify the fast summation method by (a) omitting the
    clustering of targets and (b) computing all required frusta alongside,
    with constant runtime each.
    This set of frusta, in combination with their FMM-like processing, is the
    key contribution that enables the application of
    the discrete antiradiosity operator
    \eqnref{antirad_op_mat}.

    Concerning (a), we exploit that the contributions of the source and target
    to the frustum set are not equal.
    The source point defines the apex of the pyramid that is culled to obtain
    the frustum, while the target point contributes its normal and its
    associated vertices.
    In restricting ourselves to clustering on the source side,
    approximating the apex by the cluster particles' centroid is a controllable
    approximation.
    It may be refined by further cluster subdivision.
    In contrast, the target evaluation remains point-wise, since any clustering
    would require high-order representations, for which an FMM error control
    seems presently unavailable.
    Omitting target-side clustering increases the number of frusta only by a
    factor of $\LO{\log N}$ due to the distance criterion.

    Concerning (b), we need to introduce a suitable approximation for frusta
    involving clusters instead of points.
    To this end, we calculate the coefficients for each source cluster during
    the upward pass of \secref{multipole}, consisting of P2M and M2M, bottom-up
    and then evaluate the multipole expansion parameterized by them in a
    top-down tree traversal directly at each admissible target particle.
    This part is
    similar to the Barnes-Hut hierarchical
    $N$-body algorithm \cite{BarnesHut86}.

    Under the assumptions of \secref{adm_formu}, normal-dependent refinement
    adds $\LO{N^{1/2}}$ visits per target in the traversal.
    The distance criterion contributes $\LO{\log N}$ per target
    \cite{BeatsonGreengard97}.
    For $N$ triangles this gives $\LO{N^{3/2}}$ traversal work.
    Thus, computing one frustum \eqnref{frustum_set} per interaction costs
    $\LO{N^{3/2}}$ time and memory.

    Let us now define the low-rank occlusion-free radiosity pass by the direct
    evaluation of a source cluster at a target particle $x$ as an extension to
    the steps in \secref{multipole}.
    Accordingly, the remaining FMM operator is
    \begin{description}
        \item[M2T] Evaluate the multipole expansion given by the multipole
	coefficient matrix
        $X(c_s)\in\C^{M\times 15}$
        at a target point.
	This requires computing the sums involving $f$ and $\alpha$
        \eqnref{fast_far_radial} for the case $\sigma_k\in\R^{15}$, where
        the $\alpha$ sum is independent of the target if we expand for the
        source center $c_s$, and for this sum
        we obtain $P(c_s)\coloneqq C(c_s) X(c_s) \in \C^{M\times 15}$.
        Thus, the M2T evaluation for an admissible  target point $x$ is
        \begin{equation}
            \sum_{k=1}^{\hat{K}} k(x,\hat{y}_k) \hat{\sigma}_k \approx
            J(\psi_t(x),f(x;c_s)^\top \,P(c_s)) \in \R_{\geq 0}.
            \eqnlab{m2t}
        \end{equation}
        Here, $\{\hat{y}_k\}_{k=1}^{\hat{K}}$ and
        $\{\hat{\sigma}_k\}_{k=1}^{\hat{K}}$ denote
	the
	sources and densities in the clusters admissible with respect to $x$
	analogously
        to L2T in \secref{multipole}.
    \end{description}%
    \begin{center}%
    \begin{algorithm}%
        \SetArgSty{textnormal}
        \SetKwFor{ForEach}{for each}{do}{end for each}
        \caption{Source-side fast summation for the radiosity kernel}
        \alglab{occ_free}
        \KwIn{
            Sources $\{(y_k,\,\sigma_k,\omega_k)\}_{k=1}^{K_s}$, targets
            $\{x_k\}_{k=1}^{K_t}$ and reflectance factors
            $\{\rho(x_k)\}_{k=1}^{K_t}$.
        }
        \KwOut{Approximations $u(x_i) \approx
            \rho(x_i)\sum_{k\colon y_k\ne x_i} H(x_i,y_k)
        k(x_i,y_k)\,\sigma_k \omega_k$ for all $i\in\{1,\ldots,K_t\}$.
        Low-rank frusta arrays $\mathcal{F}_\mathrm{near}[y] \coloneqq
        \{\mathcal{F}_{X,Y}(x,y) \colon x\ \text{is
        non-admissible
        w.r.t.\ leaf containing}\ y\}$ for all sources $y$, and
        $\mathcal{F}_\mathrm{far}[o]\coloneqq
        \{\mathcal{F}_{X,Y}(x,q_o) \colon x\ \text{is admissible w.r.t.\
        octant}\ o\}$ for participating source nodes $o$.}
        \BlankLine
        Build 2:1 balanced tree with $\LO{1}$ sources per leaf.\;
        Compute centroids, radii and enclosing cones bottom-up for each octant.
        \tcc*{Cf.\ \secref{admissibility}}
        Precompute multipole data $f(\cdot;c)$, $g(\cdot;c)$,
        $C(c)$, $T^{(g)}$ for all octant centers $c$.
        \tcc*{Cf.\ \eqnref{translate}}
        \BlankLine
        \tcc{Upward pass:\ P2M and M2M}
        \ForEach{leaf node $o$}{
            \ForEach{source $y_k$ in $o$}{
            $\sigma_k^{\ast} \gets \psi_s (y_k)\sigma_k \omega_k\in\R^{15}$\;
            $X(c_o) \gets X(c_o) + g(y_k;c_o) (\sigma_k^\ast)^\top \in
            \C^{M\times 15}$
            \tcc*{Cf.\ P2M in \secref{multipole}}
        }
        }
         \tcc{M2M: accumulate from children}
        \ForEach{non-root node $o$ in postorder traversal}{
            $o_p \gets$\ \texttt{parent} ($o$)\;
           $X(o_p) \gets X(o_p) + T^{(g)} (c_o,
           c_{o_p})\, X(c_{o})$ \tcc*{Cf.\ M2M in \eqnref{m2m}}
        }
        \ForEach{node $o$}{
            $P(c_o) \gets C(c_o)\,X(c_o)\in\C^{M\times 15}$
            \tcc*{Precompute contracted coefficients for M2T}
        }
        \BlankLine
        \tcc{Evaluation phase}
        $\mathcal{F}_\mathrm{near}[\cdot]
        \gets
        \{\}; \mathcal{F}_\mathrm{far}[\cdot] \gets \{\}$
        \tcc*{Initialize for all sources and source octants}
        \ForEach{target $x_k$}{
            $u^\ast(x_k) \gets 0_{\R^{15}}$\;
            \tcc{Starting on level 2 would suffice because of
            \eqnref{dist} for $\eta=1$}
            \SetKwFunction{Traverse}{TraverseNode}
            \Traverse{$x_k$, \textup{root}}\;
            $u(x_k) \gets \rho(x_k)\, J(\psi_t(x_k),u^\ast(x_k)) \in \R$
            \tcc*{Cf.\ \eqnref{fast_combined}}
        }
        \BlankLine
        \SetKwProg{Fn}{Function}{:}{}
        \Fn{\Traverse{$x$, $o$}}{
            \eIf{$o$ is admissible w.r.t.\ $x$}{
                $u^\ast(x) \gets u^\ast(x) + f(x;c_o)^\top\, P(c_o)$
                \tcc*{Cf.\ M2T in \eqnref{m2t}}
                $\mathcal{F}_\mathrm{far}[o] \gets
                \mathcal{F}_\mathrm{far}[o] \cup
                \mathcal{F}_{X,Q_o}(x,q_o)$
                \tcc*{$q_o$ is $o$'s centroid}
            }{
                \eIf{$o$ is a leaf}{
                    \ForEach{source $(y_k,\sigma_k, \omega_k)$ in $o$}{
                        \If{$x\ne y_k$ and $H(x,y_k)=1$}{$u^\ast(x)\gets
                        u^\ast(x)+k_r(\Norm{x-y_k}) \sigma_k^\ast$
                        \tcc*{Cf.\ P2P in
                        \secref{multipole}}
                        $\mathcal{F}_\mathrm{near}[y_k] \gets
                        \mathcal{F}_\mathrm{near}[y_k] \cup
                        \mathcal{F}_{X,Y_{s(k)}}(x,y_k)$
                        \tcc*{Cf.\ frustum set in \eqnref{frustum_set}}}
                    }
                }{
                    \ForEach{child $o_c$ of $o$}{
                        \Traverse{$x$, $o_c$}\;
                    }
                }
            }
        }
    \end{algorithm}%
    \end{center}%
    We provide the pseudocode in \algref{occ_free}.
    Its centroid-based facing test is a natural approximation for small blocker
    triangles, since only triangles that extent to both sides of the emitter's
    tangent plane can be misclassified.
    The overall runtime complexity
    includes the
    creation of the balanced octree and the precomputations in lines 2 and 3.
    These steps do not increase the overall runtime complexity
    since the tree can be created in $\LO{N\log N}$
    \cite{SundarSampathBiros08}, and the
    bottom-up computation of the per-cluster geometric data as well as
    expansion-related precomputations come with constant cost per
    tree node, i.e.\ $\LO{N}$ overall for these two steps.

    \subsection{Inter-Pass Adjustments and Preparations}
    \seclab{interpass}
    Before we proceed with the second pass, which computes the low-rank
    antiradiosity,
    we consider the inter-pass adjustments and preparations
    that improve upon the following three points.

    (a) Under the assumptions of \secref{adm_formu}, the method of
    \secref{low_rank_occ_free} creates $\LO{N^{3/2}}$ frusta.
    We propose in the following to invoke an adaptive cross approximation to
    reduce the refinement of source clusters and thus the exponent in this
    bound to $\LO{N \log N}$.

    (b) The second pass clusters the antiradiosity targets.
    As the fixed scene geometry is refined, the blocker surfaces, and hence
    their frusta, shrink.
    Smaller frusta are less likely to classify coarse nodes as fully shadowed.
    Consequently, the second pass must descend more frequently,
    and often to deeper levels.
    We reduce this cost below by eliminating boundaries between touching frusta.

    (c) Each far-field frustum emitted by the first pass, which we may call a
    \emph{transport frustum}, has an apex identical to the centroid of its
    source cluster.
    This clustering generates a simplified shadow geometry compared to that of
    all sources individually.
    We may reduce this error by subdividing each source cluster and thus its
    transport frustum into one or more \emph{shadow frusta} that inherit the
    original transport expansion.
    To this end, we introduce a tunable threshold that the user may configure
    empirically to control the error in the shape of the shadows.

    \subsubsection{Adaptive cross approximation for mixed-facing interactions}
    \seclab{aca}
    We say that a source cluster/target query in the first pass is in a
    \emph{mixed-facing situation} if the source cluster is
    distance-admissible with respect to the target \eqnref{dist},
    but full mutual facing cannot be certified \eqnref{facing_mix}.
    This means that the radial part is smooth, but at least one of the positive
    parts of the cosine terms may be only continuous but not differentiable.
    The idea of this section is to exploit the higher regularity of these
    interactions relative to the visibility-induced discontinuities.
    This enables us to compress
    these interactions directly, rather than subdividing them to leaf level.
    Avoiding these subdivisions eliminates a factor $N^{1/2}$ from
    the frustum count, which originally arises from refining the
    one-dimensional manifolds of sign uncertainty (\secref{adm_formu}).

    With mixed facing, we cannot certify smoothness of the radiosity kernel,
    and thus cannot use the multipole-based approximation of
    \secref{multipole}.
    Instead, the idea is to exploit the regularity-induced low-rank
    structure of the respective block in the kernel
    interaction matrix
    $\tilde{\Op{K}}_\mathrm{free}$ \eqnref{occ_free_mats}.
    To this end, we need a method that computes a low-rank approximation of
    blocks in $\tilde{\Op{K}}_\mathrm{free}$ from a small subset of entries.

    Thus, we use a purely algebraic adaptive cross approximation (ACA)
    \cite{Bebendorf00, BebendorfRjasanow03}.
    For a source cluster $A$, let $\mathcal{E}(A) \subset \{1,\ldots,Q\}$ denote
    the index set of the emitting sources contained in $A$.
    Since a mixed-facing situation in the first pass involves only $A$ and a
    single target, the interactions for one such target form only one row
    with respect to the columns $\mathcal{E}(A)$.
    Applying ACA to this single interaction row would therefore not provide
    useful block compression.

    Instead, we batch all mixed facing interactions associated with the same
    source cluster $A$.
    The rows of the resulting block are the targets queued against $A$,
    whose index set we denote by $\mathcal{T}(A) \subset \{1,\ldots,Q\}$.
    For the sake of brevity, we omit the dependence on $A$ in the following.
    Then we want to approximate the application of
    $(\tilde{\Op{K}}_\mathrm{free})_{\mathcal{T},\mathcal{E}} \in
    \R^{|\mathcal{T}| \times |\mathcal{E}|}$ to
    the source density vector $\sigma_{\mathcal{E}} \in
    \R_{> 0}^{|\mathcal{E}|}$.
    For a numerically low-rank block $
    (\tilde{\Op{K}}_\mathrm{free})_{\mathcal{T},\mathcal{E}}$, there are
    matrices $U$ and $V$ such that
    \begin{equation}
	    \eqnlab{lowrankblockr}
        (\tilde{\Op{K}}_\mathrm{free})_{\mathcal{T},\mathcal{E}}
        \approx U V \qquad
        \text{with}\qquad
        U \in \R^{|\mathcal{T}| \times r},\quad
        V \in \R^{r \times |\mathcal{E}|},\quad
        r \ll \min(|\mathcal{T}|, |\mathcal{E}|).
    \end{equation}
    We avoid storing $U$ and $V$ since only the application of the product is
    required.
    Instead, we compute a skeleton, i.e.\ $r$ source indices $\mathcal{J}
    \subset \mathcal{E}$ and weights $z \in \R^r$ such that
    $(\tilde{\Op{K}}_\mathrm{free})_{\mathcal{T},\mathcal{E}}\,
    \sigma_{\mathcal{E}} \approx
    (\tilde{\Op{K}}_\mathrm{free})_{\mathcal{T},\mathcal{J}}\, z$.
    This reduces the application cost of $\LO{|\mathcal{T}|
    |\mathcal{E}|}$ in the dense case to $\LO{r |\mathcal{T}|}$, because
    each target interacts with $r$ actual sources as in P2P.

    We give a brief overview of the ACA approach and the
    specific ACA variant we use.
    Let $Z \coloneqq
    (\tilde{\Op{K}}_\mathrm{free})_{\mathcal{T},\mathcal{E}}$ abbreviate
    the interaction block to be compressed.
    Starting with the initial residual $R_0=Z$, ACA iteratively
    constructs vectors $\{u_n\}_{n = 1}^k \subset \R^{|\mathcal T|}$ and
    $\{v_n\}_{n = 1}^k \subset \R^{|\mathcal E|}$ such that,
    after $k$ steps,
    \begin{equation}
        R_k
        =
        Z - \sum_{n=1}^k u_n v_n^\top.
        \eqnlab{aca_residual}
    \end{equation}

    The idea is to construct $u_{k+1}$ and $v_{k+1}$ from a row and a column
    of $R_k$.
    Given a pivot
    $(i_{k+1},j_{k+1}) \in \{1,\ldots,|\mathcal{T}|\} \times
    \{1,\ldots,|\mathcal{E}|\}$
    with $(R_k)_{i_{k+1},j_{k+1}}\neq 0$,
    we write
    $(R_k)_{\star,j_{k+1}} \coloneqq ((R_k)_{n,j_{k+1}})_{n =
    1}^{|\mathcal{T}|}$ for the $j_{k+1}$-th column of $R_k$, and use the
    analogous notation $(R_k)_{i_{k+1},\star}$ for rows.
    The rank-one cross update is
    \begin{equation}
        u_{k+1} = (R_k)_{\star,j_{k+1}},
        \qquad
        v_{k+1}^\top
        =
        \frac{(R_k)_{i_{k+1},\star}}{(R_k)_{i_{k+1},j_{k+1}}}.
        \eqnlab{gauss}
    \end{equation}
    Hence,
    \begin{equation}
        R_{k+1}
        =
        R_k-u_{k+1}v_{k+1}^\top.
    \end{equation}
    In exact arithmetic, this update sets the selected residual row and column
    to zero.
    The residual matrix $R_k$ is never assembled explicitly. Instead, residual
    rows and columns are evaluated on demand from kernel entries and from the
    previously constructed low-rank factors.

    Once a stopping criterion
    is satisfied, the accumulated
    approximation is
    \begin{equation}
        Z \approx \sum_{n=1}^r u_n v_n^\top =
        (u_1, \ldots ,u_r)
        \begin{pmatrix}
        v_1^\top \\
        \vdots \\
        v_r^\top
        \end{pmatrix}
        =
        U V.
    \end{equation}
    Using the pivot columns $\mathcal{J}=(j_1,\ldots,j_r)$, \eqnref{gauss}
    gives $Z_{\ast, J} =
    U \Lambda$ for the unit upper triangular matrix $(\Lambda)_{p,q} \coloneqq
    (v_p)_{j_q}$.
    Hence, we have $UV\, \sigma_{\mathcal{E}} = Z_{\ast, \mathcal{J}}\, z$ with
    $z \coloneqq \Lambda^{-1} V\, \sigma_{\mathcal{E}}$, which is the skeleton.
    Note that $Z_{\ast,\mathcal{J}}$ consists of $r|\mathcal{T}|$ kernel
    entries, and that $U$ is never formed.
    As each entry of the product $Z\, \sigma_{\mathcal{E}}$, which pivoting and
    stopping below require, costs $|\mathcal{E}|$ kernel evaluations, we
    evaluate it and residual columns only on samples $\mathcal{T}_s
    \subset \mathcal{T}$ and
    $\mathcal{T}_v \subset \mathcal{T} \setminus \mathcal{T}_s$ of bounded size.

    Constructing an ACA of $Z$ with final rank $r$ requires
    $\LO{r(|\mathcal{T}_s| +
    |\mathcal{E}|)}$ kernel evaluations, since each ACA step samples one row
    of $Z$ and one column restricted to $\mathcal{T}_s$.
    The arithmetic cost has an additional factor $r$
    because
    every sampled residual row or column is obtained by subtracting
    the previously computed rank-one updates \eqnref{aca_residual}.
    Hence, the construction runtime is $\LO{r^2(|\mathcal{T}_s| +
    |\mathcal{E}|)}$ plus $\LO{(|\mathcal{T}_s|+|\mathcal{T}_v|)|\mathcal{E}|}$
    kernel evaluations for the products with $\sigma_{\mathcal{E}}$.

    For choosing the pivot, there are partially pivoted and fully pivoted
    strategies \cite{BebendorfRjasanow03}. %
    A fully pivoted ACA step would require searching the largest entry of the
    whole residual matrix.
    This would require access to all residual entries and therefore is not
    suitable for our matrix-free setup, where we avoid sampling the entire
    block.
    Instead, after a residual row has been selected, the pivot column is chosen
    as the column with the largest absolute residual in that row.
    Since only the product with $\sigma_{\mathcal{E}}$ is of interest, the next
    pivot row is the unused row in $\mathcal{T}_s$ with the largest residual
    product $|(R_k\sigma_{\mathcal{E}})_i|$.
    Similar to \cite{BauerBebendorf24}, we use the residual of the matrix-vector
    product for a known source vector.
    However, instead of using this to select blocks for further ACA refinement, we
    employ it directly to approximate the product for a given block.
    If the candidate pivot is zero or too small in magnitude, the algorithm
    restarts the
    search from other candidate rows.

    The stopping criterion is based on sampled residual validation.
    The rows $\mathcal{T}_v$ are never used as pivots.
    After $k$ ACA steps, with pivot columns $\mathcal{J}_k$ and weights
    $z^{(k)}$, we monitor
    \begin{equation}
        e_{\mathcal{T}_v}^{(k)}
        =
        \frac{\Norm{(\tilde{\Op{K}}_\mathrm{free})_{\mathcal{T}_v,\mathcal{E}}\,
                \sigma_{\mathcal{E}}-
            (\tilde{\Op{K}}_\mathrm{free})_{\mathcal{T}_v,\mathcal{J}_k}\,
            z^{(k)}}}{\Norm{(\tilde{\Op{K}}_\mathrm{free})_{\mathcal{T}_v,\mathcal{E}}\,
            \sigma_{\mathcal{E}}}}.
    \end{equation}
    The block is accepted once $e_{\mathcal{T}_v}^{(k)}$
    satisfies the prescribed tolerance.
    If the ACA does not achieve the prescribed tolerance, the compression is
    rejected.
    The sampled residual stopping criterion is similar to
    \cite{HeldringUbedaRius21}, but samples the product instead of matrix
    entries.

    In our application, we are not strictly covered by existing theory, but
    similar operators have been treated successfully in practice
    \cite{BebendorfRjasanow00}, taking jumps in the normal field into account.
    In effect, our (numerical) rank may increase over \eqnref{lowrankblockr}.
    Since the nonsmoothness is localized to lower-dimensional grazing sets, we
    still expect many admissible blocks to have a reduced numerical rank.
    Therefore, we apply ACA heuristically and validate the resulting
    approximation by
    sampling. If we detect that the ACA compression becomes insufficient, we
    subdivide the source cluster or for sufficiently small blocks fall back to
    dense block evaluation.
    To this end, we assume that the rank and the number of subdivisions are
    bounded independently of $N$, as the first-pass timings in \secref{asymp}
    support.

    In summary, the ACA procedure provides a practical matrix-free treatment of
    mixed-facing interactions that avoids excessive refinement, thus reducing
    the frustum count, and otherwise keeps the method unchanged.

    \subsubsection{Union of frusta using face adjacency}
    \seclab{frusta_union}
    For the second pass, we build an oracle that classifies the quadrature
    points in a target node as fully shadowed, fully unshadowed, or partially
    shadowed.
    This is necessary because the second pass evaluates the low-rank sparsity
    pattern induced by the occlusion-free pass \secref{occ_free}.
    It retains
    the source clustering from the first pass and additionally clusters
    the antiradiosity targets.

    As a result, shadow tests must be performed not only for individual
    antiradiosity targets,
    but also for antiradiosity target clusters.
    When a fixed geometry is refined, the blocker surfaces shrink,
    and so do the
    frusta generated from them.
    Consequently, the sparsity pattern induced by the frusta becomes
    increasingly fragmented.
    As refinement proceeds, fewer coarse antiradiosity target clusters are
    entirely contained in a single frustum, making them less likely to be
    accepted as fully shadowed.

    Therefore, we use the face adjacency of the blocker surfaces to
    group, for each source cluster, the blocker faces into connected components.
    For each source cluster and each connected component of blocker surfaces,
    we then use the union of the corresponding frusta.
    Besides reducing fragmentation, this also avoids artificial internal shadow
    boundaries between frusta that belong to the same blocker component.
    Since the virtual apex is fixed for each source cluster,
    the frusta associated with one source cluster can be represented by an
    angular test, followed by a depth test.
    This yields an efficient shadow oracle for the resulting union of frusta,
    which is generally more complex and non-convex.
    This oracle classifies the quadrature points in the target node as
    disjoint, contained, or partially contained with respect to the union.

    Let us consider a source cluster with virtual apex $q\in\R^3$ and $I\in\N$
    blocker surfaces $\{X_i\}_{i=1}^I$.
    Each blocker surface is assumed to be a planar and convex polygon with
    vertices
    $\{v_j^{(i)}\}_{j=1}^{m_i}$ for $i\in \{1, \ldots, I\}$,
    as introduced in \secref{antirad_disc}.
    The blocker surfaces, and hence the corresponding frusta, are determined by
    the first pass, including the ACA adjustment described in the preceding
    section.
    For a blocker surface $X_i$, we define the associated frustum with
    respect to the source cluster $Q$ by $\mathcal{F}_{X_i, Q}(x_i,q)$, where
    $x_i \in X_i$, using the frustum set definition \eqnref{frustum_set}
    with the source cluster represented by its virtual apex $q$.
    The goal of this section is to efficiently query the relation of a point or
    a set of points to the union of frusta for a fixed source cluster,
    i.e.\ the set $\mathcal{F}_Q \coloneqq \bigcup_{i=1}^I \mathcal{F}_{X_i,
    Q}(x_i,q)$.

    We begin by formulating the setup for the angular test for this
    union of frusta.
    We choose a projective chart on the rays originating from the apex $q$ and
    passing through the union of blocker surfaces.
    This chart maps points in $\R^3$ to a two-dimensional chart plane, where
    the angular relation to the frusta union $\mathcal{F}_Q$ can be tested.

    Let $q_X \in \R^3$ be the centroid of all blocker vertices, and assume
    $q_X \ne q$.
    We define the view direction
    $\Vector{v} \in \Sph^2$
    and the signed distance function from the source cluster's virtual apex
    $d\ \colon \R^3 \to \R$ as
    \begin{equation}
        \Vector{v} \coloneqq \frac{q_X - q}{\Norm{q_X - q}} \qquad
        \text{and}\qquad
        d(x) \coloneqq \langle \Vector{v}, x - q \rangle.
    \end{equation}
    The chart plane is given by $\Pi \coloneqq \{p\in\R^3 \colon
    \langle \Vector{v}, p - q \rangle = \Norm{q_X - q} \}$.
    We choose orthonormal axes
    $e_1, e_2 \in \R^3$ spanning this plane.
    For points $x\in\R^3$ with positive chart-normal depth $d(x) > 0$
    the central projection $c(x)$ onto $\Pi$
    and the associated two-dimensional chart coordinates $C(x) \in \R^2$ are
    defined by
    \begin{equation}
        c(x) \coloneqq q + \frac{\Norm{q_X - q}}{d(x)} (x - q),\qquad
        C(x) \coloneqq (\langle c(x) - q_X, e_1 \rangle, \langle c(x) - q_X,
        e_2 \rangle)^\top.
        \eqnlab{central_proj}
    \end{equation}
    Using the chart coordinate map $C$, we represent the
    angular blocker union as a two-dimensional set.
    Each blocker surface is projected
    onto the chart plane, resulting in the polygon
    \begin{equation}
        A_i \coloneqq \operatorname{conv}(C(v_1^{(i)}),\ldots,C(v_{m_i}^{(i)}))
        \subset \R^2,
    \end{equation}
    and the angular union is
    \begin{equation}
        A \coloneqq \bigcup_{i=1}^I A_i \subset \R^2.
    \end{equation}
    Thus, the angular component of the frustum-union query can be evaluated
    by projecting the point, or a conservative support representation of
    a target node, onto the chart plane and testing its relation
    to the two-dimensional union $A$.

    Next we need to extend our approach by the depth information to ensure
    that we actually query the given union of frusta $\mathcal{F}_Q$.
    To this end, we seek a method that avoids tracing rays through
    blocker surfaces but can work per blocker surface.
    Thus, we exploit the observation that the reciprocal
    chart-normal depth $\zeta(x) \coloneqq 1 / d(x)$ is affine linear
    on each projected planar polygon as long as its supporting plane does not
    contain the virtual apex $q$.
    The intuition behind this is that a planar polygon is affine linear and
    the projection \eqnref{central_proj} divides by $d(x)$.
    Hence, the projection result remains affine linear in the reciprocal depth.
    This is similar to the observation in \cite{Blinn92} about
    perspective-correct interpolation.

    Then $\zeta_i(x)$ is the reciprocal depth of the unique
    point on $X_i$ that lies on the ray from the virtual apex $q$ through the
    chart coordinate $\hat{x}\in\R^2$.
    This function is affine linear in the chart coordinates, i.e.\
    there exist $a_i$, $b_i$, $c_i\in\R$ for each blocker surface $X_i$
    such that
    \begin{equation}
        \zeta_i(\hat{x}) = a_i \hat{x}_1 + b_i \hat{x}_2 + c_i.
    \end{equation}
    Now we can exploit that a point $t\in\R^3$ is shadowed if and only
    if
    \begin{equation}
        \exists i\in\{1,\ldots,I\} \colon C(t) \in A_i,\quad
        \zeta(t) < \zeta_i(C(t)).
        \eqnlab{depth_test}
    \end{equation}
    Thus, we can perform efficient depth tests by adding the
    projected blocker surfaces to a bounding volume hierarchy such that for
    each depth test we obtain a set of candidate blocker surfaces for which
    we use the affine linear inequality \eqnref{depth_test}.

    In practice, we want to check for a target node its classification
    against $\mathcal{F}_Q$.
    For such a target node, we require a conservative support representation
    $K \subset \R^3$
    that we can project efficiently onto the chart plane.
    Moreover, we require for the projection image $C(K)$ that we can compute
    efficiently a convex polygon $P$ with $C(K) \subseteq P.$
    Then the classification can be performed by efficient polygon intersections,
    differences and evaluations of affine functions at vertices to
    evaluate the extrema of the relevant reciprocal depth functions over
    polygons on the chart plane.
    \nocite{GilliesVanDerWelVandenBosscheEtAl25}

    \subsubsection{Shadow-driven refinement}
    \seclab{shadow_refinement}

    Far-field frusta of the first pass have a virtual apex that, in general,
    differs from the physically accurate shadow geometry, since the exact
    shadow geometry would require a separate frustum for each emitter in the
    source cluster.
    Therefore, we subdivide the far-field transport frusta induced by the
    first pass based on an error estimate.
    The resulting frusta are called shadow frusta and inherit the original
    transport expansion.
    The error estimate must bound how far the shadow boundary can move if
    the light is instead emitted from another point in the cluster.
    The mathematical details and the proof for this section are provided in
    \secref{proof_shadow_err}.

    For the error estimate, we begin with a setup as in \figref{frustum_plane}
    with a source point $y$ and a blocker surface $X$.
    Let us consider a shifted source point $y + \delta \in \R^3$.
    The first relevant error is the rotation angle $\theta_e \in
    [0,\pi/2]$ of the pyramid side plane about the fixed blocker edge $e$.
    We denote the distance of the source point $y$ to the edge line by $d_e$.
    The directional extent of the source cluster along the normal of the
    pyramid plane is denoted by $s_{\perp,e}$, while its extent
    along the orthogonal direction from the edge line to $y$ is denoted by
    $s_{\parallel,e}$.
    We assume $d_e > s_{\parallel, e}$ for each blocker edge.
    This condition holds whenever a bounding ball centered at $y$ lies strictly
    in front of the blocker plane.
    Since the sources lie at a positive distance from the blocker plane,
    sufficient cluster subdivision ensures this separation.
    Then we obtain the bound
    \begin{equation}
        \theta_e \leq \overline{\theta_e} =
        \arctan\left( \frac{s_{\perp,e}}{d_e - s_{\parallel,e}} \right).
        \eqnlab{shadow_rotate}
    \end{equation}
    We see that the rotation of the pyramid side plane increases with a larger
    source spread along the side plane's normal and as the distance between the
    source cluster and the line through $e$ decreases.
    The latter can be understood as an increasing sensitivity to the
    source spread in the numerator.

    How far the shadow boundary moves depends on $\theta_e$ as well as on
    the extent of the scene before the rotated side plane intersects the scene
    geometry.
    We denote by $h$ the extent of the scene's AABB in the shadow direction,
    i.e.\ opposite to the blocker normal.
    Since the actual shadow boundary direction may deviate from the axis of
    $h$, the shadow direction also influences the error.
    Thus, we denote the angle between these two directions by
    $\gamma$ and define $c \coloneqq \cos \gamma$ and $k \coloneqq \sin \gamma$.
    We bound the angular displacement $p_e$ for the edge $e$, as seen from
    the source point $y$, by
    \begin{equation}
        p_e \leq \overline{p_e} = \max (\beta_e^+, \beta_e^-) \qquad
        \text{for}\qquad \beta_e^\pm \coloneqq \begin{cases}
        \arctan \left( \frac{h \tan \overline{\theta_e}}{d_e (c\pm k
        \tan \overline{\theta_e}) + h}
        \right),\quad &\text{if}\ c \pm k \tan \overline{\theta_e} > 0,\\
        \frac{\pi}{2} - \gamma,\quad &\text{otherwise}.
        \end{cases}
        \eqnlab{shadow_pointwise}
    \end{equation}
    Here, angular displacement is the displacement transverse to the actual
    pyramid side plane.
    Away from grazing, this bound shows that the angular displacement vanishes
    if there is no geometry behind a blocker surface, i.e.\ $h \to 0$.
    In contrast, a scene with a large depth behind the blocker allows the
    rotation to fan out, causing the actual displacement to approach
    $\theta_e$.
    The sign difference in the $\beta_e$ terms accounts for the direction in
    which the pyramid plane is rotated.
    In the case $\beta_e^\pm = \pi/2 - \gamma$, the shadow direction may be
    parallel to the blocker, and thus we use a bound independent of $h$.

    It remains to combine the per-edge estimates \eqnref{shadow_pointwise} to bound
    the angular displacement for each blocker.
    To this end, we need to estimate the angular edge length $\alpha_e$ as seen
    from the source, which we do using the physical edge length $|e|$
    and the distance $d^{(s)}_e$ between the source cluster and the finite edge
    segment.
    Thus, we formulate our criterion for sufficient accuracy given a point-wise
    tolerance $\tau_{\mathrm{p}}$ and a solid angle tolerance
    $\tau_\mathrm{s}$ as
    \begin{equation}
        \sum_{e} \overline{\alpha_e} \max (\overline{p_e} - \tau_{\mathrm{p}},
        0) \leq
        \tau_\mathrm{s}
        \qquad \text{with}\qquad \alpha_e \leq \overline{\alpha_e} =
        \min \left( \pi, \frac{|e|}{d^{(s)}_e} \right).
        \eqnlab{shadow_estimate}
    \end{equation}
    If the given criterion is not met, the associated source cluster must be
    refined.
    For each source point in the cluster, \eqnref{shadow_estimate} ensures that
    the transverse angular displacement of the shadow
    boundary remains within $\tau_\mathrm{p}$ everywhere except on a set with
    solid angle at most $\tau_{\mathrm{s}}$.

    Overall, this section provides a conservative estimate of the
    shadow-geometry error, which can be applied to each potential
    interaction between a source cluster and a blocker surface.
    Note that we have merged frusta (\secref{frusta_union}), which tames
    artificial contributions to \eqnref{shadow_estimate}.
    Since all three estimates \eqnref{shadow_rotate},
    \eqnref{shadow_pointwise} and \eqnref{shadow_estimate} depend only on
    the underlying scene geometry and not on the refinement of the scene mesh,
    the number of cluster subdivisions required to achieve a prescribed
    accuracy $(\tau_{\mathrm{p}}, \tau_{\mathrm{s}})$ is independent of the
    number of polygons $N$.

    \subsection{Second pass: Occlusion by Antiradiosity}
    \seclab{occ}
    With \algref{occ_free} and the preparations in \secref{interpass}, we are
    in the position to compute a hierarchical low-rank approximation to the
    discrete antiradiosity operator as introduced in \eqnref{antirad_op_mat}.
    The crucial part for the runtime complexity of the second pass and thus for
    the complete solver is that we reduced the number of frusta by the ACA
    compression of \secref{aca} to $\LO{N \log N}$, with $\LO{N \log N}$
    runtime for the first and inter pass.

    We give two increasingly efficient algorithms.
    First, we present a tailored FMM for antiradiosity employing the source-
    and target-clustered fast summation method of \secref{multipole}.
    Second, we accelerate the second pass to an $\LO{N \log^2 N}$ algorithm
    using QMC, exploiting our antiradiosity reformulation.

    \subsubsection{A tailored FMM for antiradiosity}
    \seclab{antirad_fmm}
    The idea is to search the low-rank frusta computed during the
    occlusion-free pass top-down in the octree of multipole expansions
    computed in \algref{occ_free}.
    This way we exploit the occlusion-free low-rank structure by reusing
    the underlying interactions as well as the same octree encoding
    the expansion hierarchy.

    Searching a frustum means determining its relation to a given octant;
    the possible relations are contained, intersecting and disjoint.
    An octant that is disjoint from the frustum is not in the shadow and the
    corresponding matrix entry in \eqnref{antirad_op_mat} is 0. Hence,
    there is no interaction.
    If an octant is contained in a frustum, it means all targets inside the
    octant are shadowed and we compute the interaction using the associated
    source, i.e.\ a source cluster for $\mathcal{F}_\mathrm{far}$ and a source
    point for $\mathcal{F}_\mathrm{near}$.
    For $\mathcal{F}_\mathrm{far}$, we use M2L to compute the contribution to
    the target octant in $\LO{1}$.
    We cull by \eqnref{non_facing} when possible.
    If facing remains uncertain, we refine the source or target cluster and
    evaluate unresolved leaf pairs directly.
    After ACA there are $\LO{N \log N}$ frusta (\secref{aca}).
    Each frustum cuts the target surface transversely along a bounded number of
    curves, which gives $\LO{N^{1/2}}$ visits per frustum on a quasi-uniform
    mesh.
    Together with resolving facing the total traversal work is $\LO{N^{3/2}
    \log N}$.
    In contrast to classical FMM, we do not restrict M2L to interactions of
    clusters on the same tree level. This works since the
    translation formulated in \eqnref{m2l} does not assume anything about the clusters'
    levels.
    After all interactions have taken place the final target point
    contributions are
    obtained by applying L2L and L2T in a top-down tree traversal as introduced
    in \secref{multipole}.
    For $\mathcal{F}_\mathrm{near}$, the near-field frusta, which have a single
    source point, require an additional operator extending the standard FMM
    workflow to convert the source point's potential to a local expansion.
    \begin{description}
        \item[P2L] Given a single source point $y\in\R^3$ and a source density
        $\sigma\in\R^{15}$,
        compute the $\alpha$ and $g$ sum in \eqnref{fast_far_radial}
        for a target cluster with center $c_t$,
        \begin{equation}
            \ell(c_t) = C(c_t) \, (g_i(y,c_t)\sigma)_{i=1}^M.
            \eqnlab{p2l}
        \end{equation}
    \end{description}
    Thus, for the case of a contained octant we proceed completely analogously
    to the far-field frustum case by replacing M2L with P2L.

    The remaining case is that the frustum intersects the octant's boundary.
    Then not all targets in the octant should receive the source
    contribution and we must subdivide the target octant and proceed
    recursively on the child octants.
    Contained and disjoint child octants are treated as above.
    Only if subdivision reaches leaf level and the leaf still intersects the
    frustum boundary, must we filter the interaction by the target
    points inside the respective frustum, while applying M2T and P2P,
    respectively.
    The resulting antiradiosity traversal and interaction logic is illustrated
    in \figref{second_pass}.
    A correct traversal includes a deduplication mechanism, which is discussed
    in the following section.
    \begin{figure}
    \centering%
    \begin{subfigure}{0.3\textwidth}
        \centering
        \includegraphics[width=\linewidth]{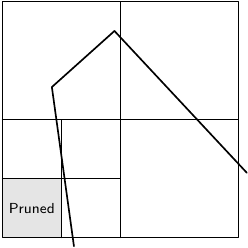}
        \caption{}
    \end{subfigure}
    \hspace{1em}
    \begin{subfigure}{0.3\textwidth}
        \centering
        \includegraphics[width=\linewidth]{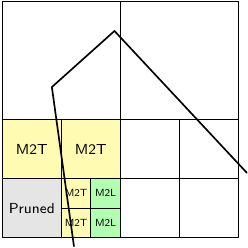}
        \caption{}
    \end{subfigure}
    \hspace{1em}
    \begin{subfigure}{0.3\textwidth}
        \centering
        \includegraphics[width=\linewidth]{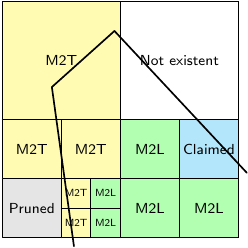}
        \caption{}
    \end{subfigure}
    \caption{A top-down octree traversal and interaction example for the
        second pass traversal (\secref{antirad_fmm}).
        This example focuses on one far-field frustum and
        shows a part of the octree of antiradiosity targets.
        (a) The cross section of a subtree root that intersects a frustum.
        The recursive subdivision of octants intersecting the frustum
        boundary.
        Octants that are disjoint from the frustum are pruned.
        (b) Masked M2T operations are performed on leaves and M2L on
        contained non-leaf octants.
        (c) Octants may not exist since empty octants are not stored
        and octants may be already claimed by an ancestor source node.%
    }%
    \figlab{second_pass}%
    \end{figure}

    \subsubsection{FMM interaction deduplication by guard sets}
    \seclab{dedup}
    For the algorithm in \secref{antirad_fmm}, we must consider that, as
    already noted when we introduced the frusta, it is crucial that these are
    disjoint for each source appearing in the first pass.
    Otherwise, we would overshadow some shadow regions.
    Additionally, computing frusta from multilevel interactions
    may cause overshadowing.
    This occurs if a descendant of a source cluster interacts with a closer
    target, creating a frustum that overlaps that of its ancestor cluster.
    Our antiradiosity formulation accommodates this in principle by
    the function $\varphi$ in \eqnref{dedup} and the set $\mathcal{B}_{jl}$ in
    \eqnref{blocker_set}, respectively.

    Both have a naive runtime complexity of $\LO{N}$, which is
    prohibitively large per interaction.
    For the algorithm, the key observation is that each
    antiradiosity entry in \eqnref{antirad_op_mat} is independent of which
    unique blocker is chosen.
    Thus, we can use the first blocker in the traversal order of the second
    pass.

    We achieve this by efficiently storing, for each source cluster, target
    points that have been visited during the second pass traversal.
    The stored information, called \emph{guard sets}, is then consulted
    to guarantee that the source clusters for each target point form a
    partition, preventing an exhaustive unique blocker search.

    To this end, we sort the interactions, i.e.\ the first-pass traversal
    results being cluster-point pairs $(A_i,t_i)$, coarsest to finest with
    respect to the clusters.
    The sorting of these $\LO{N \log N}$ pairs is sub-asymptotic to the
    antiradiosity solver.
    Because of the sorting the guard sets can be initialized during the
    traversal, i.e.\ when a cluster $A_i$ is visited for the first time it is
    initialized with its direct ancestor's guard set.

    As described in \secref{antirad_fmm}, the targets in the second pass are,
    in general, antiradiosity target clusters, so preserving clustering for the
    guard sets is crucial.
    We exploit that clusters are octree nodes and that we can
    sort the points in Morton order \cite{Morton66}.
    Each node is then represented by a half-open Morton interval, which
    the treap data structure \cite{SeidelAragon96} stores.
    This representation maintains clustering and allows efficient queries to
    the guard sets.

    \subsubsection{Acceleration by a provably convergent QMC method}
    \seclab{qmc}
    Our reformulation of the radiosity equation \eqnref{antirad_iter} permits
    the use of QMC quadrature to compute occlusion in $\LO{N \log^2 N}$,
    thereby achieving the full radiosity solution with an
    asymptotic improvement by the factor $N^{1/2}$.
    Additionally, our method comes with a provable convergence uniform under
    mesh refinement.
    Here the mesh comes from an approximated scene $S_h\subset \R^3$ consisting
    of finitely many surface patches $X_h$, each obtained by a global
    triangulation
    $\mathcal{T}_h$.
    The mesh parameter $h$ controls $X_h$ approximating a smooth
    patch $X$ for each of the finitely many patches.

    Using QMC in the second pass means to replace the top-down tree
    traversal of \secref{antirad_fmm} by computing occlusion directly as QMC
    quadrature of the occluded radiosity transport.
    Thus, we replace the top-down tree traversal by integrating
    the occlusion directly to compute a fractional occlusion, i.e.\
    the fraction of light that is blocked.
    In the inter pass we leave out the union of frusta of
    \secref{frusta_union} since frusta are not explicitly used as geometric
    search objects.
    Moreover, we skip the shadow
    refinement of \secref{shadow_refinement} because the accuracy of shadow
    geometry is solely controlled by the QMC quadrature.

    This is possible because our new radiosity reformulation provides a way
    to prove a mesh-uniform quantitative QMC error bound, cf.\
    \thmref{qmc_bound}.
    We establish this uniformity despite the presence of jumps
    in the kernel due to a piece-wise normal field, jumps in the piece-wise
    radiosity iterate $B_h$, and the use of approximate source and occluder
    geometry.
    Our reformulation models the occlusion as an indicator function of frusta,
    which allows us to control the complexity of visibility by controlling
    the complexity of the boundary set.
    The obtained error bound is applicable beyond our concrete method and
    using occlusion by negative light since we provide a deterministic
    quantitative error bound for the approximation of the classical radiosity
    transport integral \eqnref{op_formu}.

    Computing the QMC quadrature is substantially simpler than the
    frustum-based tree traversal in \secref{antirad_fmm}.
    It is based on integrand evaluations on suitably chosen points in the
    integration domain.
    The triangles of each first-pass cluster are projected along their dominant
    axis, i.e.\ their normal bins, cf.\ \secref{admissibility}.
    Then we scale the precomputed Sobol' points from the unit square
    \cite{BratleyFox88} to the bounding rectangle of the projection.
    Each point samples all triangles whose projections contain it.
    Points outside of all triangles contribute nothing.
    We weight the samples by the ratio of the surface area to the projected
    area, i.e.\ the Jacobian factor in \eqnref{qmc_int_trafo}.
    For each record, we approximate both integrals in \eqnref{fractional_vis}
    using the same weighted samples.
    We use ray intersection tests accelerated by a
    bounding volume hierarchy to identify the samples whose sightlines to the
    target are blocked, and thus only count in \eqnref{fractional_vis}'s
    numerator.
    This results in an estimate of the fraction of blocked transport.
    By a precomputed bounding volume hierarchy this can be done in $\LO{\log
    N}$ on average per sample point \cite{MeisterOgakiBenthinEtAl21}.
    This is the standard average-case model of ray tracing, but not a
    worst-case bound.
    It requires that the hierarchy has logarithmic depth, and a ray that crosses
    the scene almost tangentially intersects only a bounded number of nodes per
    tree level, while rays grazing over a long stretch are more expensive but
    rare.
    Hence, for a fixed accuracy, i.e.\ number of sampling points, the second
    pass has a runtime footprint of $\LO{N \log^2 N}$.
    We state this as \thmref{qmc_asymp}.
    \begin{thm}[Asymptotic complexity of a QMC-based radiosity iteration]
        We assume that the occlusion query for a single ray in a bounding
        volume hierarchy over $N = \#\mathcal{T}_h$ triangles costs $\LO{\log
        N}$ on average over the queries issued by the solver, as in usual ray
        tracing \cite{MeisterOgakiBenthinEtAl21}, and the heuristic ACA
        assumptions of \secref{aca}.
        Then the radiosity solver of \secref{solver} with the QMC-based second
        pass of this section has an average runtime in $\LO{L N \log^2 N}$ and
        a memory footprint in $\LO{N (\log N + L)}$,
        where $L$ is the number of low-discrepancy points per fractional
        occlusion estimate.
        \thmlab{qmc_asymp}
    \end{thm}
    \begin{proof}
        The creation of the bounding volume hierarchy costs $\LO{N\log
        N}$ and $\LO{N}$ storage \cite{MeisterBittner16,
        MeisterOgakiBenthinEtAl21}.
        We begin with the QMC-based second pass.
        Computing the point set $P_L$ requires $\LO{L}$ runtime  and storage
        \cite{BratleyFox88}.
        Mapping $P_L$ to the $\LO{N}$ source clusters, each with $\LO{L}$
        sample points, results in $\LO{N L}$ points.
        For each point a search determines in $\LO{\log N}$ the containing
        triangle, which is possible by the 2:1 balanced octree of depth
        $\LO{\log N}$, cf.\ \secref{occ_free}.
        Hence, the mapping cost is $\LO{L N \log N}$ of runtime, while the
        memory footprint is $\LO{LN}$.

        Each of the $\LO{N\log N}$ first-pass records applies \eqnref{qmc} with
        $\LO{L}$ samples each requiring one ray query, which results in
        $\LO{L N \log^2 N}$ of runtime cost.
        Hence, the QMC-based second pass costs $\LO{L N \log^2 N}$ runtime and
        $\LO{N (\log N + L)}$ storage.
        Since the first and inter passes have runtime and memory footprint of
        $\LO{N \log N}$ the statement follows.
    \end{proof}

    For the error analysis, we consider a source patch $X_h$ with a
    parametrization $\Phi_h \colon [0,1]^2 \to X_h$ as in \defnref{qmc_adm}.
    As in \secref{qmc_integrand}, pulling back its transport integral to the
    unit square gives
    \begin{equation}
        I_h(z) \coloneqq
        \int_{X_h} B_h(y) H(z,y)k(z,y, \Vector{n}_h(y)) 1_{O_h(z)}(y)
        \Diff{\mathcal{S}(y)}
        =
        \int_{[0,1]^2} f_{z,h}(u)
        1_{A_h(z)}(u) \Diff{u},
        \eqnlab{qmc_pullback}
    \end{equation}
    where $z\in \R^3$ is the fixed target point, $B_h$ the radiosity iterate
    piece-wise per triangle, $\Vector{n}_h$ the normal
    field piece-wise per triangle, and
    $O_h(z) = \{y\in S_h\, \colon z \in \mathcal{F}_{\hat{X},Y}(\varphi(y,z),y)
    \}$ the occlusion set induced by our frusta
        formulation.
    After the pullback, we have the piece-wise function $f_{z,h}$ being the
    transport integrand scaled by the area term, and the mapped occlusion set
    $A_h(z) \coloneqq \Phi_h^{-1}(O_h(z) \cap X_h)$.
    Then the QMC quadrature of $I_h(z)$ for a deterministic point set
    $P_L\coloneqq\{u_1,\ldots,u_L\} \subset [0,1]^2$ is
    \begin{equation}
        Q_{L,h}(z) \coloneqq \frac{1}{L} \sum_{i=1}^{L} f_{z,h}(u_i)
        1_{A_h(z)}(u_i).
        \eqnlab{qmc}
    \end{equation}

    The QMC error bound holds under reasonable regularity assumptions
    on the mesh and the underlying geometry that we state formally
    in \secref{qmc_assum}.
    The geometry is given as defined for \eqnref{radiosity} by a finite union
    of smooth surface patches, which may have an overlapping boundary.
    Since our error bound is mesh-uniform, we, in particular, impose
    assumptions on the underlying scene geometry.
    Namely, we assume that the contour generator of each blocker as seen from a
    fixed viewpoint
    $z$, i.e.\ the set of points where rays from $z$ are tangent to the
    blocker, is regular.
    This means that this contour is a finite union of $C^1$ curves, and the
    grazing is nondegenerate, i.e.\  when moving away from the contour on the
    blocker surface, the rays cease to be tangent at a controlled rate.
    Such a contour generator is typical for general scenes away from
    exceptional viewing configurations.

    The mesh induces an approximation of the scene and is assumed to be a
    conforming and consistently oriented triangulation $\mathcal{T}_h$.
    This triangulation must preserve the geometry's topology and approximate
    positions and normals locally to first order, as well as avoid arbitrarily
    thin triangles with respect to their diameter.
    These assumptions are typically satisfied by sufficiently fine surface-mesh
    triangulations such as shape-regular interpolatory methods
    \cite{DziukElliott13}.
    Additionally, mesh refinement must not create an increasingly complex
    discrete contour-boundary set, i.e.\ mesh edges that can contribute to the
    shadow boundary when viewed from $z$.
    The number of such edges may grow under refinement, but their
    total length must remain uniformly bounded under mesh refinement.
    This is a reasonable assumption for a regular
    contour generator and boundary geometry, where these curves are approximated
    by nonoscillatory polygonal chains of bounded length.

    We further assume a restricted complexity of intersections between
    the interiors of source and blocker surface patches.
    Such intersections are only allowed at finitely many
    tangential contact points, with no additional interior-interior or
    transverse crossings introduced under mesh refinement.
    Intersections with blocker boundaries are not restricted by this assumption.
    This is a natural assumption for consistent scenes where distinct patches
    do not cross each other in the interior.
    Finally, we impose that, for a fixed viewpoint $z$, the number of
    intersections of a ray through the approximated source patches $X_h$
    remains uniformly bounded under mesh refinement for almost all ray
    directions.
    This is a reasonable assumption since it means that the source and its
    approximation are not allowed to be arbitrarily folded along the view ray.

    Now we are in the position to state our novel QMC error bound.
    \begin{thm}[Deterministic mesh-uniform QMC error bound]
        \thmlab{qmc_bound}
        As in this section, we denote by $S_h$ a scene approximation
        obtained by a global triangulation $\mathcal{T}_h$, by $X$ a smooth
        source surface patch and by $X_h$ its approximation obtained by
        $\mathcal{T}_h$.
        Let
        \begin{equation}
            \mathcal{D}_z(\{(S_h,\mathcal{T}_h)\}_{h\in(0,h_0]}, X,
            \{X_h\}_{h\in(0,h_0]})
        \end{equation}
        be a QMC-admissible scene approximation at target point
        $z\in\R^3$, which does not lie in an occluder, as
        defined in \defnref{qmc_adm}.
        This includes the described geometry and mesh assumptions.
        In particular, the preservation of the geometry's topology supplies the
        uniform  correspondence map $p_h^X \colon X_h \to X$.
        Let $B\geq0$ be a bounded and Lipschitz continuous function on $X$.
        Let $B_h\geq0$ be a piecewise-constant radiosity iterate on $X_h$ such
        that
        \begin{equation}
            \forall T \in \mathcal{T}_h(X) \colon \sup_{y\in T} |B_h (y) -
            B(p_h^X(y))| \leq C_B h_T
            \eqnlab{pcw_approx}
        \end{equation}
        with $C_B > 0$ independent of $h$ and $T$.
        Moreover, the target point $z$ is uniformly separated from the
        approximate source patch $X_h$, i.e.\
        \begin{equation}
            \inf_{h\in(0,h_0]} \inf_{y\in X_h} \Norm{y-z} \geq \delta_z > 0.
            \eqnlab{src_target_sep}
        \end{equation}

        Then there exist $\bar{h}\in(0,h_0]$ and $C(z) > 0$, independent of
        $h$, $L$, and the number of mesh triangles such that
        \begin{equation}
            \sup_{h\in(0,\bar{h}]} |Q_{L,h}(z) - I_h(z)| \leq C(z)
            \sqrt{D^\ast_L(P_L)}
            \eqnlab{qmc_bound}
        \end{equation}
        for any
        point set $P_L = \{u_1,\ldots,u_L\} \subset[0,1]^2$, where
        $D_L^\ast(P_L)\coloneqq\sup_{(a,b)\in[0,1]^2}
        \left|L^{-1} N_{P_L}([0,a)\times[0,b)) - ab\right|$
        is the two-dimensional star discrepancy, and
        $N_{P_L}(A) \coloneqq \#\{l\in\{1,\ldots,L\} \colon u_l\in A\}$.
    \end{thm}

    The proof is provided in \secref{proof_qmc}.
    The error bound \eqnref{qmc_bound} becomes practical if we choose a
    suitable low-discrepancy point set, e.g.\ the first $L$ points of the
    two-dimensional Sobol' sequence \cite{Sobol67},
    which satisfy $D_L^\ast(P_L) \leq  \tilde{C} (\log L)^2 / L$
    \cite{FaureLemieux17}.
    Hence, we obtain the following corollary.
    \begin{cor}
        Under the assumptions and with the notation of \thmref{qmc_bound}, it holds
        for $L \geq 2$,
        \begin{equation}
            \sup_{h\in(0,\bar{h}]} |Q_{L,h}(z) - I_h(z)| \leq
            \hat{C}(z)\frac{\log L}{\sqrt{L}}
        \end{equation}
        with $\hat{C}(z) \coloneqq C(z) \sqrt{\tilde{C}}$ for choosing the
        first $L$ points of the two-dimensional Sobol' sequence as $P_L$.
        \corrlab{qmc_conv}
    \end{cor}

    \begin{rem}[QMC mapping in the algorithm]
        On a source patch whose dominant-axis projection is injective, the
        sampling method of \secref{qmc} uses projected coordinates for the
        parametrization and zero contributions outside of the projected patch.
        This is natural for clusters containing a small portion of a smooth
        surface.
        Its projected outline includes cuts made by octant and
        normal bin assignment as well as the inherited patch boundary.
        If this outline consists of a bounded number of curves
        of bounded total length in the rescaled rectangle, the area within
        distance $r$ of the outline is $\LO{r}$ uniformly under refinement.
        The cuts then contribute a boundary term of the same order as the
        shadow outlines in the proof of \thmref{qmc_bound}, and thus the
        theorem applies to the mapping of \secref{qmc}.
    \end{rem}

    This gives us a quantitative error bound, which holds deterministically for
    all $L\geq 2$, overcoming the loss of regularity due to occlusion by
    taming the occlusion terms using the regularity of the scene's geometry and
    mesh.
    The error bound applies point-wise in the target point $z$ to a
    mesh-discretized radiosity transport integral.

    \section{Numerical Results}
    \nocite{KailasaWangBarbaEtAl22}
    In this section, we evaluate both methods numerically.
    They differ in their second pass, i.e.\ the frustum-based and QMC-based
    pass.
    We address their accuracy by comparing against closed-form reference
    solutions for occluded scenes.
    To this end, we test single light bounces, including approximating scene
    geometry, as well as the convergence to the equilibrium described by
    \eqnref{radiosity}.
    We measure the runtime and work counts for curved scenes with complex
    shadows to verify the predicted complexity, and close by showing
    visualization results.
    \subsection{Error analysis}
    To analyze the error of our method, we first provide an overview of the
    different sources of error, as follows.
    \begin{enumerate}[label=\textbf{(\alph*)}]
        \item The underlying scene geometry is approximated by planar and convex
        polygons; cf.\ \secref{antirad_disc}.
        \item The discretization of the antiradiosity iteration using a
        quadrature rule introduces a quadrature error, cf.\
        \secref{antirad_disc} as well.
        \item The antiradiosity iteration \eqnref{antirad_iter} is terminated
        after a fixed number of iterations or when the non-absorbed
        radiosity falls below a relative threshold.
        \item Each iteration includes a low-rank approximation of the
        radiosity transport in the first and second pass, cf.\
        \secref{occ_free} and \secref{occ} respectively.
    \end{enumerate}
    In our implementation we use adaptive triangular meshes, applying a
    one-point centroid quadrature to each inherently convex and planar element.
    Our numerical error analysis is based on exact closed-form analytical
    reference solutions.

    \subsubsection{Approximation of the transport operator}
    \seclab{num_convergence}
    We construct a closed-form analytical solution to address \textbf{(b)}
    and \textbf{(d)}.
    \figref{analytic_occluder} shows the test scene $S_\ast \subset \R^3$,
    which eliminates \textbf{(a)} due to its planar geometry.
    Additionally, considering only a single light bounce excludes \textbf{(c)}.
    \begin{figure}
        \centering%
        \includegraphics[height=0.35\textwidth]{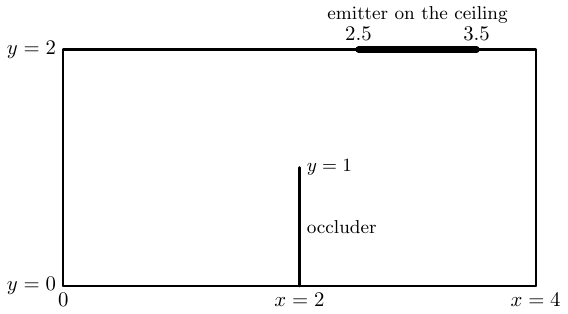}%
        \caption{A cross section of the test scene, which enables a
        closed-form analytical expression for the transport operator $\Op{K}$.
        The three-dimensional scene is obtained by extruding the depicted cross
        section along the $z$ axis over the interval $[0,2]$.%
        }%
        \figlab{analytic_occluder}%
    \end{figure}
    We consider the transport operator for a constant emission
    $E_0 \in \R_{>0}$ from the emitter on the ceiling evaluated at a point on
    the floor $F \coloneqq \{(x,y,z)^\top \in S_\ast\ \colon y = 0 \}$, while
    omitting the occlusion at this stage.
    For an emitter rectangle $[0,A] \times [0,B]$ located at height $H\in\R_{>
    0}$, with $A, B \in \R_{>0}$, the resulting radiosity transport to the
    origin point
    $p\coloneqq(0,0,0)^\top$ is
    \begin{equation}
        \Psi(A,B;H) \coloneqq (\Op{K} 1_{[0,A] \times [0,B]})(p) =
       \int_0^A \int_0^B k(p,(x,H,z)^\top) \Diff{z} \Diff{x}
       \eqnlab{ff_basic}
    \end{equation}
    A closed-form expression for this integral is given in
    \cite{HamiltonMorgan52, Howell26} as
    \begin{equation}
        \Psi(A,B;H) = \frac{1}{2\pi}\left(
        \frac{A}{\sqrt{A^2 + H^2}} \arctan \left(\frac{B}{\sqrt{A^2+H^2}}\right)
        +
        \frac{B}{\sqrt{B^2+H^2}} \arctan\left(\frac{A}{\sqrt{B^2 + H^2}}\right)
        \right).
    \end{equation}
    We extend this to a general receiver point $(x,0,z)^\top \in F$ and general
    emitter on the ceiling $[l_0,u_0] \times [l_1,u_1]$ by calculating the
    kernel (i), a change of variables (ii) and rewriting the nested integrals
    (iii) as differences of integrals starting at 0, as
    \begin{align}
        \begin{aligned}
         (\Op{K} 1_{[l_0,u_0] \times [l_1,u_1]})((x,0,z)^\top) &=
         \int_{l_0}^{u_0} \int_{l_1}^{u_1} k((x,0,z)^\top,(\chi,H,\zeta)^\top)
         \Diff{\zeta}
         \Diff{\chi}\\
         &\overset{\text{(i)}}{=}
         \int_{l_0}^{u_0} \int_{l_1}^{u_1} \frac{H^2}{\pi ((x-\chi)^2 + H^2 +
         (z-\zeta)^2)^2}
         \Diff{\zeta}\Diff{\chi}\\
         &\overset{\text{(ii)}}{=}
         \int_{l_0-x}^{u_0-x} \int_{l_1-z}^{u_1-z}\frac{H^2}{\pi (\hat{\chi}^2
         +
         H^2 + \hat{\zeta}^2)^2}
         \Diff{\hat{\zeta}}\Diff{\hat{\chi}}\\
         &\overset{\text{(iii)}}{=}
         \Psi(u_0-x,u_1-z;H) - \Psi(u_0-x,l_1-z;H)\\
         &\hphantom{=}\ - \Psi(l_0-x,u_1-z;H)
         + \Psi(l_0-x,l_1-z;H)\\
         &\eqqcolon R(x,z;l_0,u_0,l_1,u_1).
         \eqnlab{ff_ext}
       \end{aligned}
    \end{align}

    The operator $\Op{K}$ in \eqnref{ff_basic} and \eqnref{ff_ext} only
    models the transport in an occlusion-free scenario.
    Thus, we proceed by considering the occluder in the targeted test scene from
    \figref{analytic_occluder}.
    To this end, we determine the emitter points that are visible given a floor
    point $(x,0,z)^\top \in F$ for an occluder with $x$ coordinate
    $c \in \R_{> 0}$.
    We assume that the emitter on the ceiling $[A,B] \times [0,D]$ is on the
    right-hand side of the occluder as in \figref{analytic_occluder}, i.e.\ $c
    \leq A < B$.
    If the receiver point $(x,0,z)^\top$ is on the same side as the emitter,
    i.e.\ $x > c$, all emitter points in $[A,B] \times [0,D]$ remain
    occlusion-free.
    If the receiver point is on the other side of the occluder, i.e.\ $x <
    c$, we calculate the $x$ coordinate at the ceiling for the line from
    the receiver point through the top $(c,h)^\top$ of the occluder. By
    similarity
    of
    triangles, one can compute
    \begin{equation}
        x + \frac{H(c-x)}{h},
        \eqnlab{visibility_cut}
    \end{equation}
    and obtain the set of visible emitters
    \begin{equation}
        L_{\mathrm{vis}} \coloneqq \left[A,u_\mathrm{max}(x)\right] \times
        [0,D] \quad \text{for}\
        u_\mathrm{max}(x) \coloneqq
        \begin{cases}
        \min\left(B,  x +
        \frac{H(c-x)}{h}\right),\quad &\text{if}\ x < c,\\
        B,\quad &\text{if}\ x \geq c.
    \end{cases}
    \eqnlab{visible_emitters}
    \end{equation}
    Hence, the analytic reference solution for the scene illustrated in
    \figref{analytic_occluder} is given by applying \eqnref{ff_ext} to
    \eqnref{visible_emitters}, resulting in
    \begin{equation}
        B_\mathrm{ref}(x,z) = \begin{cases}
            R(x,z;A,\max (A,u_\mathrm{max}(x)), 0, D), \quad &\text{if}\ x <
            c,\\
            R(x,z;A,B, 0, D), \quad &\text{if}\ x \geq
            c.
        \end{cases}
        \eqnlab{ff_ref}
    \end{equation}
    By the linearity of the transport operator $\Op{K}$ \eqnref{op_formu}, it
    follows that for a constant emission $E_0$ in the scene of
    \figref{analytic_occluder}
    the reference transport is $ B_\mathrm{ref}(x,z) E_0$ for $(x,0,z)^\top \in
    F$.

    Our radiosity method approximates the radiosity field at the given target
    points, which are the centroid quadrature points in our implementation.
    Hence, we can interpret the approximated radiosity field $B_h$ as piece-wise
    constant per triangle $T_i$ with $S_\ast = \cup_{i=1}^N
    T_i$.
    In our mesh, the occluder does not intersect the interior of floor
    triangles.
    We compute the relative $L^2$ error on the floor as
    \begin{equation}
        e_{L^2} \coloneqq \frac{\Norm{B_h -
        B_\mathrm{ref}}_{L^2(F)}}{\Norm{B_\mathrm{ref}}_{L^2(F)}}.
        \eqnlab{rel_err}
    \end{equation}
    This error can be decomposed into a solver-dependent and a
    solver-independent part.
    The latter depends only on the mesh.
    For the decomposition, we consider for a triangle $T_i$ the $L^2(T_i)$
    projection of the reference solution onto the space of constant functions on
    $T_i$.
    This projection is the mean of $B_\mathrm{ref}$ on $T_i$, i.e.\
    \begin{equation}
        \overline{B_{\mathrm{ref},T_i}} \coloneqq
        \frac{1}{|T_i|} \int_{T_i} B_\mathrm{ref}(x) \Diff{\mathcal{S}(x)}
    \end{equation}
    since it holds
    \begin{equation}
        \langle 1, B_\mathrm{ref} - \overline{B_{\mathrm{ref},T_i}}
        \rangle_{L^2(T_i)} = 0.
        \eqnlab{l2_proj}
    \end{equation}
    Thus, we obtain
    \begin{align}
        \begin{aligned}
        \Norm{B_h - B_\mathrm{ref}}_{L^2(T_i)}^2 &=
        \Norm{B_h - \overline{B_{\mathrm{ref},T_i}} +
        \overline{B_{\mathrm{ref},T_i}} - B_\mathrm{ref}}_{L^2(T_i)}^2\\
        &= \underbrace{\Norm{B_h -
        \overline{B_{\mathrm{ref},T_i}}}_{L^2(T_i)}^2}_{\text{solver-dependent
        error}}
        + \underbrace{\Norm{\overline{B_{\mathrm{ref},T_i}} -
        B_\mathrm{ref}}_{L^2(T_i)}^2}_{\text{solver-independent error}},
        \end{aligned}
        \eqnlab{error_decomp}
    \end{align}
    where the mixed term vanishes due to \eqnref{l2_proj}.
    Summing over all triangles in the scene gives us the statement on $F$.
    This error decomposition means that the convergence order cannot surpass
    the approximation by piece-wise constants, i.e.\ the second term in
    \eqnref{error_decomp}.
    We compute $e_{L_2}$ and its floor numerically using
    high-order Gaussian quadratures of
    \begin{equation}
        I_{T_i} \coloneqq \int_{T_i} B_\mathrm{ref}(x) \Diff{\mathcal{S}(x)}
        \qquad \text{and} \qquad
        Q_{T_i} \coloneqq \int_{T_i} B_\mathrm{ref}(x)^2 \Diff{\mathcal{S}(x)}.
    \end{equation}
    Then we write
    \begin{equation}
        e_{L_2}^2
        =
        \frac{\sum_{T_i \subset F} Q_{T_i} - 2 I_{T_i} B_h|_{T_i} +
        B_h|_{T_i}^2
        |T_i|}{\sum_{T_i \subset F} Q_{T_i}} \quad \text{and} \quad
        \frac{\Norm{\overline{B_{\mathrm{ref},T_i}} -
                B_\mathrm{ref}}_{L^2(F)}^2}{\Norm{B_\mathrm{ref}}_{L^2(F)}^2}
        =
        \frac{\sum_{T_i \subset F} Q_{T_i} - I_{T_i}^2 |T_i|^{-1} }{\sum_{T_i
        \subset F} Q_{T_i}}
    \end{equation}
    to compute the relative error and the solver-independent floor.

    The solver-dependent error is influenced by the first- and inter-pass
    approximations,
    namely the multipole approximation of \secref{multipole} and the ACA of
    \secref{aca}.
    The multipole approximation \eqnref{fast_combined} applies to the
    matrix-vector product of the discrete occlusion-free
    transport operator $\tilde{\Op{R}} \tilde{\Op{K}}_\mathrm{free}$
    \eqnref{occ_free_mats}, as discussed in \secref{occ_free}.

    In the practical analysis, we measure the relative $L^2$ error on the floor
    in our analytic test scene for the output of \algref{occ_free} using
    $\tilde{\Op{R}} \tilde{\Op{K}}_\mathrm{free} \sigma$ as reference, with
    $\sigma$ the vector of emittance.
    This error tests our new plug-in multipole expansion for the
    occlusion-free radiosity kernel including back-face culling.
    Since the surface normals are captured exactly by the map
    $J$, cf.\ \eqnref{fast_angular}, we expect the same convergence as for the
    radial multipole expansion itself as long as the ACA tolerance is chosen
    sufficiently small ($10^{-9}$).
    In our implementation we use the kernel-independent fast multipole
    algorithm for radial basis functions \cite{Ying06}, which
    employs numerical analytic continuation.
    As we see in \figref{convergence__multipole}, we obtain indeed
    geometric convergence as in the numerical results of \cite{Ying06}.
    To build and balance the adaptive octree, we use AdaptOctree
    \cite{Kailasa21} and Numba \cite{LamPitrouSeibert15} to compile the
    numerical kernels.
    \begin{figure}
        \centering%
        \includegraphics[height=0.35\textwidth]{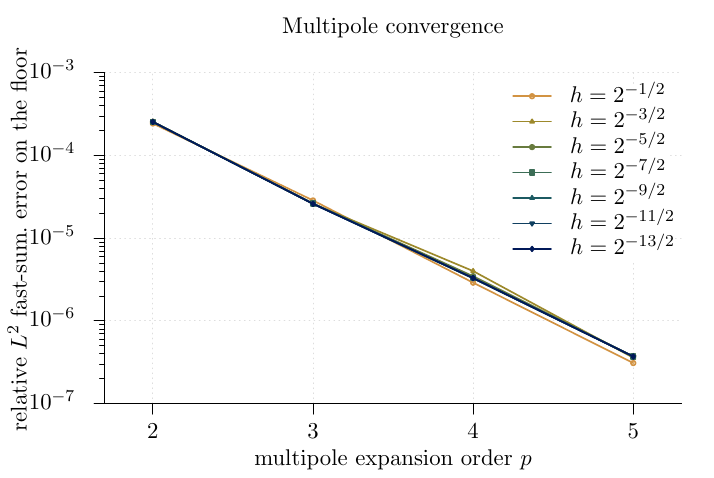}%
        \caption{The relative $L^2$ error of the matrix-vector approximation,
        i.e.\ \algref{occ_free}, on the
            floor of the analytic test scene. All triangles in the scene are
            uniformly refined.
            Their count ranges from 384 to
            1,638,400. The coarsest mesh is chosen such that it has a
            non-empty far-field to ensure actual multipole work.
            We observe geometric convergence in this semi-log plot.
            The small deviations on the two coarsest meshes come from coarse
            sampling of the continuous transport operator $\Op{K}$
            \eqnref{ff_basic}.%
        }%
        \figlab{convergence__multipole}%
    \end{figure}

    ACA has a sub-asymptotic runtime complexity of $\LO{N \log N}$.
    Thus, we set ACA to the aforementioned low tolerance, resulting in a
    runtime share between $0.8\%$ and $0.3\%$ for the frustum-based method
    and between $1.2\%$ and $1.0\%$ for the QMC-based method.
    Moreover, for the experiments in this section, we fix the multipole order
    at $p=3$, ensuring that the multipole error is at least an order of
    magnitude lower than the solver-independent error.
    Since ACA is negligible in terms of runtime and the multipole
    approximation is sub-asymptotic as well, we focus in the remainder on the
    accuracy parameters of the second pass.
    In all experiments, we use $25$ as leaf parameter, i.e.\ the maximal number
    of quadrature points contained in an octree leaf.

    The solver-dependent error for the second pass based on frustum geometry is
    controlled by the shadow-driven refinement of \secref{shadow_refinement},
    which replaces the actual shadow geometry by a set of frusta.
    Each frustum compensates the entire contribution of its source
    cluster, i.e.\ it realizes a Boolean occlusion.
    Thus, the penumbra, i.e.\ the partial shadow, of a surface light
    source is achieved by overlapping frusta building a staircase
    approximation whose steps are limited by the finest mesh resolution.
    That is why tightening the tolerance
    $(\tau_{\mathrm{s}},\tau_{\mathrm{p}})$ only improves the shadow accuracy
    as long as source clusters can still be split.
    Hence, the mesh on the light source must be sufficiently refined, otherwise
    the shadow-driven refinement reaches
    leaf level and the accuracy of the shadow geometry saturates.
    In practice this restriction is mild since as seen in \eqnref{error_decomp}
    convergence to the continuous solution requires mesh refinement anyway due
    to the piece-wise constant approximation.
    A light source that is severely coarser than the receivers should be
    refined due to shadow accuracy.

    This is different for the QMC-based second pass, where the occlusion is
    fractional, cf.\ \eqnref{fractional_vis}.
    \corrref{qmc_conv} provides convergence in the number of QMC samples
    $L$ independent of the mesh refinement.
    For the comparison to the  continuous solution the only restriction on
    visibility accuracy is that the mesh must be sufficiently refined to
    represent the actual intended geometry.
    For our analytic test scene the geometry is exact independent of the mesh
    refinement.

    \begin{figure}
        \centering
        \begin{subfigure}{0.45\textwidth}
            \centering
            \includegraphics[width=\linewidth]{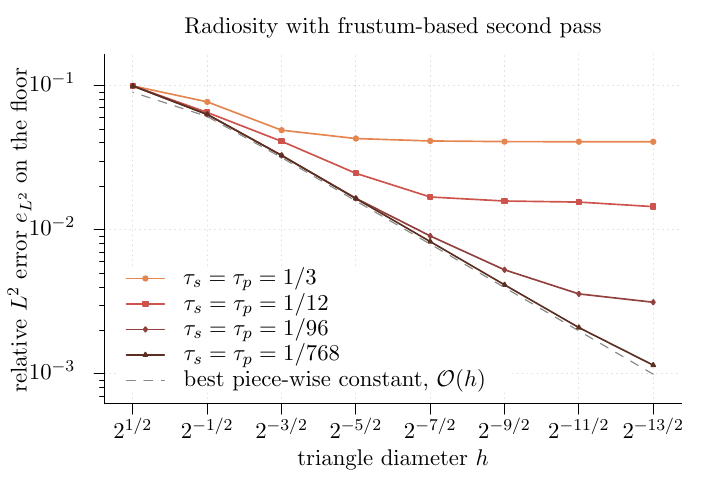}
            \caption{}
        \end{subfigure}
        \hspace{1em}
        \begin{subfigure}{0.45\textwidth}
            \centering
            \includegraphics[width=\linewidth]{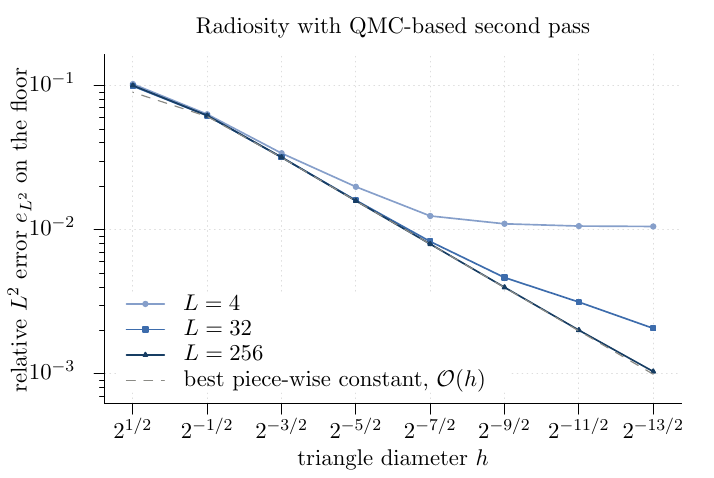}
            \caption{}
        \end{subfigure}
        \caption{The relative $L^2$ error $e_{L^2} $\eqnref{rel_err} on the
            floor of the analytic test scene for different occlusion parameters.
            All triangles in the scene are uniformly refined.
            Along the $x$ axis their count ranges from 116 to 1,638,400.
            Since the reference solution is not piece-wise constant, we have an
            error floor of its projection \eqnref{error_decomp}, which is
            drawn dashed.
            We observe that both methods provide tunable errors as the
            occlusion parameter can be chosen to follow the optimal convergence
            order.
            Note that there is no far-field work for the coarsest mesh.
            Thus, for the frustum-based method all lines coincide since the P2P
            occlusion is computed per point, while the lines for the QMC-based
            method differ slightly since the near-field occlusion is computed
            using $L$ QMC samples.
        }%
        \figlab{convergence_e2e}%
    \end{figure}
    In \figref{convergence_e2e}, we see that both methods have a tunable
    error, where tightening $L$ and $(\tau_{\mathrm{s}}, \tau_{\mathrm{p}})$
    lowers the occlusion accuracy floor.
    Furthermore, we observe that as long as the occlusion floor is not
    reached both methods converge in the optimal order, given by the piece-wise
    approximation setup.

    Comparing (a) and (b) in \figref{convergence_e2e} raises the question
    which method is more efficient in terms of required runtime to achieve a
    certain accuracy.
    To this end, we relate the runtime of the runs in \figref{convergence_e2e}
    to the achieved accuracy, see \figref{convergence_efficiency}.
    For the timings in \figref{convergence_efficiency}, as well as in
    \figref{runtime_sphereflake}, we use a single Marvin compute node
    with two 48-core Intel Xeon Sapphire Rapids CPUs (2.1 GHz) and 1 TB of RAM.
    We observe that as long as we do not keep refining after reaching the
    occlusion floor for a fixed $L$, the QMC-based method provides a higher
    accuracy for less runtime.
    \begin{figure}
        \centering%
        \includegraphics[height=0.4\textwidth]{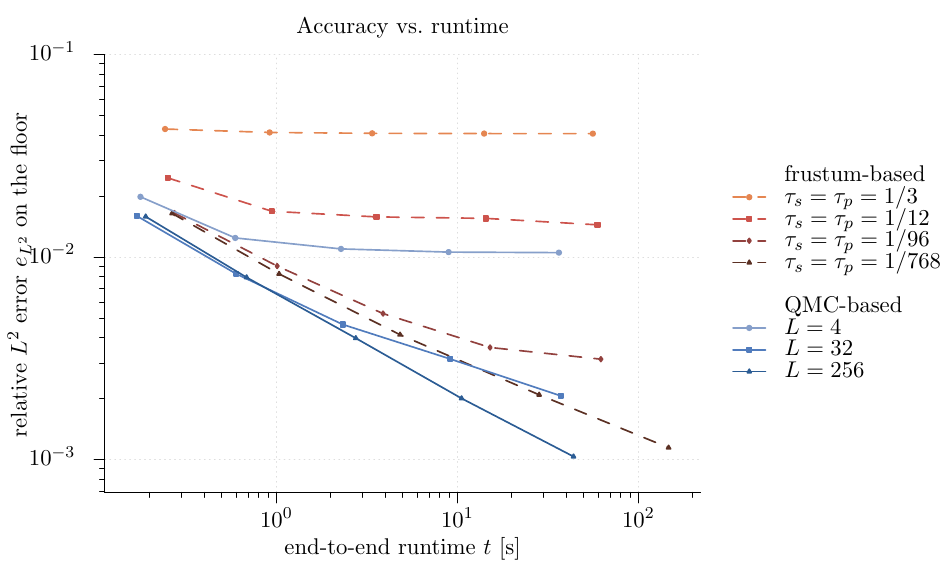}%
        \caption{This plot relates the end-to-end runtime of the experiments
        of \figref{convergence_e2e} to the achieved accuracy, where we leave out
        the three coarsest meshes since their runtime is dominated by
        mesh-independent overhead.
        Each line has a fixed occlusion parameter, and its points are the
        meshes from coarse (left) to fine (right).
        The frustum-based runs are drawn as dashed lines and the QMC-based runs
        as solid lines.
        Where a line lies below another, it achieves a better accuracy in the
        same runtime, i.e.\ it is more efficient.
        Reaching the occlusion floor in \figref{convergence_e2e} corresponds to
        a plateau in this plot.
        A run that reaches its occlusion floor of \figref{convergence_e2e}
        plateaus, as further refinement only adds runtime.
        Every frustum-based run is matched by a QMC-based run that is faster
        and at least as accurate.%
        }%
        \figlab{convergence_efficiency}%
    \end{figure}
    We already know that the QMC-based method is asymptotically faster with
    $\LO{N \log^2 N}$ compared to the frustum-based method's $\LO{N^{3/2}\log^2N}$, and
    therefore this observation persists with further mesh refinement.

    \subsubsection{Approximation of the solution of the radiosity equation}
    The previous section tested a single application of the transport operator
    $\Op{K}$.
    To test the complete solver, i.e.\ the termination after a fixed number of
    iterations \textbf{(c)}, and the error propagation for the low-rank
    approximation through the iterations, i.e.\ light bounces, \textbf{(d)}, we
    manufacture a solution to \eqnref{radiosity}.
    We demonstrate convergence for successively refined meshes.

    The scene geometry is the same as in \secref{num_convergence}.
    In addition to the set of floor points $F$, we define the light $T \coloneqq
    \{(x,y,z)^\top \in S_\ast\ \colon x\in[A,B] ,\,y = H \}$ and the ceiling
    $U \coloneqq \{(x,y,z)^\top \in S_\ast\ \colon y = H \}$.
    We set for $(x,y,z)^\top \in S_\ast$ the reflectance
    \begin{equation}
        \rho(x,y,z) = \begin{cases}
        0.6,\quad &\text{if}\ (x,y,z)^\top \in F \cup (U \setminus T),\\
        0,\quad &\text{otherwise}.
        \end{cases}
    \end{equation}
    As in \cite{AtkinsonChien06}, we construct a manufactured solution to
    test the convergence.
    We construct a different solution to ensure that the scene is closed, and to
    obtain a closed-form solution in contrast to their high-accuracy
    numerical quadrature approach.

    We choose the piece-wise reference solution for $(x,y,z)^\top\in S_\ast$,
    \begin{equation}
        B_\mathrm{ref}^\ast(x,y,z) \coloneqq \begin{cases}
        1,\quad &\text{if}\ (x,y,z)^\top \in T,\\
        1/4,\quad &\text{if}\ (x,y,z)^\top\in F \cup (U \setminus T),\\
        0,\quad &\text{otherwise},
        \end{cases}
        \eqnlab{manufactured_sol}
    \end{equation}
    and write for all $(x,y,z)^\top \in S_\ast$,
    \begin{equation}
        B_e^\ast(x,y,z) \coloneqq B_\mathrm{ref}^\ast(x,y,z) -
        \Op{R}\Op{K}
        B_\mathrm{ref}^\ast(x,y,z),
    \end{equation}
    which holds by \eqnref{radiosity_op}, and defines the emittance for
    the manufactured solution $B_\mathrm{ref}^\ast$.
    Then it remains to compute the closed form of $B_e^\ast$.
    To this end, we use that for every point with zero reflectance, we have
    $B_e^\ast \equiv B_\mathrm{ref}^\ast$.
    For non-zero reflectance, the points are either on parallel opposite planes
    or lie in a common plane, and coplanar points exchange no radiosity since
    the kernel \eqnref{radiosity} vanishes.
    Hence, we obtain for $(x,y,z)^\top \in S_\ast$,
    \begin{equation}
        B_e^\ast(x,y,z) = \begin{cases}
        1,\quad &\text{if}\ (x,y,z)^\top \in T,\\
        1/4 - 0.6\, \Op{K}1_F(x,z)\, 1/4,\quad &\text{if}\ (x,y,z)^\top \in U
        \setminus T,\\
        1/4 - 0.6\, \Op{K} (1_U\, 1/4 + 1_T\, (1-1/4))(x,z), \quad
        &\text{if}\ (x,y,z)^\top \in F,\\
        0,\quad &\text{otherwise}.
        \end{cases}
    \end{equation}
    The application of the occluded transport operator $\Op{K}$ can be computed
    as in \eqnref{ff_ext} and \eqnref{ff_ref}, namely
    \begin{align}
        \begin{aligned}
        \forall (x,0,z)^\top \in F \colon  &\Op{K} 1_T(x,z) =
        B_\mathrm{ref}(x,z)\\
        \forall (x,0,z)^\top \in F \colon &\Op{K} 1_U(x,z) = \begin{cases}
        R(x,z;0,x + \frac{H(c-x)}{h}, 0, D),\quad &\text{if}\ x < c,\\
        R(x,z;x + \frac{H(c-x)}{h},W, 0, D),\quad &\text{if}\ x \geq c.
        \end{cases}\\
        \forall (x,H,z)^\top \in U \colon &\Op{K} 1_F(x,z) =\begin{cases}
        R(x,z; 0,c,0,D) + R(x,z;\frac{Hc - hx}{H-h}, W, 0, D),\quad &\text{if}\
        x < c,\\
        R(x,z;0,\frac{Hc - hx}{H-h}, 0, D) + R(x,z; c,W,0,D),\quad &\text{if}\
        x \geq c,
        \end{cases}
        \end{aligned}
    \end{align}
    where we use the symmetry of the radiosity kernel \eqnref{radiosity}.
    Here, $W=4$ is the $x$ extent of the analytical test scene.
    By the symmetry of the visibility function \eqnref{visibility}, the term
    $(Hc-hx)/(H-h)$ is the
    inverse of \eqnref{visibility_cut}.
    It bounds the visible floor points as \eqnref{visibility_cut} bounds the
    visible ceiling points.

    \begin{figure}
        \centering
        \begin{subfigure}{0.45\textwidth}
            \centering
            \includegraphics[width=\linewidth]{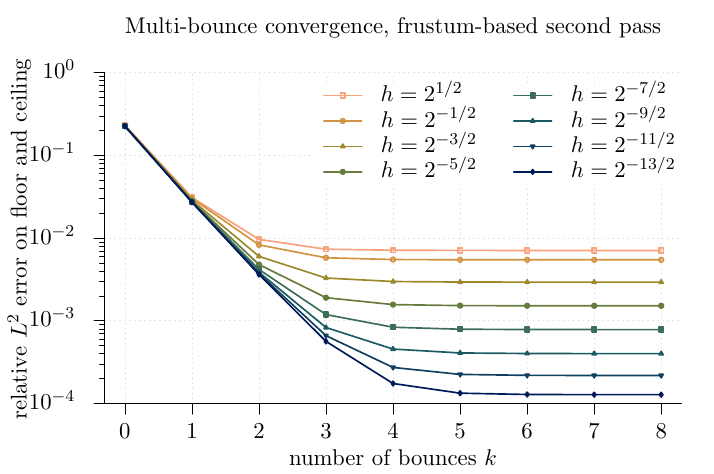}
            \caption{}
        \end{subfigure}
        \hspace{1em}
        \begin{subfigure}{0.45\textwidth}
            \centering
            \includegraphics[width=\linewidth]{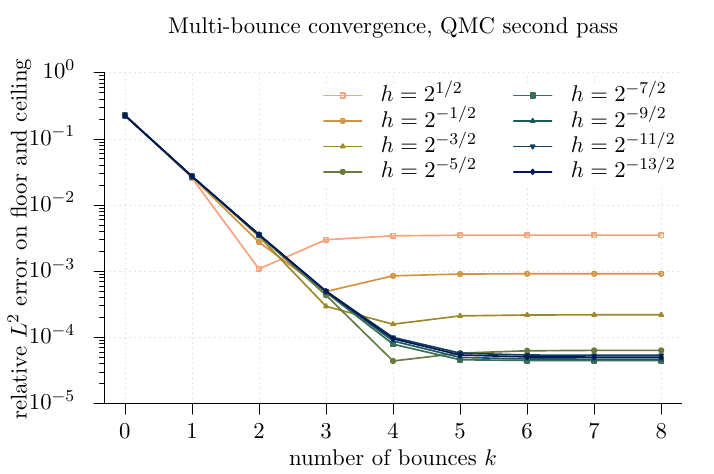}
            \caption{}
        \end{subfigure}
        \caption{The relative $L_2$ error on floor and ceiling after an
            increasing number of bounces, where bounce $k$ truncates the
            discrete low-rank version of \eqnref{neumann} at $i=k$.
            As in \figref{convergence_e2e}, we consider the successive
            refinement of the test scene of \figref{analytic_occluder}.
            The occlusion parameter in (a) is set to
            $\tau_{\mathrm{s}}=\tau_{\mathrm{p}}=1/768$, and in (b) to $L=256$.
            After four to six bounces, each curve plateaus at the error of the
            converged discrete solution.
            For (a), these plateaus still decrease with mesh refinement, while
            the QMC-based method in (b) already reaches its visibility floor
            given by $L=256$.
            The truncated series approaches the discrete solution from below,
            while the converged QMC solution lies above the exact one.
            Thus, these two contributions partly cancel on coarse meshes,
            causing the dips in (b).
        }%
        \figlab{multibounce}%
    \end{figure}

    In \figref{multibounce}, we see that the convergence to the manufactured
    solution \eqnref{manufactured_sol} behaves as for the single bounce
    experiment in the previous section.
    The only difference to the previous section is that the QMC-based method
    converges faster than the frustum-based method.
    This is uncovered, in contrast to the single bounce test, since the
    manufactured solution is piece-wise constant, and thus the lack of the
    projection error reveals this difference.

    \subsubsection{Geometry approximation}
    To address \textbf{(a)}, we consider a scene with an approximated geometry.
    The scene consists of two concentric spheres, where the inner sphere
    $\Gamma_i$ has radius $r=0.5$ and the outer sphere $\Gamma_o$ has radius
    $R=1$, both discretized by icospheres of the same
    refinement level.
    The inner sphere only absorbs light, i.e.\ $\rho|_{\Gamma_i}=0$.
    The outer sphere faces inwards and emits $B_e(y) = 1 + \langle e_3,
    y\rangle$ with $e_3=(0,0,1)^\top$.

    We compute one bounce, i.e.\ $\Op{K}B_e$ on $\Gamma_o$, which includes
    occlusion.
    Its closed-form solution $C^\ast \colon \Gamma_o \to \R$ follows from the
    observations below.
    Let $x, y \in \Gamma_o$, $\vartheta = \measuredangle(x,y)$, and thus
    $\langle x, y \rangle = R^2 \cos \vartheta$.
    Since we have $\Vector{n}(x) = -x / R$, $\Vector{n}(y) = - y / R$, and
    $\Norm{x-y}^2 = 2(R^2 - \langle x, y \rangle)$, the cosine factor of the
    radiosity kernel becomes
    \begin{equation}
        \frac{\langle\Vector{n}(x), y-x\rangle}{\Norm{y-x}}=
        \frac{R^2 - \langle x,y\rangle}{R\Norm{x-y}} =
        \frac{\Norm{x-y}}{2R}.
    \end{equation}
    By the analogous argument for the $\Vector{n}(y)$ term, we deduce
    $k(x,y) = 1/(4\pi R^2) = 1/(4\pi)$.

    Since $\Norm{x} = \Norm{y}$, the midpoint $(x+y)/2$ is the point of the
    segment closest to the spheres' center.
    The segment misses $\Gamma_i$ if and only if $\Norm{x+y}/2 > r$.
    This is equivalent to $\cos \vartheta > 2 r^2/R^2 - 1$, and thus the
    visible cap has the half angle $\arccos (-1/2) = 120^\circ$.
    Hence, the cap of visible points for $x\in \Gamma_o$ is
    $\mathrm{cap}(x) \coloneqq \{y \in \Gamma_o \colon \langle x, y \rangle >
    -1 /2 \}$, where we use $\langle x, y\rangle = R^2 \cos\vartheta > -R^2/2
    = -1/2$.

    Then we compute the reference solution $C^\ast(x) = (\Op{K}B_e)(x)$ for
    $x\in\Gamma_o$,
    \begin{align}
    \begin{aligned}
        \int_{\mathrm{cap}(x)} k(x,y)(1 + \langle e_3,
        y\rangle) \Diff{\mathcal{S}(y)} =
        \frac{1}{4\pi} \left( |\mathrm{cap}(x)| + \langle e_3,
        \int_{\mathrm{cap}(x)} y \Diff{\mathcal{S}(y)} \rangle \right)
        =a + b \langle e_3, x\rangle.
    \end{aligned}
    \end{align}
    Here, we use symmetries for the last equality.
    Since all caps are rotations of each other, $|\mathrm{cap}(x)|$ is
    independent of $x$.
    Moreover, $\mathrm{cap}(x)$ is defined by $\langle x, y \rangle$ only, and
    thus is symmetric about the axis through $x$.
    Hence, components orthogonal to $x$ cancel in the integral, and
    $\int_{\mathrm{cap}(x)} y \Diff{\mathcal{S}(y)} = \mu x$ for some $\mu
    \in\R$.
    It remains to determine the two constants $a$, $b\in \R$ by computing
    $C^\ast$ for the poles $x\in\{e_3,-e_3\}$, which gives $a = 3/4$ and
    $b=3/16$.

    We compute the relative $L^2$ error as in \secref{num_convergence}, except
    that we first lift the discrete solution to $\Gamma_o$ by radial projection.
    Since the lifted triangles partition $\Gamma_o$ the error decomposition
    \eqnref{error_decomp} holds after the lifting as well.
    As we see in \figref{geom_approx}, both methods converge for the
    approximated geometry as in the case of exact geometry, cf.\
    \figref{convergence_e2e}.
    Note that for the QMC-based method, this is consistent with the mesh
    uniformity in \thmref{qmc_bound}.

    \begin{figure}
        \centering
        \begin{subfigure}{0.45\textwidth}
            \centering
            \includegraphics[width=\linewidth]{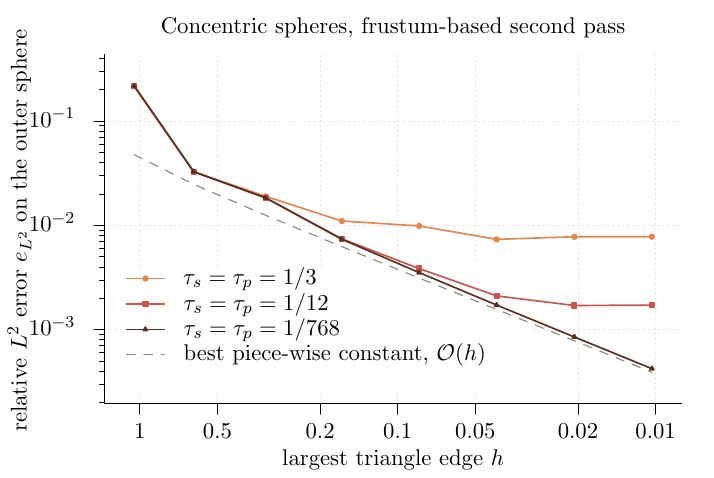}
            \caption{}
        \end{subfigure}
        \hspace{1em}
        \begin{subfigure}{0.45\textwidth}
            \centering
            \includegraphics[width=\linewidth]{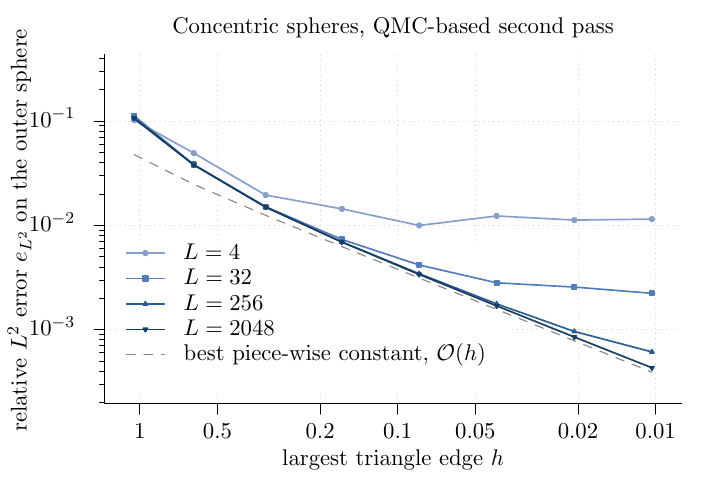}
            \caption{}
        \end{subfigure}
        \caption{The relative $L_2$ error on the outer sphere for two
        concentric spheres, where the outer sphere emits and the inner sphere
        is the occluder.
        Since the reference solution is not piece-wise constant, we have an
        error lower bound of its projection \eqnref{error_decomp}, which is
        drawn dashed.
        As in \figref{convergence_e2e}, the occlusion parameter is varied, and
        we observe the same convergence behavior as for the case of exact
        geometry.
        }%
        \figlab{geom_approx}%
    \end{figure}

    \subsection{Asymptotic complexity}
    \seclab{asymp}
    To show that our asymptotic runtime bounds hold for curved geometries with
    complex shadows,  we exercise our method for a scene with a
    tilted torus,
    and a scene with a three-dimensional fractal, called sphereflake,
    consisting of tangent spheres, cf.\ \figref{sphereflake}.
    Note that the fractal's recursion depth must be capped because otherwise it
    would not be representable as a finite triangular mesh, and its underlying
    geometry would violate our geometry assumptions, cf.\ \secref{qmc}.
    For this section, we cap the sphereflake's recursion at level 3, where the
    minimal level 1 is a single sphere.
    As before, the curved geometry is successively approximated by triangular
    meshes.
    In all runs, we set every surface as emitter,
    since this is an upper bound for the most expensive iteration in a
    practical application.

    In the remainder, we consider the frustum union of \secref{frusta_union}
    and the shadow-driven refinement of \secref{shadow_refinement} as part of the
    frustum-based second pass since they only apply to this method.
    The ACA compression of \secref{aca} is counted as first pass  since it
    applies to both methods.
    As concrete setup for the first pass, we use again a leaf parameter of
    $25$.
    The ACA tolerance is set to $2 \times 10^{-3}$, and the multipole expansion
    order to $2$.
    These are the defaults of our implementation.
    The second pass defaults are $\tau_{\mathrm{s}}=\tau_{\mathrm{p}} = 1/12$
    and $L=32$.

    We measure the work count of both methods' second pass for varying
    occlusion accuracy parameters.
    For the frustum-based pass, the work count is the number of visited target
    octants during the top-down traversal performed for each
    frustum, cf.\ \figref{second_pass}.
    We expect $\LO{N^{3/2}\log N}$ as work count scaling, since the first pass
    yields $\LO{N\log N}$ frusta, and for each frustum the traversal refines
    only octants that intersect its boundary or have uncertain facing, giving
    $\LO{N^{1/2}}$ leaves per frustum, cf.\ \secref{antirad_fmm}.

    For the QMC-based second pass, the work count is determined by the total
    number of rays.
    Since each of the $\LO{N \log N}$ first pass interactions uses at most
    $\LO{L}$ rays, cf.\ \secref{qmc}, and each ray is cast to the single target
    point determined by the first pass's traversal, we expect
    $\LO{N \log N}$ rays for fixed $L$.
    As we see in \figref{work_torus} and \figref{work_sphereflake}, both
    work counts scale as expected on both test scenes for varying occlusion
    accuracy parameters.

   \begin{figure}
       \centering%
       \begin{subfigure}{0.45\textwidth}
           \centering
           \includegraphics[width=\linewidth]{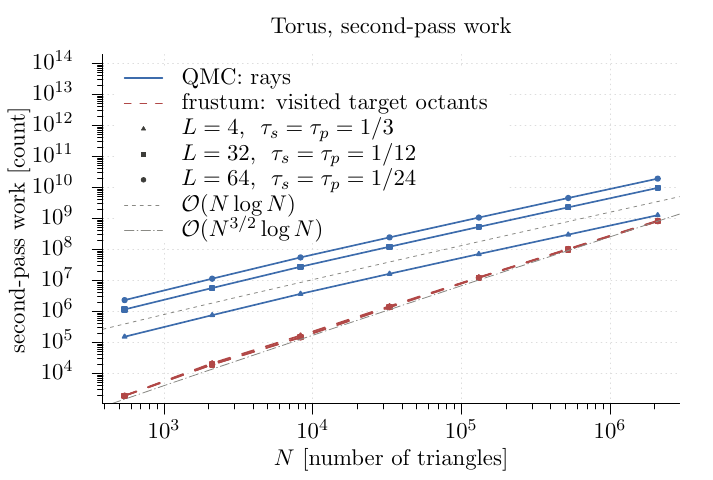}
           \caption{}
           \figlab{work_torus}
       \end{subfigure}
       \hspace{1em}
       \begin{subfigure}{0.45\textwidth}
           \centering
           \includegraphics[width=\linewidth]{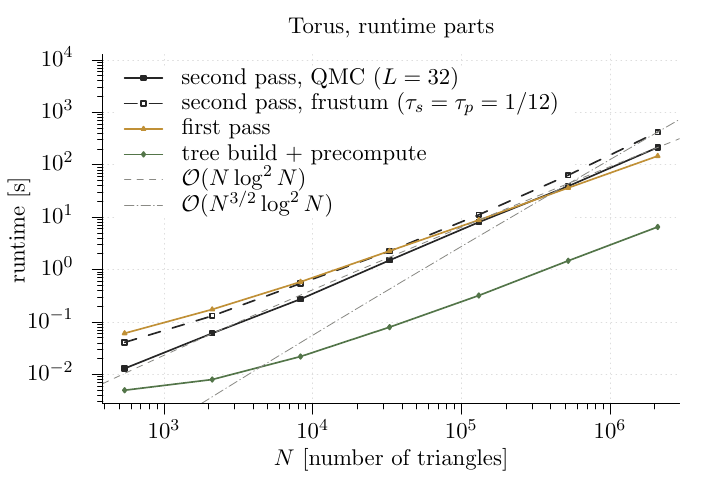}
           \caption{}
           \figlab{parts_torus}
       \end{subfigure}
               \hfill
       \begin{subfigure}{0.45\textwidth}
           \centering
           \includegraphics[width=\linewidth]{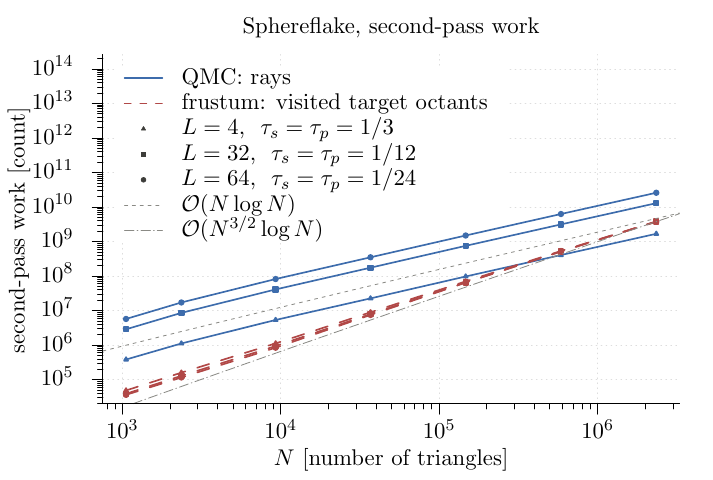}
           \caption{}
           \figlab{work_sphereflake}
       \end{subfigure}
       \hspace{1em}
       \begin{subfigure}{0.45\textwidth}
           \centering
           \includegraphics[width=\linewidth]{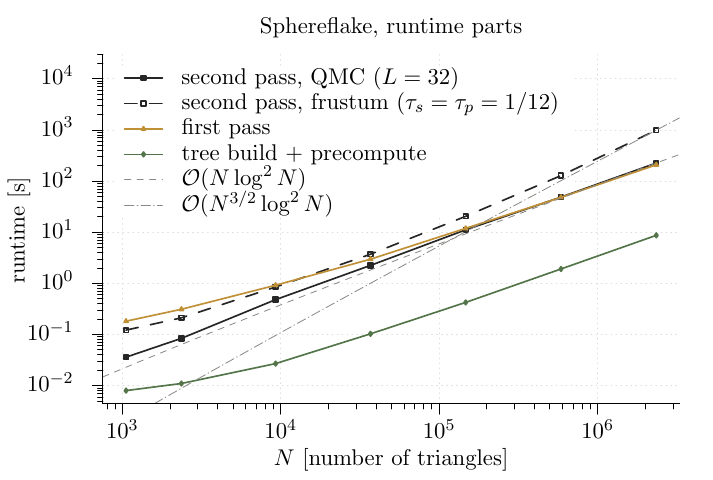}
           \caption{}
           \figlab{parts_sphereflake}
       \end{subfigure}
       \caption{%
           The measured second-pass work count (a), (c) and runtime parts (b),
           (d) for the torus (top) and sphereflake (bottom) scene, cf.\
           \figref{sphereflake}.
           We measure one iteration with all triangles as emitters, which is
           an upper bound for the most expensive iteration.
           All surfaces in the scene are refined together, and the
           triangle count ranges from 544 to 2,093,800 for the torus and
           from 1,056 to 2,347,752 for the sphereflake.
           For (a) and (c), we observe that the work counts are within
           the expected scaling for every occlusion parameter.
           For (b) and (d), we use the default parameters $L=32$ and
           $\tau_{\mathrm{s}}=\tau_{\mathrm{p}}=1/12$.
           For each method, the parts at a given $N$ sum to its end-to-end
           runtime.
           All parts except the second pass are plotted once since they
           coincide up to measurement noise.
           We see that both second passes approach their expected scaling.
       }%
       \figlab{runtime_sphereflake}%
   \end{figure}

    The runtime parts for both scenes and methods are provided in
    \figref{parts_torus} and \figref{parts_sphereflake}, where we use the
    default occlusion parameters.
    The tree build and precompute are the lines 1 to 3 in \algref{occ_free},
    i.e.\ the creation and balancing of the octree, the computation of the
    centroids, radii and enclosing normal cones for each octant, and the
    multipole precomputation.
    This part remains small, where the $\LO{N \log N}$ tree build dominates as
    the multipole precomputation is independent of $N$, since we exploit the
    homogeneity of the radial kernel, i.e.\ $k_r(\alpha x, \alpha y) =
    \alpha^{-4} k_r(x,y)$.
    The first pass comprises all remaining shared computations, i.e.\ the
    remainder of \algref{occ_free} and the ACA compression of \secref{aca}.
    This part approaches the expected $\LO{N \log N}$ scaling.
    Here, we observe that the number of interactions in \algref{occ_free} is
    proportional to the number of rays in QMC.
    Indeed, \figref{work_torus} and \figref{work_sphereflake} show the expected
    $\LO{N \log N}$ scaling for the ray count, being the prediction
    for the first pass interaction count.

    Finally, the second pass comprises the respective remaining computations,
    i.e.\ for the frustum-based method the frustum union of
    \secref{frusta_union}, the shadow-driven refinement of
    \secref{shadow_refinement} and the per-frustum top-down traversal of
    \secref{antirad_fmm} including the deduplication of \secref{dedup}.
    For the QMC-based method, the second pass is equivalent to the QMC quadrature for
    each first-pass interaction.

    \subsection{Visualization results}
    We close the results section by showing visualization results.
    The piece-wise constant radiosity values are shown without interpolation.
    We show grayscale results, since colors merely add
    right-hand sides but no additional algorithmic or mathematical challenges.

    For the display, we map the radiosity of triangle $i$ to a brightness value
    $b_i\in[0,1]$ and clip at white, i.e.\
    \begin{equation}
        b_i = \min\left(\frac{B_i}{s},1\right), \qquad
        s = \frac{\overline{B}}{0.18},\qquad
        \overline{B} \coloneqq \exp \left( \frac{\sum_{j} A_j \log
        B_j}{\sum_{j} A_j} \right),
    \eqnlab{display}
    \end{equation}
    where $A_j$ is the area of triangle $j$ and the sum runs over all triangles
    with $B_j > 0$.
    Thus, the area-weighted geometric mean is displayed as 0.18 gray, the
    standard photographic middle gray, which is also used with the log-average
    in \cite{ReinhardStarkShirleyEtAl23}.
    We apply \eqnref{display} to the occlusion-free radiosity to have the same
    scale for shadowed and unshadowed images.
    The visualization results are shown in \figref{sphereflake_decomp} and
    \figref{sphereflake}.

        \begin{figure}
        \centering%
        \begin{subfigure}{0.48\textwidth}
            \centering
            \includegraphics[width=\linewidth]{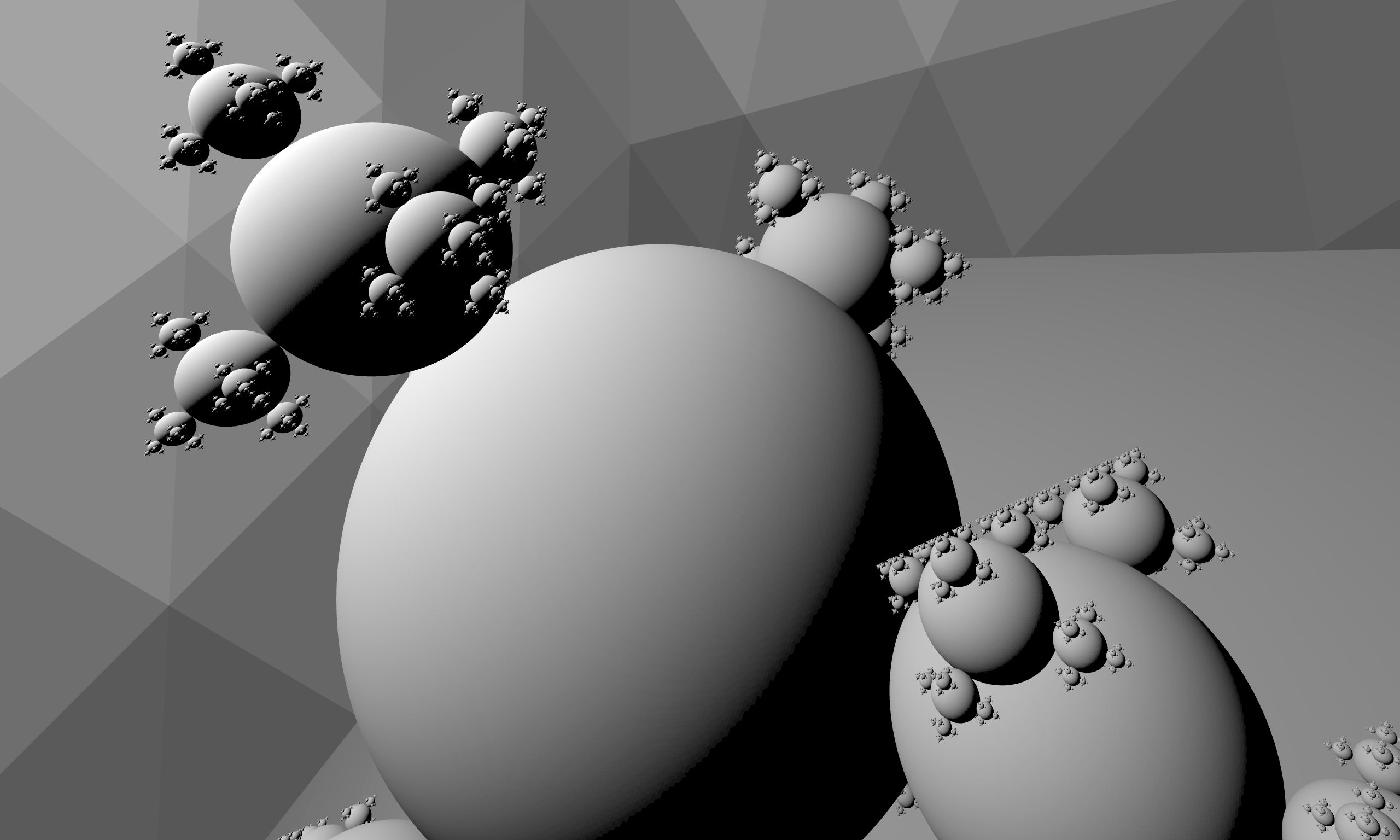}
            \caption{}
            \figlab{sphereflake_occ_free}
        \end{subfigure}
        \hspace{1em}
        \begin{subfigure}{0.48\textwidth}
            \centering
            \includegraphics[width=\linewidth]{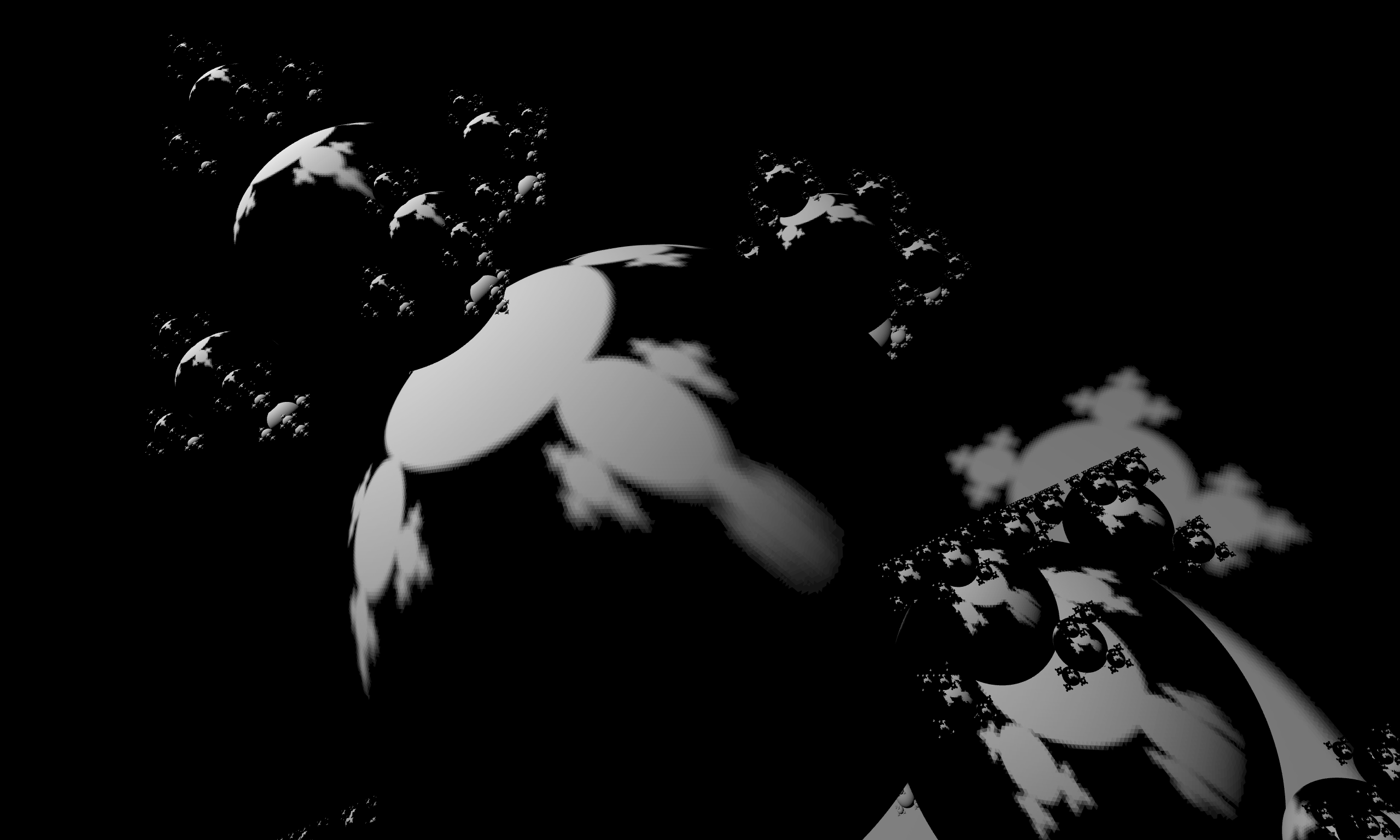}
            \caption{}
            \figlab{sphereflake_antirad}
        \end{subfigure}
        \caption{%
            Visualization results of a sphereflake with over 6.3 million
            triangles. (a) shows the result of the occlusion-free first pass.
            Note that this pass includes the back-face culling, and thus has
            dark areas on the spheres, but no direct shadows.
            (b) shows the antiradiosity (negative light) computed by the second
            pass.
            Note that this includes only the occlusion and no back-face culling.
            Both figures show a single radiosity bounce.
        }%
        \figlab{sphereflake_decomp}%
    \end{figure}

    \begin{figure}
        \centering%
        \includegraphics[width=\textwidth]{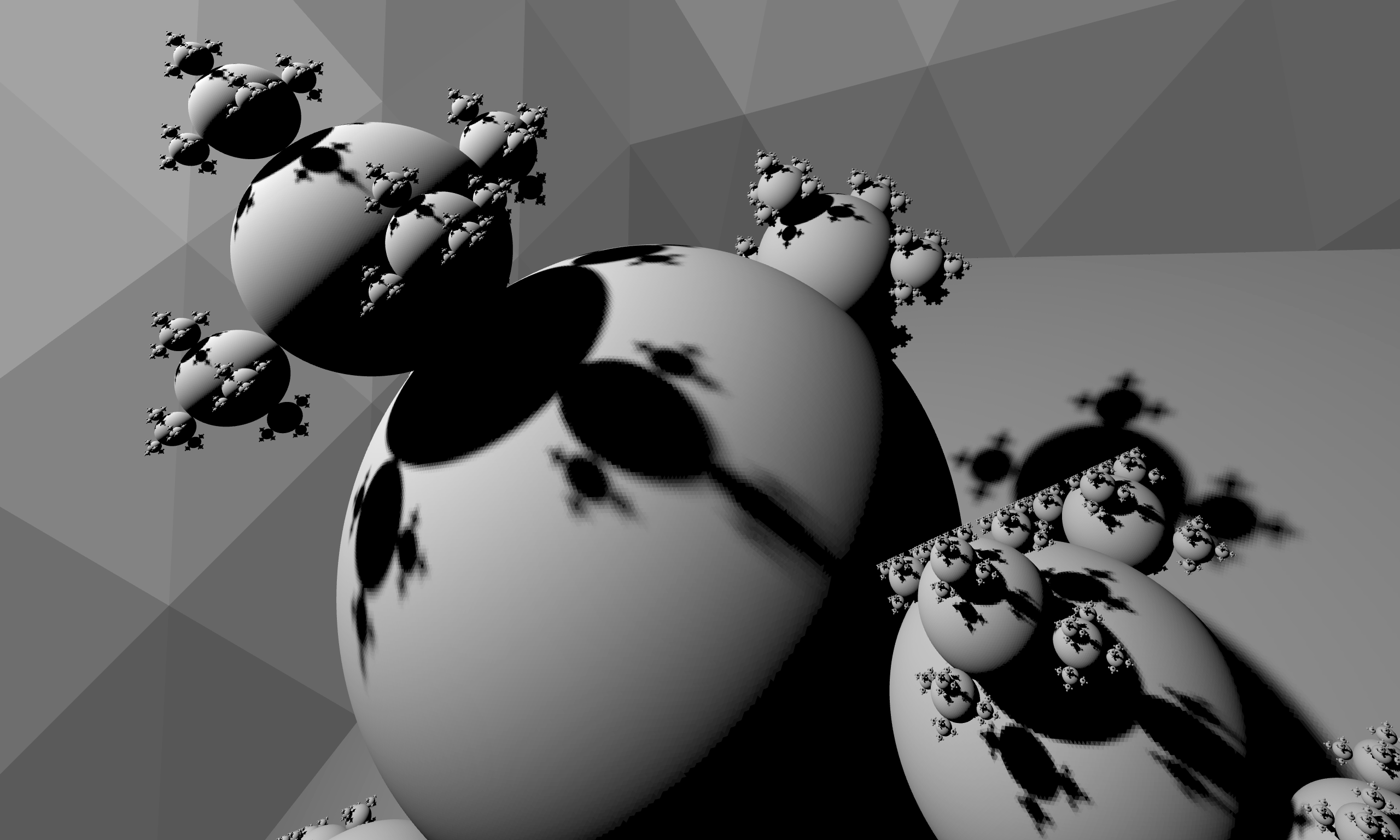}%
        \caption{%
            The final result of subtracting \figref{sphereflake_antirad} from
            \figref{sphereflake_occ_free} as in \eqnref{antirad_iter}.
            The entire scene is modeled by piece-wise constant values, where the
            triangles are adaptively refined.
            This scene has over 6.3 million triangles, with an area light
            source at the ceiling.
            The local blur of the shadows faithfully reflects the effect
            of the extended light source and its positioning, as
            is expected from physical phenomena.
        }%
        \figlab{sphereflake}%
    \end{figure}

    \section{Conclusion}
    In this work, we consider the problem of solving the radiosity equation
    with an error-tunable occlusion.
    To this end, we introduce a new formulation of the radiosity equation that
    separates occlusion into a second pass.
    This allows a higher compression for the first, occlusion-free
    pass due to its greater regularity.
    The compensation of the shadow error is computed separately, subsequently
    reusing the interaction structure of the previous pass.
    We leverage this two-step scheme to first form the low-rank structure,
    and second to compute the occlusion for it.
    This structure is obtained using a new tailored FMM, combined with ACA to
    handle the back-face culling interactions.

    Our initial method uses this scheme directly by extracting a
    low-rank sparsity pattern from the first pass.
    The occlusion is then computed by a top-down traversal of the FMM octree
    matching the low-rank shadow regions.
    This gives an error-tunable shadow resolving method with an $\LO{N^{3/2}
    \log^2 N}$ runtime.

    Our improved method uses QMC quadrature to integrate the occlusion for each
    interaction in the aforementioned low-rank structure.
    Our reformulation is central to the improved method, leading to the
    proof of a novel deterministic quantitative error bound for
    the occlusion integration.
    This method provides a runtime of $\LO{N \log^2 N}$ and a provable
    deterministic point-wise convergence of the occlusion approximation.

    Since our numerical results already demonstrate $L^2$ convergence,
    future theoretical research might thus focus on deriving
    an $L^2$ bound from the point-wise QMC error bound.
    Another theory could underpin our (so far heuristic) application of ACA
    with a
    proven guarantee, and combine it with our \thmref{qmc_bound} into
    an end-to-end error analysis.
    Additional research may also extend the method to non-diffuse
    surfaces, or improve the efficiency by the use of GPUs, particularly for
    the ray-related operations.
    Since both presented methods rely heavily on hierarchical space
    subdivision, existing
    distributed-parallel octree libraries delineate a viable path toward a
    scalable HPC implementation.

    Due to the introduced non-locality and loss of regularity, occlusion
    is the most challenging part of solving the radiosity equation.
    This makes our method highly useful for applications
    that require accuracy control, as the occlusion-free pass offers tunable
    accuracy as well.
    While computer graphics research on radiosity often focuses on visual
    outcomes, the foundational hierarchical radiosity method
    \cite{HanrahanSalzmanAupperle91} identifies computing visibility efficiently
    within a prescribed accuracy as an unresolved challenge.
    To our knowledge, we provide the first $\LO{N\log^2 N}$ method with a
    provably tunable occlusion error.

    \section*{Acknowledgments}
    The authors acknowledge partial support under DARPA Cooperative Agreement
    HR00112120003 via a subcontract with Embry-Riddle Aeronautical University.
    This work is approved for public release; distribution is unlimited.
    The information in this document does not necessarily reflect the position
    or the policy of the US Government.
    We acknowledge funding by the Bonn International Graduate School
    for Mathematics (BIGS) as a part of the
    Hausdorff Center for Mathematics (HCM) at the University of Bonn. The HCM
    is funded by the Deutsche Forschungsgemeinschaft (DFG, German Research
    Foundation) under Germany's Excellence Strategy -- EXC-2047/2 -- 390685813.
    We acknowledge further funding by the DFG under grant no.\ 467255783
    (``Hybride AMR-Simulationen'').
    We would also like to acknowledge access to
    the Marvin compute clusters hosted by the University of Bonn.
    All result plots use equidistant color schemes from \cite{Crameri23}.

    \appendix
    \section{Proof of equivalence for antiradiosity iteration method}
    \seclab{equivalence}
    In this section we prove that the classical radiosity iteration method
    \eqnref{iter} is equivalent to the antiradiosity iteration method
    \eqnref{antirad_iter}.
    To this end, for the antiradiosity iteration we plug the occlusion-free
    iteration into the iteration of
    $B^{(k+1)}_\mathrm{occ}$, namely
    \begin{equation}
        B^{(k+1)}_\mathrm{occ} = B_e +
        \Op{R}\Op{K}_\mathrm{free}B^{(k)}_\mathrm{occ}
        - \Op{R} \Op{A} B^{(k)}_\mathrm{occ}
        = B_e + \Op{R}(\Op{K}_\mathrm{free}-\Op{A})B^{(k)}_\mathrm{occ}.
    \end{equation}
    Hence, it suffices to show $\Op{K}_\mathrm{free}-\Op{A} \equiv \Op{K}$.
    As preparation, we introduce a modified
    visibility function $V^\ast$ that in contrast to \eqnref{visibility}
    ignores
    back-face culling.
    \begin{equation}
        V^{\ast}(x,y) \coloneqq \begin{cases}
            1, \quad\text{if}\ r_{(0,1)}(x,y) \cap S = \emptyset,\\
            0, \quad\text{otherwise},
        \end{cases}\qquad
        \text{for}\ x,y \in S.
        \eqnlab{mod_visibility}
    \end{equation}
    This definition is motivated by the fact that the frustum indicator function
    \eqnref{frustum} only considers blocked light but no back-face culling.
    It holds by definition of $V$ and $V^\ast$,
    \begin{equation}
        H(x,y) V^\ast (x,y) = V(x,y),\qquad \text{for all}\ x,y\in S.
    \end{equation}

    As preparation for the equivalence theorem we state the following lemma
    that relates the modified visibility function and the frustum indicator
    function.
    \begin{lem}[Modified visibility and frustum indicator function]
        Let the modified visibility function be defined as in
        \eqnref{mod_visibility} and the frustum indicator function be defined
        as in \eqnref{frustum}.
        Moreover, we assume the modeling assumptions \eqnref{outer_hits}.
        Then for all $x$, $y$, $z\in S$ with $H(z,y)=1$, and $S$, $X_i$, $N$
        as defined in \secref{antirad_disc} it holds
        \begin{equation}
            \sum_{i=1}^N F_{\hat{X},X_i}(z;\hat{x},y) 1_{X_i}(y)
            = 1 - V^\ast (z,y),\qquad \text{for}\
            \hat{x} \coloneqq\varphi(y,z),\ \hat{x}\in \hat{X} \subset S.
            \eqnlab{frusta_visibility}
        \end{equation}
        \lemlab{frusta_visibility}
    \end{lem}
    \begin{proof}
        The sum on the left-hand side of \eqnref{frusta_visibility} collapses
        for all $y\in S$ to a single summand since $S= \cup_{i=1}^N X_i$ is a
        disjoint union.
        Let $y\in S$ be fixed but arbitrary.
        Then we obtain a corresponding unique $j\in\{1,\ldots,N\}$ with
        $y\in X_j$.
        Thus, \eqnref{frusta_visibility} is equivalent to
        \begin{equation}
            F_{\hat{X},X_j}(z;\varphi(y,z),y) = 1 - V^\ast (z,y).
            \eqnlab{frusta_vis_collapsed}
        \end{equation}
        We prove \eqnref{frusta_vis_collapsed} by cases.
        First, we assume $V^\ast(z,y) = 1$, which implies by
        \eqnref{mod_visibility}
        \begin{equation}
             r_{(0,1)}(y,z) \cap S = \emptyset\
             \overset{\eqnref{dedup}}{\Longrightarrow}\
             \hat{x} = \varphi(y,z) = y\
             \overset{\hat{x}=y\in X_j}{\Longrightarrow}\
             F_{\hat{X},X_j}(z;\hat{x},y) = F_{X_j,X_j}(z;y,y).
        \end{equation}
        Since $X_j \cap r_{(0,\infty)(y,z)} = \emptyset$, we have by
        \eqnref{frustum} $F_{X_j,X_j}(z;y,y) = 0 = 1 - V^\ast (z,y)$.

        Second, we assume $V^\ast(z,y) = 0$, which implies by
        \eqnref{mod_visibility} $|r_{(0,1)}(y,z) \cap S| \geq 1$
        from which we deduce $\lambda^\ast \in (0,1)$ and
        $\varphi(y,z) \in r_{(0,\infty)}(y,z)$.
        Now because of \eqnref{frustum} we want to show
        \begin{enumerate}[label=(\alph*)]
            \item $|\hat{X} \cap r_{(0,\infty)}(y,z)| = 1$, and
            \item $\langle -\Vector{n}(\hat{x}), z - \hat{x} \rangle > 0$.
        \end{enumerate}
        To prove (a), we note by $\hat{x} = \varphi(y,z) \in \hat{X}$,
        \begin{equation}
            |\hat{X} \cap r_{(0,\infty)}(y,z)| \geq 1
            \overset{X_i\ \text{planar}}{\Longrightarrow}\
            |\hat{X} \cap r_{(0,\infty)}(y,z)| \in \{1,\infty\}\
            \overset{\eqnref{outer_hits}}{\Longrightarrow}\
            |\hat{X} \cap r_{(0,\infty)}(y,z)| = 1.
        \end{equation}
        To prove (b), we compute
        \begin{equation}
            y - \hat{x} = -\lambda^\ast (z-y)\qquad \text{and} \qquad
            z - \hat{x} = (1-\lambda^\ast)(z-y).
            \eqnlab{opposite_dirs}
        \end{equation}
        From \eqnref{opposite_dirs}, we can conclude directly
        \begin{equation}
            \langle -\Vector{n}(\hat{x}), z - \hat{x} \rangle
            =
            \langle -\Vector{n}(\hat{x}), (1-\lambda^\ast)(z-y) \rangle
            =
            \underbrace{\frac{1-\lambda^\ast}{\lambda^\ast}}_{>0,\ \text{by}\
            \lambda^\ast \in (0,1)}
            \langle \Vector{n}(\hat{x}),
            y -\hat{x} \rangle
            \overset{\eqnref{outer_hits}}{>} 0.
        \end{equation}
    \end{proof}

    \begin{rem}[Unique blocker condition]
        In the proof of \lemref{frusta_visibility}, we only used the fact that
        in the case of a blocked light interaction in \eqnref{dedup} it holds
        $\lambda^\ast \in (0,1)$.
        Thus, we do not use that $\varphi(y,z)$ is the first blocker but
        only that $\varphi(y,z)$ gives a unique blocker and that
        \eqnref{outer_hits} holds.
    \end{rem}

    With \lemref{frusta_visibility} the proof $\Op{K}_\mathrm{free}-\Op{A}
    \equiv \Op{K}$ follows by short calculations.

    \begin{rem}[Equivalence of the discrete iterations]
        \remlab{equiv_disc}
        Under the modeling assumption \eqnref{outer_hits},
        the equivalence of the discrete antiradiosity iteration of
        \secref{antirad_disc} follows similarly, since it holds for
        quadrature points $x_l$, $x_j$ with $H(x_l,x_j) = 1$,
        \begin{equation}
            1_{\mathcal{B}_{lj}\neq \emptyset}(l,j) = 1 - V^\ast(x_l,x_j),
            \eqnlab{disc_vis}
        \end{equation}
        and thus  $\tilde{\Op{K}}_\mathrm{free} - \tilde{\Op{A}} =
        \tilde{\Op{K}}$, where $\tilde{\Op{K}}$
        is the discrete
        version of $\Op{K}$ \eqnref{op_formu} following the discretization
        scheme of \secref{antirad_disc}.
        The identity \eqnref{disc_vis} holds since for an occluded interaction
        \eqnref{outer_hits}
        gives us the facing condition in \eqnref{blocker_set}, and then due to
        planarity of the blocker the
        implication follows as in the proof of \lemref{frusta_visibility}.
        Conversely, $B_{lj} \neq \emptyset$ implies that the interaction is
        occluded.
        The convergence of the discrete system depends on the quadrature error,
        as this error may lead to the spurious generation of light.
        Let us suppose the midpoint row sums satisfy $\sum_{j}
        \tilde{\Op{K}}_{i,j} \leq 1 + \varepsilon$ for every $i$, with
        $\varepsilon \geq 0$.
        Since $\tilde{\Op{K}}$ has only non-negative entries,
            $\lVert \tilde{\Op{R}} \tilde{\Op{K}}\rVert_\infty = \max_i
            ( \rho(x_i) \sum_{j} \tilde{\Op{K}}_{i,j} ) \leq
            (1+\varepsilon) \Norm{\rho}_\infty$.
        Hence, $\lVert \rho \rVert_\infty < 1 / (1+\varepsilon)$ recovers the
        continuous condition from \secref{analy_formu}.
    \end{rem}

    \section{Proof of normal-dependent admissibility condition}
    \seclab{proof_adm}
    \begin{lem}[Directional extent of an offset box]
        \lemlab{extent}
        Let $C$ and $D$ be octree clusters with $c_D$ being the center of $D$,
        using the notation of \secref{adm_prep}.
        Let $E_{c_D}$ be the zero-centered, symmetric axis-aligned box of
        offsets defined in \eqnref{aabb}.
        Moreover, let for $u_C \in \Sph^2$ and $\theta_C \in [0,\pi]$,
        \begin{equation}
            K_C \coloneqq \{ v \in \Sph^2 \colon \langle u_C, v \rangle \geq
            \cos \theta_C \}
            \eqnlab{normal_cone}
        \end{equation}
        be the normal cone of $C$ introduced in \secref{adm_prep}, using the
        notation therein.
        Then the extent of cluster $D$ in the directions relevant to cluster
        $C$, $h_{D,C}$, stated in \eqnref{extent}, satisfies
        \begin{equation}
            h_{D,C} = \max_{v\in K_C} \max_{\delta\in E_{c_D}}
            | \langle v, \delta \rangle |.
            \eqnlab{extent_def_claim}
        \end{equation}
    \end{lem}
    \begin{proof}
        The support of $E_{c_D}$ in the direction $v\in\Sph^2$ is
        \begin{equation}
            \max_{\delta\in E_{c_D}} \langle v, \delta \rangle =
            \max_{\substack{|\alpha_i| \leq s_i^{c_D},\\i\in\{1,\ldots,3\}}}
            \sum_{i=1}^{3}\alpha_i v_i \overset{\mathrm{(C)}}{=}
            \sum_{i=1}^{3} s_i^{c_D} |v_i| =
            \max_{b\in\{\pm 1\}^3} \langle v, w_b \rangle,
            \eqnlab{corner_max}
        \end{equation}
        where the equality $\mathrm{(C)}$ follows by maximizing each coordinate
        separately, and $w_b\in\R^3$ for $b\in \{\pm 1\}^3$ being the vertices
        of $E_{c_D}$ as in \eqnref{extent}.
        By this chain of equalities, it holds
        $\max_{\delta\in E_{c_D}} \langle v, \delta \rangle = \max_{\delta\in
        E_{c_D}} | \langle v, \delta \rangle |$.

        Moreover, it holds
        \begin{equation}
            \max_{v\in K_C} \max_{\delta\in E_{c_D}} \langle v, \delta \rangle
            \overset{\eqnref{corner_max}}{=}
            \max_{v\in K_C}\max_{b\in\{\pm 1\}^3} \langle v, w_b \rangle =
            \max_{b\in\{\pm 1\}^3}\max_{v\in K_C}\langle v, w_b \rangle.
        \end{equation}
        Thus, it remains to compute $\max_{v\in K_C}\langle v, w_b \rangle$.
        To this end, we fix $w\in \R^3$ for $G_C(w) \coloneqq \max_{v\in
        K_C}\langle v, w \rangle$, and note that for $w = 0$ the maximum is $0$.
        Then we consider two cases.

        First, let us assume that $w$'s direction lies inside the normal cone,
        i.e.\ $w / \Norm{w} \in K_C$.
        In this case, due to the Cauchy-Schwarz inequality, the maximum is
        attained for $v = w / \Norm{w}$ with $G_C(w) = \Norm{w}$.
        The assumption $w / \Norm{w} \in K_C$ is by \eqnref{normal_cone}
        equivalent to
        \begin{equation}
            \langle u_C, w / \Norm{w} \rangle \geq \cos \theta_C \quad
            \Longleftrightarrow \quad
            \langle u_C, w \rangle \geq \Norm{w} \cos \theta_C.
        \end{equation}
        This is the first case in \eqnref{extent}, and its formulation includes
        the case $w=0$.

        Second, we assume that $w$'s direction is outside of the normal cone,
        i.e.\ $w / \Norm{w} \notin K_C$.
        We decompose $w\in\R^3$ and $v\in K_C$ into their parts parallel and
        orthogonal to the cone axis $u_C$, obtaining
        \begin{align}
            \begin{aligned}
            w = \langle u_C, w \rangle u_C + w_\perp \quad &\text{with} \quad
            w_\perp = w - \langle u_C, w \rangle u_C,\ \text{and}\\
            v = \underbrace{\langle u_C, v \rangle}_{\eqqcolon \alpha} u_C +
            \sqrt{1 - \alpha^2}z \quad &\text{with} \quad z \perp u_C \
            \text{and}\ \Norm{z} = 1.
            \eqnlab{ortho_decomp}
            \end{aligned}
        \end{align}
        Then we compute
        \begin{equation}
            \langle v, w \rangle = \langle \alpha u_C + \sqrt{1 - \alpha^2}z,
            \langle u_C, w \rangle u_C + w_\perp \rangle =
            \alpha  \langle u_C, w \rangle + \sqrt{1-\alpha^2} \langle z,
            w_\perp \rangle,
        \end{equation}
        which is maximal for fixed $\alpha$ for $z = w_\perp / \Norm{w_\perp}$,
        $w_\perp \neq 0$, leaving a scalar maximization over $\alpha$ of the
        function
        $f(\alpha) \coloneqq \alpha  \langle u_C, w \rangle + \sqrt{1-\alpha^2}
        \Norm{w_\perp}$ with $\alpha \in [\cos \theta_C, 1]$.
        If $w_\perp = 0$, the outside-cone assumption implies
        $w = - \Norm{w} u_C$, and thus $f(\alpha) = - \Norm{w} \alpha$ whose
        maximum on $\alpha \in [\cos \theta_C, 1]$ is attained at $\alpha =
        \cos \theta_C$.
        By \eqnref{ortho_decomp} and the Pythagorean theorem, we have
        \begin{equation}
            \Norm{w_\perp} = \sqrt{\Norm{w}^2 - \langle u_C, w \rangle^2},
            \eqnlab{apply_pyht}
        \end{equation}
        thus compute the derivative of $f$ for $\Norm{w_\perp} > 0$ as
        \begin{equation}
            f'(\alpha) = \langle u_C, w \rangle -
            \frac{\alpha}{\sqrt{1-\alpha^2}} \Norm{w_\perp}
            \overset{\eqnref{apply_pyht}}{=}
            \Norm{w_\perp} \left(\frac{\langle u_C, w \rangle /
            \Norm{w}}{\sqrt{1 - (\langle u_C, w \rangle/\Norm{w})^2}} -
            \frac{\alpha}{\sqrt{1- \alpha^2}}\right).
        \end{equation}
        By the assumption $w / \Norm{w} \notin K_C$, we have $\langle u_C, w
        \rangle / \Norm{w} < \cos \theta_C \overset{(v\in K_C)}{\leq} \alpha$.
        Using that $t \mapsto t / \sqrt{1 - t^2}$ is strictly monotone
        increasing on $(-1,1)$, we have shown that $f'(\alpha) < 0$ for $\alpha
        \in (\cos\theta_C, 1)$.
        Hence, by continuity, $f$ attains its maximum on the cone boundary for
        $\alpha = \cos
        \theta_C$.
        This proves \eqnref{extent_def_claim} since the resulting
        \begin{equation}
            G_C(w) = \langle u_C, w \rangle \cos \theta_C +
            \sqrt{1-\cos^2\theta_C} \Norm{w_\perp}
            \overset{\eqnref{apply_pyht}}{=}
            \langle u_C, w \rangle \cos \theta_C + \sin \theta_C
            \sqrt{\Norm{w}^2 - \langle u_C, w \rangle^2}
        \end{equation}
        equals the second case of \eqnref{extent} if we substitute $w$ by $w_b$.
    \end{proof}

    \begin{thm}[Normal-dependent admissibility conditions]
        Let $A$ and $B$ be two nonempty clusters with centers $c_A$, $c_B$, and
        offset boxes $E_{c_A}$, $E_{c_B}$ as in \secref{adm_prep}.
        Their normal cones are $K_A$ and $K_B$ as in \lemref{extent}.
        Let $C \in \{A, B\}$ and assume for every $x\in C$,
        $x - c_C \in E_{c_C}$ and $\Vector{n}(x)\in K_C$.
        Additionally, we assume for $K_C$ that $\theta_C\in[0,\pi/2)$.
        We define $a_C$, $b_C$, $U_C$, $L_C$ by
        \eqnref{proj} and \eqnref{bounds}, and define $r_A$ and $r_B$ as in
        \eqnref{comb_extents}.
        Then the following sufficient conditions hold.
        \begin{description}
            \item[Culling.] If $U_A + r_A \leq 0$ or $U_B + r_B \leq 0$, cf.\
            \eqnref{non_facing}, then
            \begin{equation}
                \forall x \in A, y\in B \colon \langle \Vector{n}(x), y-x\rangle
                \leq U_A + r_A \leq 0 \quad \text{or}\quad
                \langle\Vector{n}(y),x-y\rangle \leq U_B +r_B \leq 0.
                \eqnlab{culling_expl}
            \end{equation}
            In particular, it holds $H(x,y) = 0$ for all $(x,y)\in A \times B$.
            \item[Full mutual facing.] If $L_A > r_A$ and $L_B > r_B$, cf.\
            \eqnref{facing_mix}, then
            \begin{equation}
                \forall x\in A, y\in B\colon \langle \Vector{n}(x), y- x\rangle
                \geq L_A - r_A > 0\quad \text{and} \quad
                \langle \Vector{n}(y), x -y\rangle \geq L_B - r_B > 0.
                \eqnlab{facing_expl}
            \end{equation}
            In particular, it holds $H(x,y) = 1$ for all $(x,y) \in A \times B$.
        \end{description}
    \end{thm}
    \begin{proof}
        We set $d \coloneqq c_A - c_B$, $q_A \coloneqq -d$ and $q_B \coloneqq
        d$.
        For $x\in A$ and $y\in B$, we write $x= c_A + \delta_x$ and $y = c_B +
        \delta_y$.
        Then it holds $\delta_x \in E_{c_A}$ and $\delta_y \in E_{c_B}$.
        By \lemref{extent}, it holds for every $v \in K_C$,
        \begin{equation}
            | \langle v, \delta_y - \delta_x \rangle | \leq
            | \langle v, \delta_y \rangle | + | \langle v, \delta_x \rangle |
            \leq h_{B,C} + h_{A,C} = r_C.
            \eqnlab{offset_est}
        \end{equation}
        We compute $y - x = q_A + \delta_y - \delta_x$, and thus obtain by
        \eqnref{offset_est} and $\Vector{n}(x) \in K_A$,
        \begin{equation}
            \langle \Vector{n}(x), q_A \rangle = \langle \Vector{n}(x),
            y-x\rangle + \underbrace{\overbrace{\langle \Vector{n}(x), \delta_x
            - \delta_y
            \rangle}^{\geq -r_A}}_{\leq r_A}.
        \end{equation}
        By this estimate and an analogous estimate for $y$ and $q_B$, we have
        \begin{align}
            \begin{aligned}
            \langle \Vector{n}(x), q_A \rangle -r_A &\leq \langle
            \Vector{n}(x),
            y -x\rangle \leq  \langle \Vector{n}(x), q_A \rangle + r_A,\\
            \langle \Vector{n}(y), q_B \rangle -r_B &\leq \langle
            \Vector{n}(y),
            x -y\rangle \leq  \langle \Vector{n}(y), q_B \rangle + r_B.
            \eqnlab{facing_bounds}
            \end{aligned}
        \end{align}
        These estimates still depend on the point-wise normal.
        That is why we minimize and maximize the scalar product $\langle v,
        q_C \rangle$ over the normal cone $K_C$.
        To this end, we choose $\Vector{n}_\pm(\psi) \in K_C$ a vector with
        the angle $\psi\in[0,\theta_C]$ to the cone axis $u_C$ such that
        \begin{equation}
            \Vector{n}_\pm(\psi) = \cos (\psi) u_C + \sin (\psi)
            q_{C,\perp}^\pm\quad
            \text{with}\ q_{C,\perp}^\pm \coloneqq \pm \frac{q_C - a_C
            u_C}{\Norm{q_C - a_C u_C}},\ q_{C,\perp}^\pm \perp u_C,
        \end{equation}
        where by the Pythagorean theorem it holds $\Norm{q_C - a_C u_C}^2 =
        \Norm{q_C\times u_C}^2 =
        \Norm{q_C}^2 - a_C^2 = b_C^2$.
        If $b_C = 0$, $q_{C,\perp} = \pm z$ for any unit direction $z \perp
        u_C$, and \eqnref{worst_angle} holds by $\langle
        z,q_C\rangle=0=b_C$.
        Then for $b_C \neq 0$,
        \begin{equation}
            \langle \Vector{n}_\pm(\psi), q_C \rangle = \cos \psi \langle u_C,
            q_C\rangle + \sin \psi \langle q_{C,\perp}^\pm, q_C \rangle =
             \cos \psi \underbrace{\langle u_C, q_C\rangle}_{=a_C} \pm  \sin
             \psi
             \underbrace{\frac{\langle
             q_C - a_C u_C, q_C -a_C u_C\rangle}{b_C}}_{=b_C},
            \eqnlab{worst_angle}
        \end{equation}
        where we use $q_{C,\perp} \perp u_C$.
        We note that for any $v\in\Sph^2$ with $\langle v, u_C\rangle = \cos
        \psi$ due to
        \begin{align}
            \begin{aligned}
            | \langle v, q_C \rangle - a_C \cos\psi | &= | \langle v - \cos
            (\psi) u_C ,q_C
            \rangle | =
            | \langle v - \cos (\psi) u_C ,q_C -a_C u_C \rangle |\\
            &\leq
            \Norm{v - \cos (\psi) u_C} \Norm{q_C - a_C u_C} =
            \sin (\psi) b_C,
            \end{aligned}
        \end{align}
        $\Vector{n}_\pm(\psi)$ maximizes and minimizes \eqnref{worst_angle},
        respectively.

        To minimize this scalar product in $\psi$, we note that by $\psi \in
        [0,\theta_C] \subset [0,\pi/2)$, $b_C \sin \psi \geq 0$.
        Moreover, by the full mutual facing assumption, it holds
        \begin{equation}
            L_C > r_C \overset{\eqnref{extent_def_claim}}{\geq} 0 \quad
            \Longrightarrow \quad
            a_C \underbrace{\cos \theta_C}_{\geq 0} - \underbrace{b_C \sin
            \theta_C}_{\geq 0}
            \geq 0\quad \Longrightarrow \quad a_C \geq 0.
            \eqnlab{sign_est}
        \end{equation}
        Thus, we choose the negative sign for $q_{C,\perp}$, and note that for
        $\psi\in[0,\pi/2)$,
        \begin{equation}
            \frac{d}{d\psi} \left( a_C \cos \psi  - b_C\sin \psi \right) =
            -a_C\sin\psi - b_C\cos\psi \leq 0.
            \eqnlab{deriv_opt}
        \end{equation}
        Consequently, the minimum is attained for $\psi = \theta_C$, and we
        obtain
        \begin{equation}
            \min_{v\in K_C} \langle v, q_C \rangle = a_C \cos \theta_C - b_C
            \sin \theta_C = L_C.
        \end{equation}
        Together with \eqnref{facing_bounds}, we have shown
        \eqnref{facing_expl}.
        Analogously, the culling assumption gives $U_C \leq -r_C \leq 0$, and
        hence similar to \eqnref{sign_est}, we obtain $a_C \leq 0$.
        Then we choose the positive sign for $q_{C,\perp}$ by similar
        computations to \eqnref{deriv_opt},
        \begin{equation}
            \max_{v\in K_C} \langle v, q_C \rangle = a_C \cos \theta_C + b_C
            \sin \theta_C = U_C,
        \end{equation}
        which leads again together with \eqnref{facing_bounds} to
        \eqnref{culling_expl}.
    \end{proof}

    \section{Proof of shadow-driven refinement criterion}
    \seclab{proof_shadow_err}
    We prove the shadow-driven refinement criterion \eqnref{shadow_estimate}
    of \secref{shadow_refinement}.
    As part of this proof, we show the rotation of frusta side planes bound
    \eqnref{shadow_rotate} as well as the angular displacement bound
    \eqnref{shadow_pointwise}.
    All angles and solid angles are measured from the virtual frustum apex $y
    \in \R^3$.

    The setting is that we have a planar polygonal blocker $X \subset \R^3$ and
    a convex enclosure of source points $Q \subset \R^3$ with $y \in Q$.
    Moreover, Q lies strictly in front of the oriented blocker $X$.
    We consider an edge $e$ of $X$, where $u_e\in\Sph^2$ is its unit direction
    and $x_e\in\R^3$ the orthogonal projection of $y$ onto the line containing
    $e$.
    Thus, $d_e = \Norm{y - x_e} > 0$ and $q_e = (y - x_e)/d_e$ is the unit
    direction from the edge $e$ towards $y$ orthogonal to $e$.
    We complete the orthonormal system with $m_e = u_e \times q_e$.
    Then the directional extents $s_{\perp,e}$ and $s_{\parallel,e}$ satisfy
    \begin{equation}
        \forall \xi \in Q \colon | \langle \xi - y, q_e \rangle | \leq
        s_{\parallel, e}\quad \text{and}\quad
         | \langle \xi - y, m_e \rangle | \leq s_{\perp,e}.
    \end{equation}
    We write $d_e^{(s)} = \operatorname{dist}(Q,e)$, i.e.\ the distance between
    the source enclosure and the edge segment.
    Let $h\in\R_{\geq 0}$ be the maximum depth of the scene's AABB $B$ behind
    the blocker plane, i.e.\ $h = \max (0, \max_{z \in B}
    (\langle a_X, z - x_0 \rangle))$ for the blocker back-face normal $a_X$ and
    any $x_0\in X$.

    \begin{thm}[Shadow-driven refinement]
        We assume the setting described in this section and
        \secref{shadow_refinement}.
        For $y'\in Q$, we consider the visibility change with respect to $X$
        caused by moving the source along the line segment from $y$ to $y'$.
        For each blocker edge $e$, we write $\Omega_e$ for all directions
        from the fixed point $y$ to points within the scene's AABB that
        lie in the frustum side face generated by $e$ and some $y''$ in the
        mentioned line segment.
        Then every target point whose visibility differs between $y$ and $y'$
        has its direction in $\cup_e \Omega_e$.
        Moreover, it holds for the transverse angular displacement from the
        original
        side plane through $y$ and $e$,
        \begin{equation}
            \forall \omega\in \Omega_e \colon
            \psi_e(\omega) \coloneqq \arcsin |\langle m_e,\omega \rangle|
            \leq \overline{p_e}
            \eqnlab{angular_displ}
        \end{equation}
        with $\overline{p_e}$ from \eqnref{shadow_pointwise}.
        Furthermore, for any $\tau_{\mathrm{p}} \in \R_{\geq 0}$, we have
        \begin{equation}
            \left| \bigcup_e \{\omega \in \Omega_e \colon \psi_e(\omega) >
            \tau_{\mathrm{p}} \} \right| \leq
             \sum_{e} \overline{\alpha_e} \max (\overline{p_e} -
             \tau_{\mathrm{p}},0),
             \eqnlab{solid_angle_excess}
        \end{equation}
        where $|\cdot|$ denotes the solid angle, and $\overline{\alpha_e}$ is
        from \eqnref{shadow_estimate}.
        Thus, \eqnref{shadow_estimate} bounds the solid angle of directions
        that exceed the point-wise criterion by $\tau_{\mathrm{s}}$.
    \end{thm}
    \begin{proof}
        We write $\delta = y' - y$ and $y_\lambda = y + \lambda \delta$ for
        $\lambda\in[0,1]$.
        If the visibility of a target point in the scene changes, the
        intersection of its sightline with the blocker passes some blocker
        boundary edge $e$.
        For this source position the target lies in the associated frustum side
        face.
        Hence, its direction from $y$ is in $\Omega_e$, which proves the first
        statement.

        We proceed by showing \eqnref{shadow_rotate}, and omit the edge
        subscript $e$ in the remainder of the proof.
        Let $\delta_m = \langle \delta, m \rangle$ and $\delta_q = \langle
        \delta, q \rangle$ be the projected source shifts.
        In the cross section orthogonal to $e$, %
        $y'_\lambda$ has the coordinates $(d+\lambda \delta_q, \lambda
        \delta_m)^\top$
        for the origin $x$ in the basis $(q,m)^\top$.
        By the assumption $d > s_\parallel$ argued before
        \eqnref{shadow_rotate}, we have $d + \lambda \delta_q \geq d -
        s_\parallel > 0$.
        Therefore, we obtain for the side plane rotation,
        \begin{equation}
            \theta(\lambda) = \arctan \frac{\lambda |\delta_m|}{d + \lambda
            \delta_q} \leq
            \arctan \frac{s_\perp}{d - s_\parallel} = \overline{\theta}.
        \end{equation}

        For \eqnref{shadow_pointwise}, we set $\theta = \theta(\lambda) \leq
        \overline{\theta}$.
        Since the back-face normal of the blocker satisfies $a_X \perp u$,
        we can project onto the plane containing $y$ that is orthogonal
        to $u$ without changing $h$.
        The angular displacement $\psi$ can only increase under this
        projection because any $\omega\in\Omega$ has the form $(z - y) /
        \Norm{z-y}$, after the projection the scalar product in
        \eqnref{angular_displ} remains unchanged, but the norm may decrease as
        the $u$ component is removed.
        Thus, $\psi$ is non-decreasing under this projection.

        Let $v_\theta$ be the unit direction of the shifted shadow ray.
        Its intersection $P=x + \ell_\theta v_\theta$ with the plane parallel
        to the blocker at depth $h$ behind it satisfies
        \begin{equation}
            h = \ell_\theta \langle a_X, v_\theta \rangle =
            \ell_\theta (c \cos \theta \pm k \sin \theta)\quad
            \text{with}\ \ell_\theta \coloneqq\Norm{P -x},
        \end{equation}
        where $c = \cos \gamma$ and $k = \sin \gamma$ with $\gamma =
        \measuredangle (a_X, -q)$, cf.\ \secref{shadow_refinement}.
        Then the right triangle formed by a perpendicular from $P$ to the
        nominal shadow ray, which originates in $y$,
        gives for the angular displacement,
        \begin{equation}
            \tan \beta = \frac{\ell_\theta \sin \theta}{d +
            \ell_\theta\cos\theta} =
            \frac{h \tan \theta}{d (c \pm k \tan\theta) + h}.
            \eqnlab{tan_pointwise}
        \end{equation}
        By the monotonicity of $\arctan$ and of the expression above in
        $\tan\theta$, we have shown the non-grazing branch of
        \eqnref{shadow_pointwise}.
        The $+$ and $-$ in \eqnref{tan_pointwise} correspond to the rotations
        initially toward and away from $a_X$, respectively.
        In the $-$ case the shifted shadow ray becomes parallel to the blocker
        plane for $\gamma + \theta = \pi / 2$, and we bound $\beta < \theta <
        \pi /2 - \gamma$.

        It remains to show \eqnref{solid_angle_excess}, i.e.\ to translate the
        angular displacement \eqnref{shadow_pointwise} into a solid angle
        statement.
        To this end, we use the radial-projection bound of
        \eqnref{radial_curve_bound}, where we employ $\operatorname{dist}(Q,e)
        = d^{(s)}$ as separation bound.
        Thus every projection of $e$ from a point in $Q$ has a length in
        $\Sph^2$ of at most $ \left| e \right| / d^{(s)}$.
        Since a line segment subtends an angle smaller than $\pi$, its projected
        length is bounded by $\overline{\alpha_e} = \min (\pi, \left| e \right|
        / d^{(s)})$.
        For an infinitesimal plane rotation $d\beta$, an arc of length $L$
        sweeps at most $L\,d\beta$ of solid angle, because its displacement
        orthogonal to the arc is at most $d\beta$, while motion along the arc
        adds no area.
        By \eqnref{angular_displ}, we have for each edge,
        \begin{equation}
            \left|  \{\omega \in \Omega_e \colon \psi_e(\omega) >
            \tau_{\mathrm{p}} \} \right| \leq
            \int_{\tau_{\mathrm{p}}}^{\max(\tau_{\mathrm{p}},\overline{p_e})}
            \overline{\alpha_e} \Diff{\beta} =
            \overline{\alpha_e}\max(\overline{p_e}-\tau_{\mathrm{p}}, 0).
        \end{equation}
    \end{proof}

    \section{Proof of convergence of QMC for visibility/occlusion}
    \seclab{proof_qmc}
    In this section, we prove the convergence of QMC for occluded radiosity
    transport by leveraging our new reformulation of the radiosity equation
    \eqnref{antirad_iter}, as a key ingredient.
    The resulting theorem extends beyond the specific methods and algorithms
    presented in this work.
    Our main goal is to establish a quantitative error bound for the QMC
    integration of the transport integral \eqnref{qmc_pullback}, which we derive
    below.
    As noted in \cite{Keller96}, the integrand is, in general, of unbounded
    Hardy-Krause variation due to the visibility discontinuities.
    Therefore, the classical Koksma-Hlawka inequality \cite{Hlawka61,
    Niederreiter92} does not yield a finite bound.

    The core idea of the proof is to exploit the explicit occlusion geometry in
    our reformulation to show that a reasonable geometric and mesh regularity
    implies a bound on the discrepancy of the occlusion set and
    the set of mesh-edge jumps of the integrand, i.e.\
    we bound how well a given deterministic point set resolves the partition
    induced by the sets' boundary.
    To this end, we control the boundary complexity of these sets and
    invoke the Niederreiter-Wills theorem
    \cite{NiederreiterWills75,Niederreiter92} to obtain the desired discrepancy
    bound.

    \subsection{Derivation of the integrand}
    \seclab{qmc_integrand}
    We begin with a tautological reformulation of the antiradiosity calculation
    to derive the QMC integrands, and then proceed to establish the provable
    convergence of the QMC quadrature.

    The objective is to compute occlusion by the antiradiosity operator
    \begin{equation}
           (\Op{A}B^{(k)}_\mathrm{occ})(z) =
           \int_S B^{(k)}_\mathrm{occ}(y) H(z,y) (1-V^\ast(z,y)) k(z,y)
           \Diff{\mathcal{S}(y)},
    \end{equation}
    where equality holds by \eqnref{frusta_vis_collapsed}.
    In the first pass, we already approximate the unoccluded transport for
    each source cluster $\{C_i\}_{i=1}^{C_N},  C_i \subset S$.
    Now we consider the fraction of blocked light at a target point $z\in S$,
    \begin{equation}
        w_i(z) \coloneqq
        \frac{\int_{C_i} B^{(k)}_\mathrm{occ}(y) H(z,y)
        (1-V^\ast(z,y)) k(z,y)\Diff{\mathcal{S}(y)}}{\int_{C_i}
        B^{(k)}_\mathrm{occ}(y) H(z,y)k(z,y) \Diff{\mathcal{S}(y)}} \in [0,1].
        \eqnlab{fractional_vis}
    \end{equation}
    The denominator is non-zero since the output of the first pass ensures
    that in the second pass we only consider cluster-point pairs $(C_i,z)$ for
    which the occlusion-free radiosity transport is non-zero.
    This allows us to rewrite the far-field evaluation of the second pass as
    \begin{equation}
        \sum_{i=1}^{C_N}\int_{C_i} B^{(k)}_\mathrm{occ}(y) H(z,y)
        (1-V^\ast(z,y)) k(z,y) \Diff{\mathcal{S}(y)} =
        \sum_{i=1}^{C_N} w_i(z) \int_{C_i} B^{(k)}_\mathrm{occ}(y) H(z,y)k(z,y)
        \Diff{\mathcal{S}(y)},
    \end{equation}
    where the integral without $V^\ast$ is already approximated in the first
    pass, and the remaining task is to compute the fraction of blocked light
    $w_i(z)$.
    Beyond computational efficiency, reusing the first-pass approximation is
    critical because the term is subtracted from the unoccluded transport
    approximation, and thus accurate reuse ensures consistent occlusion.
    The near-field contributions are computed similarly as integrals of the
    surfaces in a leaf and are therefore omitted in this section.

    The discretized scene for a mesh parameter $h\in\R_{> 0}$ is the disjoint
    union $S_h = \bigcup_{k=1}^K X^{(k)}_h$ with $X_h^{(k)}$ being the
    approximation to a surface as defined for \eqnref{radiosity}, and is
    obtained by approximating the scene's geometry using a triangulation
    $\mathcal{T}_h$.
    The number of patches $K$ is finite and independent of $h$.
    The core of approximating $w_i(z)$ is to approximate an integral of the form
    \begin{equation}
        \int_{S_h} g_h(z,y) 1_{O_h(z)}(y)  \Diff{\mathcal{S}(y)}=
        \sum_{k=1}^K \int_{X_h^{(k)}} g_h(z,y) 1_{O_h(z)}(y)
        \Diff{\mathcal{S}(y)},
        \eqnlab{disc_source}
    \end{equation}
     where $O_h(z) = \{y \in S_h \colon V_h^\ast(z,y)=0\} \subset S_h$
     is a mesh-dependent set representing the occlusion,
    and $g_h(z,y) = B_h(y) H(z,y)k(z,y, \Vector{n}_h(y))$ a piece-wise function,
    since the iterate $B_h$ and the normal field $\Vector{n}_h$ are
    piece-wise per triangle, and thus jump across mesh edges.
    For controlling the irregularity of $1_{O_h(z)}$, our reformulation
    provides the central proof idea of estimating the shadow boundary
    complexity, cf.\ \secref{proof_qmc_tech}.

    In the remainder, we consider a fixed source patch $X_h$ and we pull back
    the surface patch $X_h$ to $[0,1]^2$ by a parametrization $\Phi_h \colon
    [0,1]^2 \to X_h$, which is, as well as its
    inverse, Lipschitz continuous with $\operatorname{Lip}(\Phi_h) \leq L_+$
    and
    $\operatorname{Lip}(\Phi_h^{-1})\leq L_-$ independent of $h$, cf.\
    \defnref{qmc_adm}.
    Thus, $\Phi_h$ is uniformly well conditioned under mesh refinement,
    e.g.\ it excludes an $\LO{1}$ region of parameter space being collapsed to a
    physical region that vanishes with mesh refinement.
    The QMC approximation of
    \begin{align}
        \begin{aligned}
        \int_{X_h} g_h(z,y) 1_{O_h(z)}(y)  \Diff{\mathcal{S}(y)}
        &= \int_{[0,1]^2} g_h(z,\Phi_h(u)) 1_{O_h(z)}(\Phi_h(u))
        \underbrace{\sqrt{\det(D\Phi_h(u)^\top D\Phi_h(u))}}_{\eqqcolon
        J_{\Phi_h}(u)} \Diff{u}\\
        &=\int_{[0,1]^2} \underbrace{g_h(z,\Phi_h(u)) J_{\Phi_h}(u)}_{\eqqcolon
        f_{z,h}(u)}
        1_{A_h(z)}(u) \Diff{u} = I_h(z),
        \end{aligned}
        \eqnlab{qmc_int_trafo}
    \end{align}
    for $A_h(z) \coloneqq \Phi_h^{-1}(O_h(z) \cap X_h)$ and a deterministic
    point set $P_L \coloneqq \{u_1, \ldots, u_L\} \subset [0,1]^2$,
    $L\in\N$, is
    \begin{equation}
        Q_{L,h}(z) = \frac{1}{L} \sum_{i=1}^{L} f_{z,h}(u_i)
        1_{A_h(z)}(u_i).
        \eqnlab{qmc_sampling}
    \end{equation}
    Here, we can evaluate $f_{z,h}$ point-wise by using for each shared edge
    in $\mathcal{T}_h$ a fixed but arbitrary evaluation triangle and use a
    continuous continuation of $J_{\Phi_h}$ on this triangle.

    \subsection{Geometry and mesh assumptions}
    \seclab{qmc_assum}
    Before we provide our proof we state our assumptions on the underlying
    scene geometry and mesh family that approximates the geometry.
    The setup is as in \thmref{qmc_bound}, and we state the assumptions for
    a generic smooth surface $Y \subset S$ and its triangulated approximation
    $Y_h \subset S_h$ with the common triangulation $\mathcal{T}_h$.
    In (G1) and (M4) $Y$ denotes each of the blocker patches
    $\Sigma^{(j)}$. In (M1) and (M2) $Y$ is either the source patch $X$ or
    one of the blocker patches $\Sigma^{(j)}$.
    Mesh assumption (M3) is imposed on the global triangulation $\mathcal{T}_h$.
    As in \thmref{qmc_bound}, $z$ is in the following the fixed target point.
    We start with our assumption on the underlying geometry.
    \begin{description}
        \item[(G1) Regular contour geometry.]  We define for $x\in Y$
        the function $\psi (x) \coloneqq \langle \Vector{n}(x), x - z \rangle$,
        and the contour set $\mathcal{C}_Y \coloneqq \psi^{-1} (\{0\})$.
        Then $\mathcal{C}_Y$ is a finite union of $C^1$ curves, i.e.\
        \begin{equation}
            \mathcal{C}_Y = \bigcup_{j=1}^{K_{\mathcal{C}_Y}} \gamma_j (I_j)
            \qquad
            \text{for} \qquad
            I_j \in \{[0,1], \Sph^1\},\
            \gamma_j \colon I_j \to Y\ \text{is}\ C^1\ \text{and
            injective.}
            \eqnlab{c1_union}
        \end{equation}
        Additionally, it holds
        \begin{equation}
            \exists \rho > 0, c > 0
            \forall x\in Y\,\colon
            \operatorname{dist}_Y (x,\mathcal{C}_Y) < \rho
            \Longrightarrow|\psi(x)|
            \geq c
            \operatorname{dist}_Y(x,\mathcal{C}_Y),
            \eqnlab{grazing}
        \end{equation}
        where $\operatorname{dist}_Y(x,\mathcal{C}_Y) \coloneqq
        \inf_{y\in \mathcal{C}_Y} d_Y (x,y)$ with $d_Y(x,y)$ the geodesic
        distance between $x$ and $y$ on $Y$.
    \end{description}

    The following four assumptions are on the mesh family approximating
    the underlying geometry.
    \begin{description}
        \item[(M1) Uniform correspondence.] $\mathcal{T}_h(Y) \coloneqq \{T \in
        \mathcal{T}_h \colon T \subset Y_h\}$ is a
        conforming
        and consistently oriented triangulation of the $2$-manifold $Y_h$
        with boundary and $Y_h =
        \bigcup_{T\in\mathcal{T}_h(Y)} T$.
        For sufficiently small $h$ there exists a homeomorphism
        \begin{equation}
            p_h^Y \colon Y_h \to Y\quad \text{such that}\quad
            p_h^Y(\partial Y_h) = \partial Y,\ \text{and}\
            p_h^Y, (p_h^Y)^{-1}\ \text{are Lipschitz continuous},
        \end{equation}
        where the Lipschitz constants $\operatorname{Lip}(p_h^Y)$ and
        $\operatorname{Lip}((p_h^Y)^{-1})$ are independent of $h$.
    \end{description}

    \begin{description}
        \item[(M2) First-order geometric approximation.] It holds
        for $h_T \coloneqq \operatorname{diam} T$,
        \begin{equation}
            \forall T \in \mathcal{T}_h(Y) \colon
            \sup_{x\in T} \Norm{x-p_h^Y(x)} \leq C_\mathrm{pos} h_T
            \qquad
            \text{and}
            \qquad
            \sup_{x\in T} \Norm{\Vector{n}_T - \Vector{n}(p_h^Y(x))}
            \leq C_\mathrm{nor} h_T,
        \end{equation}
        where $\Vector{n}_T$ is the normal of the triangle $T$, and
        $C_\mathrm{pos}$ as well as $C_\mathrm{nor}$ are independent of $T$ and
        $h$.
    \end{description}

    \begin{description}
        \item[(M3) Global shape regularity.]
        There exists a
        constant $c_\mathrm{sh} > 0$ such that
        for each triangle $T\in \mathcal{T}_h$, it holds
        \begin{equation}
            |T| \geq c_\mathrm{sh} h_T^2,
            \eqnlab{global_shape_reg}
        \end{equation}
        where $|T|$ is the surface area of $T$.
    \end{description}

    \begin{description}
        \item[(M4) Length of discrete contour-boundary set.]
        We define for $T \in \mathcal{T}_h(Y)$ the local facing value as
        $q_T (z) \coloneqq \langle \Vector{n}_T, x -z \rangle$ with $x\in T$,
        being independent of the concrete choice of $x$.
        Let
        \begin{align}
            \begin{aligned}
            G_h^Y(z) \coloneqq \partial\mathcal{T}_h(Y)\ \cup\
             &\{e=T^{(1)} \cap T^{(2)}\ \text{an edge} \colon
            T^{(1)},\ T^{(2)}\in \mathcal{T}_h(Y),\ q_{T^{(1)}}(z)q_{T^{(2)}}(z)
            \leq 0\}
            \end{aligned}
        \end{align}
        be the set of boundary and contour edges in $\mathcal{T}_h(Y)$. Then it
        holds
        \begin{equation}
            \sup_{h\in(0,h_0]} \mathcal{H}^1(G_h^Y(z)) < \infty.
        \end{equation}
    \end{description}

    (G1) and (M4) are imposed point-wise in the target point $z$,
    whereas (M1), (M2) and (M3) are independent of $z$.
    Therefore, the constant in the resulting error bound depends on $z$.
    Extending the convergence statement, e.g.\ to $L^2$ as
    observed in \secref{num_convergence}, requires controlling the $z$-dependent
    error estimate constant, e.g.\ by square integrability.
    Such a condition means in particular for these assumptions that target
    points with large constants in (G1) and (M4) are rare in an
    area-weighted sense.

    To gather the presented and additional more technical assumptions, we
    define a QMC-admissible scene approximation.
    \begin{defn}[QMC-admissible scene approximation]
        \defnlab{qmc_adm}
        Let $S$ be a scene as defined for \eqnref{radiosity}, and $S_h$ an
        approximation to the smooth scene geometry obtained by a triangulation
        $\mathcal{T}_h$ with mesh parameter  $h \coloneqq \max_{T\in
        \mathcal{T}_h} \operatorname{diam} T$.
        $\mathbf{\Sigma} \coloneqq \{\Sigma^{(j)}\}_{j=1}^K$ is a finite
        collection of blocker surface patches, and $\mathbf{\Sigma}_h \coloneqq
        \{\Sigma_h^{(j)}\}_{j=1}^K$ a collection of approximate blocker
        surface patches.
        $X$ is a source surface patch and $X_h$ the approximation of it.
        Finally, let $\Phi \colon [0,1]^2 \to X$ be a parametrization of  $X$.
        We call the tuple
        \begin{align}
            (S, \{(S_h,\mathcal{T}_h)\}_{h\in(0,h_0]},
            X,
            \{X_h\}_{h\in(0,h_0]}, \mathbf{\Sigma},
            \{\mathbf{\Sigma}_h\}_{h\in(0,h_0]}, \Phi)
        \end{align}
        a QMC-admissible scene approximation at target point $z\in \R^3
        \setminus \bigcup_{j=1}^K\Sigma^{(j)}$ if the conditions below hold.
        The tuple is abbreviated by
        $\mathcal{D}_z(\{(S_h,\mathcal{T}_h)\}_{h\in(0,h_0]}, X,
        \{X_h\}_{h\in(0,h_0]})$.
        \begin{description}
            \item[Scene decomposition and regularity.] The source $X \subset S$
            and every blocker patch $\Sigma^{(j)}$ are compact, oriented
            $C^{1,1}$, i.e.\ $C^1$ and Lipschitz continuous first derivative,
            surface patches with $C^1$ boundary.
            Moreover,
            \begin{equation}
                \Sigma = \bigcup_{j=1}^K \Sigma^{(j)},
                \qquad
                \Sigma_h = \bigcup_{j=1}^K \Sigma_h^{(j)},
            \end{equation}
            $X_h$, and each $\Sigma_h^{(j)}$ are submeshes of the common scene
            triangulation $\mathcal{T}_h$ given by $\mathcal{T}_h(\cdot)$ as
            defined in (M1) above.
            \item[Geometry and mesh assumptions.] We require the geometry
            assumption (G1) on every $\Sigma^{(j)}$, and the
            mesh assumptions (M1) and (M2) for $(X,X_h)$ and each
            $(\Sigma^{(j)},\Sigma_h^{(j)})$,
            (M3) for the common scene triangulation $\mathcal{T}_h$, and
            (M4) for each $\Sigma_h^{(j)}$.
            (G1) and (M4) are with respect to $z$.
            \item[Source parametrization.] The function $\Phi$ is bi-Lipschitz
            with Lipschitz constants independent of $h$.
            With the uniform correspondence $p_h^X$ supplied by (M1), we define
            $\Phi_h \colon [0,1]^2 \to X_h$ by $\Phi_h = (p_h^X)^{-1} \circ
            \Phi$.
            Then the associated Jacobians satisfy
            $\Norm{J_{\Phi_h}}_{L^\infty([0,1]^2)} \leq C_J$,
            $\Norm{J_{\Phi_h} - J_{\Phi}}_{L^\infty(\Phi_h^{-1}(T))} \leq C_J'
            h_T$, $\operatorname{Lip}(J_{\Phi_h}|_{\Phi_h^{-1}(T)}) < L_J$,
            and $\operatorname{Lip}(J_\Phi) < \infty$.
            \item[Source-blocker contacts.]
            For each $j$, the intersections of $X^\circ$ with
            $(\Sigma^{(j)})^\circ$ consist only of finitely many tangential
            contact points, with no additional interior-interior or
            transverse crossings introduced under mesh refinement.
            This means for $\bar{h}\in(0,h_0]$, there exists $N_\mathrm{cont} <
            \infty$ such
            that
            \begin{equation}
                \sup_{h\in (0,\bar{h}]} \#\left( X^\circ_h \cap
                \bigcup_{j=1}^K \left(\Sigma_h^{(j)}\right)^\circ \right)
                \leq N_\mathrm{cont}.
                \eqnlab{interior_contacts}
            \end{equation}

            \item[Source ray intersections.]  For $\pi_z \colon \R^3
            \setminus \{z\} \to \Sph^2$  with
            $\pi_z(x) \coloneqq \frac{x-z}{\Norm{x-z}}$, and sufficiently small
            $h$, it holds $\esssup_{\omega \in \Sph^2} \# \{x \in X_h \colon
            \pi_z(x)=  \omega\} \leq M_z$ uniformly in $h$.
            Moreover, we assume for sufficiently small $h$,
            \begin{equation}
                \forall T\in \mathcal{T}_h(X)\, \forall y \in T \colon
                 r_{(0,1)}(z,y) \cap X_h = \emptyset.
                 \eqnlab{no_self_occ}
            \end{equation}
            This means that $X_h$ does not occlude itself.
            If this assumption fails, we can split $X$ into finitely many
            patches such that \eqnref{no_self_occ} holds for each of them.
            Each of these subpatches is considered as a separate source patch
            while some of the patches act as occluder patches.
        \end{description}
    \end{defn}

    \subsection{The proof of the quantitative QMC error bound}
    \seclab{proof_qmc_tech}
    Our proof of \thmref{qmc_bound} is based on bounding the two-dimensional
    Lebesgue measure, denoted by $\lambda_2$, of an $r$-tube around the
    boundary of the set of discontinuities in the integrand of
    \eqnref{qmc_pullback}.
    To this end, we prove a bound on the boundary of the occlusion set in the
    ray space and then transfer this result to the parameter space $[0,1]^2$.
    We control the discontinuities of $f_{z,h}$ by a tube bound as well by
    leveraging a layer cake argument to obtain the desired estimate through the
    super-level sets of the function.
    Finally, the tube bounds permit the application of the Niederreiter-Wills
    \thmref{tube} to bound the discrepancy, and thus the QMC quadrature
    error.

    We start with the definition of an $r$-tube.
    \begin{defn}[$r$-tube]
        Let $(M,d_M)$ be a metric space and $E \subset M$.
        For $r > 0$, we define the open $r$-tube of $E$ in $M$ as
        \begin{equation}
            (E)^M_r \coloneqq \{x \in M \colon \operatorname{dist}_M (x,E) <
            r\},
        \end{equation}
        where $\operatorname{dist}_M(x,E)\coloneqq \inf_{y\in E} d_M(x,y)$.
    \end{defn}

    Moreover, we state the Niederreiter-Wills theorem for general dimension
    $s\in\N$, which we want to invoke for $s=2$.
    Note that the set $\mathcal{M}_b$ in \eqnref{tube_set} essentially consists
    of sets with controlled Lebesgue measure of their inner and outer
    boundary layer.
    This is what we mean when we speak of controlling the boundary complexity
    of the occlusion and mesh-edge jump sets.
    \begin{thm}[Niederreiter-Wills 1975, cf.\
    \cite{NiederreiterWills75,Niederreiter92}]
        Let $B \subset [0,1]^s$ and $\varepsilon > 0$, and we define
        \begin{align}
            \begin{aligned}
            B_\varepsilon &\coloneqq \{x \in [0,1]^s \colon
            \operatorname{dist}_{[0,1]^s}(x,B) <
            \varepsilon\},\ \text{and}\\
             B_{-\varepsilon} &\coloneqq \{x \in [0,1]^s \colon
             \operatorname{dist}_{[0,1]^s}(x,[0,1]^s\setminus B) \geq
             \varepsilon \},
            \end{aligned}
        \end{align}
        where $\operatorname{dist}_{[0,1]^s}$ uses the Euclidean distance in
        $\R^s$.
        Let $b \colon \R_{> 0} \to \R_{> 0}$ be a nondecreasing function
        that satisfies $\lim_{\varepsilon \downarrow 0} b(\varepsilon) = 0$.
        We define for all $\varepsilon > 0$ the set
        \begin{equation}
            \mathcal{M}_b \coloneqq \{B \subset [0,1]^s\ \text{Lebesgue
            measurable} \colon \lambda_s (B_\varepsilon \setminus B) \leq
            b(\varepsilon),\ \lambda_s(B \setminus B_{-\varepsilon}) \leq
            b(\varepsilon)\}.
            \eqnlab{tube_set}
        \end{equation}
        If for all $\varepsilon>0$ the function $b$ satisfies $b(\varepsilon)
        \geq \varepsilon$, it holds for any point set $P_L \coloneqq
        \{u_1,\ldots,u_L\} \subset [0,1]^s$,
        \begin{equation}
            D_L(\mathcal{M}_b; P_L) \coloneqq \sup_{B \in \mathcal{M}_b}
            \left| L^{-1} N_{P_L}(B) - \lambda_s(B)\right|
            \leq 4 b(2 \sqrt{s} D_L(P_L)^{\frac{1}{s}}),
            \eqnlab{discrepancy_est}
        \end{equation}
        where $D_L(P_L) \coloneqq \sup_{\substack{0\leq a_i < b_i \leq
        1\\i\in\{1,\ldots,s\}}} \left| L^{-1} N_{P_L}(\prod_{i=1}^s[a_i,b_i)) -
        \prod_{i=1}^s (b_i - a_i) \right|$
        is the extreme discrepancy.
        \thmlab{tube}
    \end{thm}

    \subsubsection{Occlusion set tube in the ray space}
    Controlling the boundary of the occlusion set means to control the
    Lebesgue measure of its $r$-tube.
    Thus, our first lemma shows the tube estimate \eqnref{ray_occ_tube}, while
    our second lemma connects it by \eqnref{occ_incl} to the actual occlusion
    set $O_h(z) = \{y\in S_h\, \colon z \in
    \mathcal{F}_{\hat{X},Y}(\varphi(y,z),y) \}$ in \eqnref{qmc_pullback}.
    \begin{lem}[Occlusion tube bound in ray space]
        Let  $\mathcal{D}_z(\{(S_h,\mathcal{T}_h)\}_{h\in(0,h_0]}, X,
        \{X_h\}_{h\in(0,h_0]})$ be a QMC-admissible scene approximation
        at a fixed target point $z$ in the sense of \defnref{qmc_adm}, with
        blocker patches $\{\Sigma^{(j)}\}_{j=1}^K$, and corresponding
        approximated blocker patches $\{\Sigma^{(j)}_h\}_{j=1}^K$.
        In particular, $K$ is finite and independent of $h$, and
        $z\notin\Sigma^{(j)}$ for each $j\in \{1,\ldots,K\}$.
        Moreover, the target point $z$ is uniformly separated from the
        approximate source patch $X_h$, i.e.\
        \begin{equation}
            \inf_{h\in(0,h_0]} \inf_{y\in X_h} \Norm{y-z} \geq \delta_z > 0.
            \eqnlab{src_tr_sep_lem}
        \end{equation}
        We denote the radial projection as
        \begin{equation}
            \pi_z(x) \coloneqq \frac{x-z}{\Norm{x-z}}\in\Sph^2\quad \text{for}\
            x\in \R^3 \setminus \{z\}.
        \end{equation}
        By the mesh assumption (M4), we obtain for each blocker patch
        $\Sigma^{(j)}$ the discrete contour-boundary set
        $G_h^{\Sigma^{(j)}}(z)$.
        We define the occlusion skeleton as the set of the radially projected
        discrete contour-boundary sets and the radially projected source-blocker
        contacts, i.e.\
        \begin{equation}
            \mathcal{K}_h(z) \coloneqq \bigcup_{j=1}^K
            \pi_z(G_h^{\Sigma^{(j)}}(z)) \cup
            \pi_z \left( X_h \cap \bigcup_{j=1}^K \Sigma_h^{(j)} \right).
        \end{equation}
        Then there exist $\bar{h}\in(0,h_0]$, $r_0 > 0$, and $\kappa(z) > 0$
        such that
        \begin{equation}
            \forall h\in(0,\bar{h}],\ r\in(0,r_0]\, \colon
            \mathcal{H}^2_{\Sph^2}((\mathcal{K}_h(z))_r^{\Sph^2}) \leq
            \kappa(z) r.
            \eqnlab{ray_occ_tube}
        \end{equation}
        \lemlab{tube_bound}
    \end{lem}
    \begin{proof}
        Let $\Sigma$ and $\Sigma_h$ denote a fixed but arbitrary
        $\Sigma^{(j)}$ and $\Sigma_h^{(j)}$, respectively.
        In this proof, we denote the uniform correspondence $p_h^\Sigma$ given
        by (M1) as $p_h$.\\[1em]
        \textbf{1. Well-defined radial projection}

        Since the considered scene is a QMC-admissible approximation with
        respect to $z$, we have $z\notin \Sigma$ and that $\Sigma$ is compact.
        Thus, we obtain
        \begin{equation}
            \delta \coloneqq \inf_{x \in \Sigma} \Norm{x - z} =
            \min_{x \in \Sigma} \Norm{x - z} \in \R_{> 0}.
            \eqnlab{smooth_sep}
        \end{equation}
        Together with the mesh assumption (M2), we bound for $x\in \Sigma_h$
        and $T\in\mathcal{T}_h(\Sigma)$ such that $x\in T$,
        \begin{equation}
            \Norm{x-z} \geq \Norm{z - p_h(x)} - \Norm{x - p_h(x)}
            \geq \delta - C_\mathrm{pos}h_T \geq \delta - C_\mathrm{pos}h
            \geq \frac{\delta}{2}
            \eqnlab{radial_sep}
        \end{equation}
        for sufficiently small $h$.
        Hence, the radial projection is, for sufficiently small $h$, uniformly
        in $h$ well-defined and regular.

        Next we show that the radial projection of any rectifiable curve
        $\mathcal{C}$ on $\Sigma_h$ increases its length by at most the factor
        $2/\delta$.
        Let us consider the parametrization $\gamma$ of such a curve $\mathcal{C}
        \subset \Sigma_h$ with $\gamma \colon [0,l] \to \mathcal{C}$,
        $|\gamma'(t)| = 1$ for each $t\in [0,l]$, and $l \coloneqq
        \mathcal{H}^1(\mathcal{C})$.
        Then the parametrization of the projected curve is
        $\tilde{\gamma}(t)\coloneqq \pi_{z}(\gamma(t))$, and by the chain rule
        it holds $\tilde{\gamma}'(t) = D\pi_{z}(\gamma(t)) \gamma'(t)$, where
        $D\pi_{z}(x) = \Norm{x-z}^{-1} (\Op{Id} - \pi_{z}(x) \pi_{z}(x)^\top)$.
        Therefore, we obtain due to $\Norm{D\pi_{z}(x)} \leq \Norm{x-z}^{-1}$,
        \begin{equation}
            \mathcal{H}^1_{\Sph^2}(\pi_{z}(\mathcal{C})) \leq
            \int_{0}^{l} |\tilde{\gamma}'(t)| \Diff{t} \leq
            \int_{0}^{l} \Norm{D\pi_{z}(\gamma(t))} |\gamma'(t)| \Diff{t}
            \overset{\eqnref{radial_sep}}{\leq}
            \frac{2}{\delta} \mathcal{H}^1(\mathcal{C}).
            \eqnlab{radial_curve_bound}
        \end{equation}\\[1em]
        \textbf{2. Discrete contour edges are close to the smooth contour}

        Let $T^{(1)}$, $T^{(2)} \in \mathcal{T}_h$($\Sigma$) be triangles that
        share an edge $e = T^{(1)} \cap T^{(2)}$.
        Let $q_{T^{(1)}}(z)$ and $q_{T^{(2)}}(z)$ be the facing values between
        the triangles $T^{(1)}$, $T^{(2)}$ and the blocker $\Sigma$,
        respectively, as defined in (M4).
        The edge $e$ is a contour edge if the blocker facing changes, i.e.\
        $q_{T^{(1)}}(z)q_{T^{(2)}}(z) \leq 0$, which we assume in the remainder
        of the proof.
        In this case, $0$ lies between $q_{T^{(1)}}(z)$ and $q_{T^{(2)}}(z)$,
        and therefore it holds for $T\in\{T^{(1)}, T^{(2)}\}$,
        \begin{equation}
            |q_T(z)| \leq |q_{T^{(1)}}(z) - q_{T^{(2)}}(z)|.
            \eqnlab{zero_est}
        \end{equation}
        The next goal is to show that the lifted facing value $|\psi(p_h(x))|$,
        for each edge point $x\in e$,
        becomes small under mesh refinement, where $\psi(x) = \langle
        \Vector{n}(x),x-z
        \rangle$ as defined in (G1).
        To this end, we consider again $T^{(1)}$ and $T^{(2)}$, where these
        triangles are labeled without loss of generality such that $h_{T^{(1)}}
        \geq h_{T^{(2)}}$, and we set $T = T^{(1)}$.
        Then it holds
        \begin{equation}
            |\psi(p_h(x))|
            \leq
            | \psi(p_h(x)) - q_T(z) | + |q_T(z)|
            \overset{\eqnref{zero_est}}{\leq}
            | \psi(p_h(x)) - q_T(z) | + |q_{T^{(1)}}(z) - q_{T^{(2)}}(z)|.
            \eqnlab{facing_lift_bound}
        \end{equation}
        Thus, we estimate for $\Vector{n}_T$ being the normal of the triangle
        $T$ and using the first-order positional and normal approximation (M2)
        since $x\in T^{(1)} \cap T^{(2)}$,
        \begin{align}
            \begin{aligned}
            |q_{T^{(1)}}(z) - q_{T^{(2)}}(z)| &=
            | \langle \Vector{n}_{T^{(1)}} - \Vector{n}_{T^{(2)}},
            x - z \rangle| \leq
            \Norm{\Vector{n}_{T^{(1)}} - \Vector{n}_{T^{(2)}}} \Norm{x-z}\\
            &\leq (\underbrace{\Norm{\Vector{n}_{T^{(1)}} -
            \Vector{n}(p_h(x))}}_{\overset{\mathrm{(M2)}}{\leq} C_\mathrm{nor}
            h_{T^{(1)}}} +
            \underbrace{\Norm{\Vector{n}_{T^{(2)}} -
            \Vector{n}(p_h(x))}}_{\overset{\mathrm{(M2)}}{\leq}C_\mathrm{nor}
            h_{T^{(1)}}})
            (\underbrace{\Norm{x -
            p_h(x)}}_{\overset{\mathrm{(M2)}}{\leq}C_{\mathrm{pos}}h_{T^{(1)}}}
            + \underbrace{\Norm{p_h(x) -
            z})}_{\overset{\phantom{\mathrm{(M2)}}}{\leq}
            \max_{x\in\Sigma}\Norm{x-z}},
            \eqnlab{facing_jump}
            \end{aligned}
        \end{align}
        where the bound on $\Norm{p_h(x) - z}$ holds due to $\Sigma$ being
        compact.
        For sufficiently small $h$ and by $h \geq h_{T^{(1)}}$,
        the bound of \eqnref{facing_jump} is $2C_{\mathrm{nor}}h_{T^{(1)}}
        C_\mathrm{max}$, with $C_\mathrm{max}$ independent of $h$.

        We proceed with the first bounding term in \eqnref{facing_lift_bound},
        and obtain for a suitably chosen constant $\bar{C}_1 > 0$,
        \begin{align}
            \begin{aligned}
            | \psi(p_h(x)) - q_T(z) | &\overset{\hphantom{\mathrm{(Z)}}}{=}
            | \langle \Vector{n}(p_h(x)), p_h(x) - z \rangle - \langle
            \Vector{n}_T, x - z \rangle |\\
            &\overset{\mathrm{(Z)}}{=}
            | \langle \Vector{n}(p_h(x)) - \Vector{n}_T, p_h(x) - z \rangle +
            \langle \Vector{n}_T, p_h(x) - x \rangle|\\
            &\overset{\hphantom{\mathrm{(Z)}}}{\leq}
            \underbrace{\Norm{\Vector{n}(p_h(x)) -
            \Vector{n}_T}}_{\overset{\mathrm{(M2)}}{\leq} C_\mathrm{nor}h_T}
            \underbrace{\Norm{p_h(x) -
            z}}_{\overset{\phantom{\mathrm{(M2)}}}{\leq}
            \max_{x\in\Sigma}\Norm{x-z}} + \underbrace{\Norm{p_h(x) -
            x}}_{\overset{\mathrm{(M2)}}{\leq} C_\mathrm{pos} h_T}
            \leq \bar{C} h_T,
            \eqnlab{lifted_facing_jump}
            \end{aligned}
        \end{align}
        where the equality $\mathrm{(Z)}$ follows by adding and subtracting
        $\langle \Vector{n}_T, p_h(x) - z \rangle$.

        By plugging \eqnref{facing_jump} and \eqnref{lifted_facing_jump} into
        \eqnref{facing_lift_bound}, we see that the function for blocker facing
        $\psi$ evaluated in a lifted contour edge decreases at least linearly
        under mesh refinement, i.e.\ $|\psi(p_h(x))| \leq \bar{C}_2 h_T$ for a
        suitably chosen constant $\bar{C}_2 > 0$.
        Here and below, $T$ denotes the adjacent triangle of larger diameter.

        Now we are in the position to show the desired proximity of the discrete
        and smooth contour.
        Since $\mathcal{C}_\Sigma = \psi^{-1} (\{0\})$ is closed, $|\psi|$ is
        continuous and $\Sigma$ is compact,
        we know that $F_\rho \coloneqq \{y \in \Sigma \colon
        \operatorname{dist}_\Sigma(y,\mathcal{C}_\Sigma) \geq \rho\} \subset
        \Sigma$ is
        compact.
        Hence, $|\psi|$ attains its minimum on $F_\rho$.
        Thus, we have due to $\mathcal{C}_\Sigma \cap F_\rho = \emptyset$,
        \begin{equation}
            \min_{y \in F_\rho} |\psi(y)| \eqqcolon \eta_\rho > 0.
        \end{equation}
        That is why for $y\in\Sigma$,
        \begin{equation}
            \exists \eta_\rho > 0 \colon
            \operatorname{dist}_\Sigma(y,\mathcal{C}_\Sigma) \geq \rho
            \Longrightarrow |\psi(y)| \geq \eta_\rho \quad
            \Longleftrightarrow \quad
            \exists \eta_\rho > 0 \colon
            |\psi(y)| < \eta_\rho
            \Longrightarrow \operatorname{dist}_\Sigma(y,\mathcal{C}_\Sigma) <
            \rho.
        \end{equation}
        Consequently, we invoke (G1) for $y=p_h(x)$ with $x\in e$ and obtain
        a constant $c>0$ such that $c
        \operatorname{dist}_\Sigma(p_h(x),\mathcal{C}_\Sigma) \leq
        |\psi(p_h(x))|$.
        Together with  $|\psi(p_h(x))| \leq \bar{C}_2 h_T$, we obtain the
        desired proximity estimate for a suitably chosen constant $\bar{C}_3 >
        0$,
        \begin{equation}
            \operatorname{dist}_\Sigma (p_h(x), \mathcal{C}_\Sigma) \leq
            \bar{C}_3 h_T\quad \text{with}\ x\in e.
            \eqnlab{close_contour}
        \end{equation}

        From this we can prove the localization inclusion, i.e.\ for
        $e\subset G_h^\Sigma(z)$ it holds $\pi_{z}(e)
        \subset (\pi_{z}(\mathcal{C}_\Sigma \cup \partial \Sigma))_{C
        h_T}^{\Sph^2}$, where $G_h^\Sigma$ is the discrete contour-boundary set
        as defined in (M4).
        To this end, we observe that by (M1), we have for $e \subset \partial
        \Sigma_h$ that $p_h(e) \subset \partial \Sigma$.
        Hence, by this and \eqnref{close_contour}, we have for $x\in e \subset
        G_h^\Sigma(z)$,
        \begin{equation}
            \operatorname{dist}_\Sigma (p_h(x), \mathcal{C}_\Sigma \cup
            \partial \Sigma) \leq \bar{C}_3 h_T\quad \text{with a}\ T\
            \text{adjacent to}\ e.
        \end{equation}
        Thus, we obtain that for each $x\in e \subset
        G_h^\Sigma(z)$, there exists a $y(x) \in
        \mathcal{C}_\Sigma \cup \partial \Sigma$ such that
        \begin{equation}
            \Norm{p_h(x) - y(x)} \leq \bar{C}_3 h_T.
            \eqnlab{contour_boundary_dist}
        \end{equation}
        That is why we can show that the discrete and smooth contour-boundary
        sets are close, i.e.\
        \begin{equation}
            \Norm{x-y(x)} \leq \underbrace{\Norm{x -
            p_h(x)}}_{\overset{\mathrm{(M2)}}{\leq}C_\mathrm{pos}h_T}
            + \underbrace{\Norm{p_h(x) -
            y(x)}}_{\overset{\eqnref{contour_boundary_dist}}{\leq}\bar{C}_3 h_T}
            \leq \bar{C}_4 h_T
            \eqnlab{point_contour_boundary_dist}
        \end{equation}
        for a suitably chosen constant $\bar{C}_4 > 0$.

        By \eqnref{smooth_sep}, \eqnref{radial_sep} and the bound on
        $\Norm{D\pi_{z}(x)}$, cf.\ \eqnref{radial_curve_bound}, we can use
        the Lipschitz continuity of $\pi_{z}$ as a map into $\R^3$ on $x$ and
        $y(x)$, i.e.\ for a constant $C > 0$,
        \begin{equation}
            \Norm{\pi_{z}(x) - \pi_{z}(y(x))} \leq C \Norm{x - y(x)}
            \overset{\eqnref{point_contour_boundary_dist}}{\leq} C \bar{C}_4
            h_T.
            \eqnlab{pi_lipschitz_r3}
        \end{equation}
        It only remains to connect this estimate to $d_{\Sph^2}(u,v) = \arccos
        \langle u,v \rangle\in
        [0,\pi]$,
        \begin{align}
            \begin{aligned}
            \Norm{\pi_{z}(x) - \pi_{z}(y(x))} &= \sqrt{\Norm{\pi_{z}(x)}^2 - 2
            \langle \pi_{z}(x), \pi_{z}(y(x)) \rangle + \Norm{\pi_{z}(y(x))}^2}
            = \sqrt{2 - 2 \langle \pi_{z}(x), \pi_{z}(y(x)) \rangle}\\
            &= \sqrt{2 - 2\cos d_{\Sph^2}(\pi_{z}(x),\pi_{z}(y(x)))} =
            2 \sqrt{\frac{1 - \cos d_{\Sph^2}(\pi_{z}(x),\pi_{z}(y(x)))}{2}}\\
            &= 2 \sin \frac{d_{\Sph^2}(\pi_{z}(x),\pi_{z}(y(x)))}{2}
            \overset{\mathrm{(C)}}{\geq} \frac{2}{\pi}
            d_{\Sph^2}(\pi_{z}(x),\pi_{z}(y(x))),
            \eqnlab{s2_r3_est}
            \end{aligned}
        \end{align}
        where $\mathrm{(C)}$ holds since the sine function is concave on
        $[0,\pi / 2]$.
        Hence, for $e\subset
        G_h^\Sigma(z)$, and the triangle
        $T\in\mathcal{T}_h(\Sigma)$ adjacent to $e$, we have
        \begin{equation}
            \pi_{z}(e)
            \subset (\pi_{z}(\mathcal{C}_\Sigma \cup \partial
            \Sigma))_{\bar{C}_5 h_T}^{\Sph^2},
            \eqnlab{contour_localization}
        \end{equation}
        where $\bar{C}_5 > 0$ is a suitably chosen constant independent of
        $h_T$, $e$ and $h$ if it is chosen sufficiently small.\\[1em]
        \textbf{3. Tube estimate for the projected discrete contour-boundary
        set $\pi_{z}(G_h^\Sigma(z))$}

        This part of the proof aims to bound
        $\mathcal{H}^2_{\Sph^2}(G_h^\Sigma(z))$.
        To this end, we split the edges in $G_h^\Sigma(z)$ into fine and coarse
        edges, since the relation of $h_T$ and the tube diameter influences
        how the derivation of the desired bound works.

        For an edge $e$, we choose the adjacent triangle $T$ of maximal
        diameter, and fix one in case of a tie.
        Let $r_0 > 0$ be fixed and $r\in(0,r_0]$.
        We define the fine and coarse edges in $G_h^\Sigma(z)$ as
        \begin{equation}
            \mathcal{E}^\mathrm{f}(r) \coloneqq \{e \subset G_h^\Sigma(z)
            \colon
            h_T < r\}\qquad \text{and} \qquad
            \mathcal{E}^\mathrm{c}(r) \coloneqq \{e \subset G_h^\Sigma(z)
            \colon
            h_T \geq r\},
        \end{equation}
        where $T$ is a triangle adjacent to the edge $e$.
        For $e \in \mathcal{E}^\mathrm{f}(r)$, we use $h_T < r$ and
        \eqnref{contour_localization} to obtain $\pi_{z}(e) \subset
        (\pi_{z}(\mathcal{C}_\Sigma \cup \partial \Sigma))_{\bar{C}_5 r}$.
        Thus,
        \begin{equation}
            \bigcup_{e\in\mathcal{E}^\mathrm{f}(r)} \pi_{z}(e) \subset
            (\pi_{z}(\mathcal{C}_\Sigma \cup \partial \Sigma))_{\bar{C}_5
            r}^{\Sph^2}.
        \end{equation}
        That is why there exists a constant $\bar{C}_5' > 0$ such that the tube
        around this union satisfies
        \begin{equation}
            \left( \bigcup_{e\in\mathcal{E}^\mathrm{f}(r)} \pi_{z}(e)
            \right)_r^{\Sph^2} \subset
            (\pi_{z}(\mathcal{C}_\Sigma \cup \partial \Sigma))_{\bar{C}_5'
            r}^{\Sph^2}.
        \end{equation}
        Thus, we exploit that the regular contour geometry (G1) and $\Sigma$'s
        $C^1$ boundary imply that
        $\pi_{z}(\mathcal{C}_\Sigma \cup \partial \Sigma)$ is a finite union of
        rectifiable curves.
        Hence, we estimate the Hausdorff measure of this tube for one such
        curve with length $l$ by placing spherical balls with centers at $0$,
        $\bar{C}_5 r$,
        $\ldots$, $\lceil l/(\bar{C}_5r) \rceil\bar{C}_5r$ along an arc-length
        parametrization, where each
        ball has a radius of $2\bar{C}_5r$.
        This construction gives us for constants $\bar{C}_6,\ \bar{C}_7 > 0$,
        \begin{equation}
            \mathcal{H}_{\Sph^2}^2 \left( \left(
            \bigcup_{e\in\mathcal{E}^\mathrm{f}(r)} \pi_{z}(e)
            \right)_r^{\Sph^2} \right) \leq
            \mathcal{H}_{\Sph^2}^2 \left((\pi_{z}(\mathcal{C}_\Sigma \cup
            \partial \Sigma))_{\bar{C}_5' r}^{\Sph^2}\right) \leq
            \left(2 + \frac{l}{\bar{C}_5 r}\right)\bar{C}_6 r^2
            \overset{(r_0 \leq 1)}{\leq} \bar{C}_7 r.
            \eqnlab{fine_edges}
        \end{equation}

        Next we consider $e \in \mathcal{E}^\mathrm{c}(r)$.
        We begin by showing that $|e|$, i.e.\ the length of the edge $e$,
        is linearly bounded from below by $r$.
        To this end, we combine a bound on the triangle $T$'s surface area with
        the global shape regularity (M3),
        \begin{equation}
            c_\mathrm{sh}h_T^2\overset{\mathrm{(M3)}}{\leq} |T| \leq
            \frac{1}{2} |e| h_T \qquad \Longleftrightarrow \qquad
            |e| \geq 2 c_\mathrm{sh} h_T \qquad
            \overset{e\in\mathcal{E}^\mathrm{c}(r)}{\Longrightarrow} \qquad
            |e| \geq 2 c_\mathrm{sh} r.
        \end{equation}
        From this we can bound the number of coarse edges for $C_\mathrm{len} <
        \infty$,
        \begin{equation}
            \#(\mathcal{E}^\mathrm{c}(r))2c_\mathrm{sh}r\leq
            \sum_{e\in\mathcal{E}^\mathrm{c}(r)}|e| \leq
            \mathcal{H}^1(G_h^\Sigma(z))
            \overset{\mathrm{(M4)}}{\leq} C_\mathrm{len} \qquad
            \Longleftrightarrow \qquad
            \#(\mathcal{E}^\mathrm{c}(r)) \leq \frac{C_\mathrm{len}}{2
            c_\mathrm{sh}r}
            \eqnlab{coarse_edges_count}
        \end{equation}
        Now we are in the position to estimate the desired tube,
        \begin{align}
            \begin{aligned}
            \mathcal{H}_{\Sph^2}^2\left(
            \left(\bigcup_{e\in\mathcal{E}^\mathrm{c}(r)} \pi_{z}(e)
            \right)^{\Sph^2}_{r}\right) &\leq
             \mathcal{H}_{\Sph^2}^2\left(
            \bigcup_{e\in\mathcal{E}^\mathrm{c}(r)}
            \left(\pi_{z}(e)\right)^{\Sph^2}_{r}
            \right) \leq
            \sum_{e\in\mathcal{E}^\mathrm{c}(r)} \mathcal{H}_{\Sph^2}^2\left(
            \left(\pi_{z}(e)\right)^{\Sph^2}_{r} \right)\\
            \overset{\mathrm{(R)}}&{\leq} \sum_{e\in\mathcal{E}^\mathrm{c}(r)}
            \bar{C}_8\left( r \mathcal{H}_{\Sph^2}^1\left(\pi_{z} (e)
            \right) + r^2 \right)\\
            &= \bar{C}_8 r
            \sum_{e\in\mathcal{E}^\mathrm{c}(r)}
            \mathcal{H}_{\Sph^2}^1\left(\pi_{z}(e)
            \right)
            + \underbrace{\bar{C}_8
            \#(\mathcal{E}^\mathrm{c}(r))r^2}_{\overset{
            \eqnref{coarse_edges_count}}{\leq} (C_\mathrm{len} /
            (2c_\mathrm{sh})) r}
             \\
            \overset{\eqnref{radial_curve_bound},\,\mathrm{(M4)}}&{\leq}
            \bar{C}_9 r,
            \eqnlab{coarse_edges}
            \end{aligned}
        \end{align}
        where $\mathrm{(R)}$ holds since $\pi_{z}(e)$ is a rectifiable curve in
        $\Sph^2$ and we can apply the same argument as for \eqnref{fine_edges}.
        Therefore by \eqnref{fine_edges} and \eqnref{coarse_edges}, we have
        shown that for $h\in (0,\bar{h}]$ and $r\in(0,1]$ it holds
        \begin{equation}
            \mathcal{H}_{\Sph^2}^2\left( \left(\pi_{z}(G_h^\Sigma(z))
            \right)_{r}^{\Sph^2}\right)
            \leq
            \bar{C}_{10} r
        \end{equation}
        with $\bar{C}_{10}>0$ independent of $h$ and $r$.
        Using
        \begin{equation}
            \left(\bigcup_{j=1}^K \pi_{z}\left(G_h^{\Sigma^{(j)}}(z)\right)
            \right)_r^{\Sph^2} \subset
            \bigcup_{j=1}^K
            \left(\pi_{z}\left(G_h^{\Sigma^{(j)}}(z)\right)
            \right)_r^{\Sph^2},
        \end{equation}
        and the subadditivity of $\mathcal{H}_{\Sph^2}^2$, we obtain the tube
        bound for the finite union of blockers.\\[1em]
        \textbf{4. Tube estimate for the source-blocker contacts}

        To prove \eqnref{ray_occ_tube}, it only remains to show the tube bound
        for the source-blocker contacts set
        \begin{equation}
            X_h \cap \bigcup_{j=1}^K \Sigma^{(j)}_h.
        \end{equation}
        Each point in this set belongs to at least one of the following
        categories,
        \begin{enumerate}
            \item an interior-interior source-blocker contact, i.e.\ in the set
            of \eqnref{interior_contacts},
            \item a point of the discrete source boundary $\partial X_h$,
            \item a point in a discrete blocker boundary
            $\partial\Sigma^{(j)}_h$ for some $j \in \{1,\ldots,K\}$.
        \end{enumerate}
        Points belonging to the third category are already covered by the
        previous part of the proof since $\partial \Sigma_h^{(j)} \subset
        G_h^{(\Sigma^{(j)})}(z)$.
        Thus, it suffices to show the tube bound for $\pi_{z}(\partial X_h)$
        and $\pi_{z}(X^\circ_h \cap \bigcup_{j=1}^K (\Sigma_h^{(j)})^\circ)$.

        We begin by estimating the tube of $\pi_{z}(\partial X_h)$.
        Since the target point $z$ and $X_h$ are uniformly separated by
        \eqnref{src_tr_sep_lem}, we have analogous to
        \eqnref{radial_curve_bound}
        that $\pi_{z}|_{X_h}$ is Lipschitz continuous uniformly in $h$.
        Moreover, by (M1) we have the uniform correspondence of the boundary,
        i.e.\ $p_h^{X}(\partial X_h) = \partial X$.
        Since by (M1) $(p_h^X)^{-1}$ is Lipschitz continuous uniformly in $h$,
        we have analogously to \eqnref{radial_curve_bound},
        \begin{equation}
            \mathcal{H}^1(\partial X_h) = \mathcal{H}^1((p_h^X)^{-1}(\partial
            X)) \leq \operatorname{Lip} ((p_h^X)^{-1}) \mathcal{H}^1(\partial X)
            \eqnlab{boundary_corr}
        \end{equation}
        Additionally, the mentioned uniform boundary correspondence
        $p_h^{X}(\partial X_h) = \partial X$ implies that $\partial X_h$ is a
        finite union of rectifiable curves, and therefore we can apply the
        spherical balls estimate as in \eqnref{fine_edges}, with constants
        $\bar{C}_{11}$, $\bar{C}_{12}$, $\bar{C}_{13} > 0$,
        \begin{align}
            \begin{aligned}
            \mathcal{H}^2_{\Sph^2}\left( \left( \pi_{z}(\partial X_h)
            \right)_r^{\Sph^2} \right) &\leq
            \bar{C}_{11} (\bar{C}_{12} r^2 + \mathcal{H}^1(\pi_{z}(\partial
            X_h))r) \overset{\eqnref{radial_curve_bound}}{\leq}
            \bar{C}_{11} (\bar{C}_{12} r^2 +
            \frac{2}{\delta_z}\mathcal{H}^1(\partial
            X_h)r)\\
            \overset{\eqnref{boundary_corr}}&{\leq}
            \bar{C}_{11} (\bar{C}_{12} r^2 +
            \frac{2\operatorname{Lip}((p_h^{X})^{-1})}{\delta_z}
            \mathcal{H}^1(\partial X)r)
            \overset{(r \leq 1)}{\leq} \bar{C}_{13} r.
            \eqnlab{source_boundary}
            \end{aligned}
        \end{align}

        It only remains to show the tube bound for $\pi_{z}(X^\circ_h \cap
        \bigcup_{j=1}^K (\Sigma_h^{(j)})^\circ)$.
        By \eqnref{interior_contacts}, we have that the number of
        interior-interior source-blocker contacts is uniformly bounded and thus
        the same holds for the projection of these contact points.
        The tube around each such point is proportional to $r^2$, and therefore
        \begin{equation}
            \mathcal{H}^2_{\Sph^2}\left(\pi_{z}\left( X^\circ_h \cap
            \bigcup_{j=1}^K \left(\Sigma_h^{(j)}\right)^\circ
            \right)_r^{\Sph^2}\right)
            \overset{\eqnref{interior_contacts}}{\leq} \pi N_\mathrm{cont} r^2
            \overset{(r\leq 1)}{\leq} \pi N_\mathrm{cont} r.
            \eqnlab{contacts_bound}
        \end{equation}
        This estimate concludes together with \eqnref{fine_edges},
        \eqnref{coarse_edges} and \eqnref{source_boundary} the proof of
        \eqnref{ray_occ_tube}.
    \end{proof}

    Next we connect the tube estimate of \lemref{tube_bound} to the actual
    occlusion set in the integrand of \eqnref{qmc_pullback}.
    \begin{lem}[Occlusion-boundary inclusion]
        Under the same assumptions and notation as in \lemref{tube_bound} it
        holds
        \begin{equation}
            \partial_{X_h} (O_h(z) \cap X_h) \subset
            \pi_{z}^{-1}(\mathcal{K}_h(z)).
            \eqnlab{occ_incl}
        \end{equation}
        \lemlab{occ_inclusion}
    \end{lem}
    \begin{proof}
        The inclusion \eqnref{occ_incl} is equivalent to
        \begin{equation}
            y \in \partial_{X_h} (O_h(z) \cap X_h) \quad \Longrightarrow \quad
            \pi_{z}(y) \in \mathcal{K}_h(z),
        \end{equation}
        with $y \in X_h$.
        Thus, we assume for $y \in X_h$ that $\pi_{z}(y) \notin
        \mathcal{K}_h(z)$ and want to show that $y \notin \partial_{X_h}
        (O_h(z) \cap X_h)$, i.e.\ the occlusion status in a neighborhood of $y$
        in $X_h$ stays constant.
        We observe $y \notin \cup_{j=1}^K \Sigma_h^{(j)}$ since
        otherwise it would follow $\pi_{z}(y) \in \pi_{z}(X_h \cap \cup_{j=1}^K
        \Sigma_h^{(j)}) \subset \mathcal{K}_h(z)$.

        Let us assume that $y$ is unoccluded, i.e.\ $V^\ast (z,y) = 1$ and thus
        $r_{(0,1)}(z,y) \cap \cup_{j=1}^K \Sigma_h^{(j)} = \emptyset$.
        By our observation that $y \notin \cup_{j=1}^K \Sigma_h^{(j)}$ and by
        the target-blocker separation argument \eqnref{radial_sep}, it
        follows $r_{[0,1]}(z,y) \cap \cup_{j=1}^K \Sigma_h^{(j)} = \emptyset$.
        For these two disjoint and compact sets, we have a positive distance
        \begin{equation}
            d \coloneqq \inf_{a\in r_{[0,1]}(z,y)}
            \operatorname{dist}_{\R^3}\left(a,\bigcup_{j=1}^K
            \Sigma_h^{(j)}\right) > 0.
            \eqnlab{ray_sep}
        \end{equation}
        Now for a point $\tilde{y} \in X_h$ with $\Norm{y - \tilde{y}} < d / 2$,
        we obtain for the distance of the points with the same ray parameter $t
        \in [0,1]$,
        \begin{equation}
            \lVert\underbrace{(1-t) z + t y}_{\coloneqq x} \underbrace{- (1-t)
            z - t
            \tilde{y}}_{\eqqcolon -\tilde{x}} \rVert = t
            \Norm{y -
            \tilde{y}} \leq \Norm{y - \tilde{y}} < \frac{d}{2}.
            \eqnlab{pertrub_ray}
        \end{equation}
        Then we get due to
        \begin{equation}
            \operatorname{dist}_{\R^3}\left(\tilde{x}, \bigcup_{j=1}^K
            \Sigma_h^{(j)}\right) \geq
            \operatorname{dist}_{\R^3}\left(x, \bigcup_{j=1}^K
            \Sigma_h^{(j)}\right) - \Norm{x - \tilde{x}}
            \overset{\eqnref{ray_sep}}{\geq}
            d - \Norm{x - \tilde{x}}
            \overset{\eqnref{pertrub_ray}}{>}
            \frac{d}{2}
        \end{equation}
        that $r_{[0,1]}(z,\tilde{y}) \cap \cup_{j=1}^K \Sigma_h^{(j)} =
        \emptyset$.
        This holds since the ray parameter $t\in[0,1]$ was chosen arbitrarily.
        Consequently, occlusion stays unchanged in a neighborhood of $y$.

        Let us assume $y$ is occluded, i.e.\ $V^\ast (z,y) = 0$ and thus
        $r_{(0,1)}(z,y) \cap \cup_{j=1}^K \Sigma_h^{(j)} \neq \emptyset$.
        We begin with a useful observation.
        Let $x \in \Sigma_h^{(j)}$ for some $j\in\{1,\ldots,K\}$ satisfy
        $\pi_{z}(x) = \pi_{z}(y)$.
        Since $\pi_{z}(x) \notin \pi_{z}(G_h^{\Sigma^{(j)}}(z))$, $x$
        lies neither on a blocker boundary edge nor on a contour edge.
        Hence, $x$ has an open neighborhood $U \subset
        \Sigma_h^{(j)}$ around $x$.
        Each incident triangle is nondegenerate under the $\pi_{z}$
        projection, i.e.\ $q_T(z)\neq 0$, and since
        no incident edge is a contour edge and the triangulation is
        consistently oriented, $\pi_{z}$ projects adjacent triangles to opposite
        sides of their shared projected edge.
        Thus, their projected interiors do not overlap locally across shared
        edges and we obtain for each sufficiently small open neighborhood $U$
        an open neighborhood $V$ of $\pi_{z}(x)$ in
        $\Sph^2$ such that $V \subset \pi_{z}(U)$.

        Now we can proceed by choosing a point $x \in r_{(0,1)}(z,y) \cap
        \Sigma_h^{(j)}$.
        We consider $U_x$ such that $U_x \subset B_\varepsilon(x) \cap
        \Sigma_h^{(j)}$, where
        \begin{equation}
            \varepsilon \coloneqq \underbrace{\frac{\Norm{x-z} + \Norm{y -
            z}}{2}}_{\eqqcolon m} -
            \Norm{x - z} = \frac{\Norm{y - z} - \Norm{x-z}}{2} > 0
            \eqnlab{eps_def}
        \end{equation}
        Then it holds for every $\tilde{x} \in U_x$,
        \begin{equation}
            \Norm{\tilde{x} - z} \leq \Norm{x - z} + \Norm{x - \tilde{x}}
             < \Norm{x-z} + \varepsilon
             \overset{\eqnref{eps_def}}{=} m.
             \eqnlab{blocker_dist}
        \end{equation}
        Since $\pi_{z}(x) = \pi_{z}(y)$ by $x \in r_{(0,1)}(z,y)$, we can apply
        the observation of the previous paragraph, which gives us an open
        neighborhood $V_x \subset \Sph^2$ of $\pi_{z}(x)$ such that
        \begin{equation}
            V_x \subset \pi_{z}(U_x).
        \end{equation}
        The third open neighborhood $W \subset X_h$ is chosen on the source.
        By the continuity of $\pi_{z}$ on $\R^3 \setminus \{z\}$, we know
        that $W_1 \coloneqq X_h \cap \pi_{z}^{-1}(V_x) \subset X_h$ is open,
        and by $\pi_{z}(y) \in V_x$ we have $y\in W_1$.
        The second part of $W$ is $W_2 \coloneqq X_h \cap
        B_{\varepsilon/2}(y)$.
        Then it holds for every $\tilde{y} \in W_2$,
        \begin{equation}
            \Norm{\tilde{y} - z} \geq \Norm{y - z} - \Norm{y - \tilde{y}} >
            \Norm{y - z} - \frac{\varepsilon}{2}=
            \frac{\Norm{y - z}}{2} + \frac{m}{2} \overset{\mathrm{(E)}}{>} m,
            \eqnlab{source_dist}
        \end{equation}
        where $\mathrm{(E)}$ holds since $\Norm{y - z} > m$.
        Now we set $W \coloneqq W_1 \cap W_2$.

        By the construction of $W$ we can show that every $\tilde{y} \in W$ is
        still occluded, which is the local occlusion constancy we want to prove.
        By the definition of $W_1$ we have $\pi_{z}(\tilde{y}) \in V_x
        \subset \pi_{z}(U_x)$.
        Hence, there exists $\tilde{x} \in U_x$ such that
        $\pi_{z}(\tilde{x}) = \pi_{z}(\tilde{y})$.
        Consequently, $\tilde{x}$ is our potential occluder and it only remains
        to show that $\tilde{x} \in r_{(0,1)}(z, \tilde{y})$, which holds due to
        \begin{equation}
            \Norm{\tilde{x} - z} \overset{\eqnref{blocker_dist}}{<} m
            \overset{\eqnref{source_dist}}{<} \Norm{\tilde{y} - z}.
        \end{equation}

        All in all we have shown that the occlusion status stays constant in an
        open neighborhood of $y$, which means $y \notin \partial_{X_h}
        (O_h(z) \cap X_h)$.
    \end{proof}

    \subsubsection{Tube bound for super-level sets of the integrand}
    We have shown a tube bound on the occlusion set in the ray space.
    It remains to show that the other factor in the integrand of
    \eqnref{qmc_pullback} can also be controlled in the same fashion.
    Since $f_{z,h}$ is not an indicator function, we consider the super-level
    sets of
    the function by using its layer cake representation.
    That is why we prove a tube bound for the integrated super-level sets.
    The following lemma justifies the layer cake representation by
    \eqnref{kernel_bound}, shows the tube bound for the occlusion set in the
    parameter space \eqnref{pullback_tube}, and shows the combined
    tube bound \eqnref{layer_cake_tube} required to invoke the
    Niederreiter-Wills \thmref{tube}.

    \begin{lem}[Integrated tube bounds]
        Let the assumptions be as in \thmref{qmc_bound}.
        For $h\in (0,h_0]$ and $t\in \R_{> 0}$, we define
        \begin{equation}
            G_{h,t}(z) \coloneqq \{u \in [0,1]^2 \colon f_{z,h}(u) > t\} \qquad
            \text{and} \qquad
            E_{h,t}(z) \coloneqq A_h(z) \cap G_{h,t}(z),
            \eqnlab{tube_sets}
        \end{equation}
        where $A_h(z) = \Phi_h^{-1}(O_h(z) \cap X_h) \subset [0,1]^2$ is the
        occlusion set in the parameter space.

        Then there exist $\bar{h} \in (0,h_0]$ and constants $M(z)$,
        $\kappa_\mathrm{vis}(z)$, $r_0$, $C_E(z) > 0$ independent of $h$
        and the number of triangles such that
        \begin{equation}
             \forall u \in [0,1]^2 \colon f_{z,h}(u) \in [0,M(z)],
             \eqnlab{kernel_bound}
         \end{equation}
         \begin{equation}
             \forall r \in (0,r_0] \colon \int_{(\partial A_h(z))_r^{[0,1]^2}}
             f_{z,h}
             (u) \Diff{u} \leq
             \kappa_\mathrm{vis}(z) r,\ \text{and}
             \eqnlab{pullback_tube}
         \end{equation}
         \begin{align}
             \begin{aligned}
             \forall r \in \R_{> 0}\, &\exists D_{z,r,h}
             \colon [0,M(z)] \to
             [0,1]\, \text{measurable}\, \forall t \in [0,M(z)] \colon \\
             &\lambda_2((\partial_{[0,1]^2}
             E_{h,t}(z))_r^{[0,1]^2}) \leq D_{z,r,h}(t) \ \text{and} \
             \int_0^{M(z)} D_{z,r,h}(t) \Diff{t} \leq C_E(z) r
             \eqnlab{layer_cake_tube}
             \end{aligned}
         \end{align}
         \lemlab{integrated_tube}
    \end{lem}
    \begin{proof}
        We begin the proof by some preliminary observations.\\[1em]
        \textbf{1. Preliminaries}

        By (M1) and the assumption on the source parametrization $\Phi$, we
        know that $\Phi_h = (p_h^X)^{-1} \circ \Phi$ is bi-Lipschitz.
        The occlusion-free part of the integrand \eqnref{qmc_pullback} is
        for $u\in [0,1]^2$,
        \begin{equation}
            f_{z,h}(u) = B_h(\Phi_h(u))
            \underbrace{
            k^+(z,\Phi_h(u),\Vector{n}_h(\Phi_h(u)))}_{\geq 0}
            J_{\Phi_h}(u),
        \end{equation}
        where
        \begin{equation}
            k^+(z,y,\Vector{m}) \coloneqq \frac{(\langle \Vector{n}(z),
            y-z
                \rangle)^+ (\langle \Vector{m}, z-y \rangle)^+}{\pi
                \Norm{z-y}^4}
            \quad \text{with}\ (s)^+ \coloneqq \max(0,s),
        \end{equation}
        Since $J_{\Phi_h}(u) = \sqrt{\det(D\Phi_h(u)^\top D\Phi_h(u))} \geq 0$,
        and $B_h \geq 0$ by the assumptions of \thmref{qmc_bound}, we
        have $f_{z,h}(u) \geq 0$.
        To obtain an upper bound of $f_{z,h}$, we consider the minimal distance
        between the target point $z$ and a source point $\Phi_h(u) \in X_h$.
        The assumption \eqnref{src_target_sep} gives us
        \begin{equation}
            \Norm{\Phi_h(u) - z} \geq \delta_z > 0 \qquad \Longrightarrow \qquad
            k^+(z,\Phi_h(u),\Vector{n}_h(\Phi_h(u))) \leq \frac{1}{\pi
            \delta_z^2}.
            \eqnlab{kernel_sep}
        \end{equation}
        Since $J_{\Phi_h}(u) \leq C_J$ holds by the source parametrization
        assumption, it only remains to bound $B_h$, which is defined
        piece-wise per triangle $T\in \mathcal{T}_h(X)$.
        For $y \in T$, we have
        \begin{equation}
            B_h(y) \leq \underbrace{\Norm{B_h -
            B \circ p_h^X}_{L^\infty(T)}}_{\overset{\eqnref{pcw_approx}}{\leq}
            C_B h_T} +
            \Norm{B\circ p_h^X}_{L^\infty(T)}
            \leq C_B h_T + \underbrace{\Norm{B}_{L^\infty(X)}}_{< \infty}
            \leq C_B h_0 +
            \Norm{B}_{L^\infty(X)} \eqqcolon \bar{B},
        \end{equation}
        where $\bar{B}$ is independent of $h$ for a sufficiently fine mesh, and
        the bound holds for all $y\in X_h$ due to its independence of $T$.
        Thus, we have shown \eqnref{kernel_bound} for $M(z) \coloneqq (\bar{B}
        C_J)/(\pi \delta_z^2)$.

        Moreover, $f_{z,h}|_{\Phi_h^{-1}(T)}$ is Lipschitz continuous for all
        $T \in
        \mathcal{T}_h(X)$, since $B_h$ and $\Vector{n}_h$ are constant on each
        $T$, $\Phi_h$ is Lipschitz continuous uniformly in $h$,
        $k^+(z,\cdot,\Vector{n}_T)$ is Lipschitz continuous and bounded, and
        $J_{\Phi_h}|_{\Phi_h^{-1}(T)}$ is Lipschitz continuous and bounded
        uniformly in $h$ by
        the source parametrization assumptions.
        Thus, we obtain $\operatorname{Lip}(f_{z,h}|_{\Phi_h^{-1}(T)}) \leq
        L_f(z)$.

        Now we define the limit integrand
        \begin{equation}
            f_{z}^\infty(u) \coloneqq B(\Phi(u))
            k^+(z,\Phi(u),\Vector{n}(\Phi(u)))J_\Phi(u).
        \end{equation}
        Note that similarly to \eqnref{kernel_sep}, we have by (M2),
        \begin{equation}
            \Norm{\Phi(u) - z} \geq \Norm{\Phi_h(u) - z} - \Norm{\Phi(u) -
            \Phi_h(u)} \geq \delta_z - C_\mathrm{pos} h_T \geq
            \frac{\delta_z}{2}
        \end{equation}
        for sufficiently small $h$.
        The naming of $f_z^\infty$ as a limit is justified by the following
        calculations leading to \eqnref{integrand_limit_est}.
        Let $u \in \Phi_h^{-1}(T)$ for $T \in \mathcal{T}_h(X)$, and
        define $y \coloneqq \Phi_h(u) \in X_h$ and $x \coloneqq p_h^X(y) =
        \Phi(u) \in X$.
        Then we obtain
        \begin{align}
            \begin{aligned}
            f_{z,h}(u) - f_z^\infty(u) =\,
            &B_h(y) k^+(z,y,\Vector{n}_h(y))J_{\Phi_h}(u)
            - B(x)  k^+(z,y,\Vector{n}_h(y))J_{\Phi_h}(u)\, +\\
            &B(x)  k^+(z,y,\Vector{n}_h(y))J_{\Phi_h}(u) -
            B(x)  k^+(z,x,\Vector{n}(x))J_{\Phi_h}(u)\, +\\
            &B(x)  k^+(z,x,\Vector{n}(x))J_{\Phi_h}(u) -
            B(x) k^+(z,x,\Vector{n}(x))J_{\Phi}(u).
            \end{aligned}
        \end{align}
        From this we estimate
        \begin{align}
            \begin{aligned}
            | f_{z,h}(u) - f_z^\infty(u) | &\leq |B_h(y) - B(x)|
             k^+(z,y,\Vector{n}_h(y))J_{\Phi_h}(u)\, +\\
            &\leqphantom | k^+(z,y,\Vector{n}_h(y)) -
            k^+(z,x,\Vector{n}(x))| B(x) J_{\Phi_h}(u)\, +\\
            &\leqphantom |J_{\Phi_h}(u) - J_\Phi(u)| B(x)
            k^+(z,x,\Vector{n}(x)) \\
            &\leq C_B h_T \pi^{-1} \delta_z^{-2} C_J\, + \\
            &\leqphantom | k^+(z,y,\Vector{n}_h(y)) -
            k^+(z,x,\Vector{n}(x))| \Norm{B}_{L^\infty(X)} C_J\, +\\
            &\leqphantom %
            C_J'h_T
            \Norm{B}_{L^\infty(X)} 4 \pi^{-1} \delta_z^{-2}.
            \eqnlab{limit_integrand_est}
            \end{aligned}
        \end{align}
        It remains to estimate the difference of the kernel with a source point
        from the discrete and continuous source, which we do by (M2), i.e.\
        \begin{align}
            \begin{aligned}
            |k^+(z,y,\Vector{n}_h(y)) - k^+(z,x,\Vector{n}(x))| &\leq
            |k^+(z,y,\Vector{n}_h(y)) - k^+(z,x,\Vector{n}_h(y))|\,+\\
            &\leqphantom|k^+(z,x,\Vector{n}_h(y)) - k^+(z,x,\Vector{n}(x))|\\
            &\leq \frac{48}{\pi \delta_z^3} \Norm{y - x} + \frac{4}{\delta_z^2}
            \Norm{\Vector{n}_h(y) - \Vector{n}(x)}\\
            \overset{\mathrm{(M2)}}&{\leq}
            \left(\frac{48 C_\mathrm{pos}}{\pi \delta_z^3} +
            \frac{4C_\mathrm{nor}}{\delta_z^2}\right)h_T.
            \eqnlab{limit_kernel_est}
            \end{aligned}
        \end{align}
        By \eqnref{limit_integrand_est} and \eqnref{limit_kernel_est}, we have
        shown
        that there exists a constant $C_F(z) > 0$ independent of $h$ and the
        number of triangles such that for
        $u \in \Phi_h^{-1}(T)$ with $T \in \mathcal{T}_h(X)$ it holds
        \begin{equation}
            | f_{z,h}(u) - f_z^\infty(u) | \leq C_F(z) h_T.
            \eqnlab{integrand_limit_est}
        \end{equation}
        Moreover, $f_z^\infty$ is Lipschitz continuous on $[0,1]^2$ since it is
        the product of $B \circ \Phi$, $u \mapsto
        k^+(z,\Phi(u),\Vector{n}(\Phi(u)))$ and $J_\Phi(u)$, which are
        Lipschitz continuous and bounded on $[0,1]^2$.
        Thus, we have $\operatorname{Lip}(f_z^\infty) \leq L_F(z)$.\\[1em]
        \textbf{2. Weighted tube bound}

        Next we prove the weighted tube bound \eqnref{pullback_tube}.
        To this end, we pull back the tube bound of \lemref{tube_bound} to the
        parameter space $[0,1]^2$ and weight it with the discrete integrand
        factor $f_{z,h}$.

        The radial projection on the parameter space $[0,1]^2$ is $\Omega_h^z
        \coloneqq \pi_{z} \circ \Phi_h$, which is Lipschitz continuous
        uniformly in $h$ on $[0,1]^2$ with $\operatorname{Lip}(\Omega_h^z)\leq
        L_{\Omega}(z)$ since $\pi_{z}$ and $\Phi_h$ satisfy this
        by \eqnref{pi_lipschitz_r3}, \eqnref{s2_r3_est} and the source
        parametrization assumptions, respectively.
        The pullback factor in $f_{z,h}$ is $J_{\Phi_h}(u) =
        \sqrt{\det(D_{\Phi_h}(u)^\top D_{\Phi_h}(u))}$, and our goal is now to
        compute $J_{\Omega_h^z}$.
        For a fixed but arbitrary $T\in \mathcal{T}_h(X)$, we consider
        $u\in\Phi_h^{-1}(T^\circ) \cap (0,1)^2$.
        Then $\Phi_h$ is differentiable in almost all such $u$ by Rademacher's
        theorem.
        Since $\Phi_h$ maps an open neighborhood of $u$ into $T$, we know that
        the columns $a$, $b$ of $D\Phi_h(u)$ are orthogonal to the triangle's
        normal $\Vector{n}_T$.
        Hence, $a \times b = \alpha \Vector{n}_T$ for some $\alpha \in
        \R$.
        By $\Norm{a \times b} = J_{\Phi_h}(u)$ and $\Norm{\Vector{n}_T} = 1$,
        we have
        \begin{equation}
            a \times b = \pm J_{\Phi_h}(u) \Vector{n}_T.
            \eqnlab{phi_column_cross}
        \end{equation}
        Since we already know $D\pi_{z}(x) = \Norm{x-z}^{-1} (\mathbf{Id}-
        \pi_{z}(x)\pi_{z}(x)^\top)$, cf.\ \eqnref{radial_curve_bound}, we
        compute $D\Omega_h^z(u)$ using the chain rule,
        \begin{equation}
            D\Omega_h^z(u) = D\pi_{z}(\Phi_h(u)) D\Phi_h(u) =
            \underbrace{\Norm{\Phi_h(u) - z}^{-1}}_{\eqqcolon R^{-1}}
            \underbrace{(\mathbf{Id}-
            \pi_{z}(\Phi_h(u))
            \pi_{z}(\Phi_h(u))^\top)}_{\eqqcolon P} D\Phi_h(u).
        \end{equation}
        Thus, the columns of $D\Omega_h^z(u)$ are $R^{-1}Pa$ and $R^{-1}Pb$,
        and therefore
        \begin{align}
            \begin{aligned}
            J_{\Omega_h^z}(u) &= \sqrt{\det(D_{\Omega_h^z}(u)^\top
            D_{\Omega_h^z}(u))} = \Norm{R^{-1}Pa \times R^{-1}Pb}\\
            &=
            R^{-2} \Norm{Pa \times Pb} = R^{-2} \left|\det \left(Pa, Pb,
            \pi_{z}(\Phi_h(u))\right)\right| \overset{\mathrm{(M)}}{=}
            R^{-2} \left|\det \left(a, b,
            \pi_{z}(\Phi_h(u))\right)\right| \\
            &= R^{-2} \left| \langle a \times b, \pi_{z}(\Phi_h(u))
            \rangle\right|
            \overset{\eqnref{phi_column_cross}}{=} R^{-2} J_{\Phi_h}(u)
            | \langle \Vector{n}_T, \pi_{z}(\Phi_h(u)) \rangle |,
            \eqnlab{pullback_area}
            \end{aligned}
        \end{align}
        where $\mathrm{(M)}$ holds because $P$ only subtracts multiples of the
        third column, namely $\pi_{z}(\Phi_h(u))$, which keeps the determinant
        unchanged.

        Consequently, we see that the area Jacobian $J_{\Omega_h^z}(u)$
        vanishes if the source triangle $T$ is grazing as seen from target
        point $z$, i.e.\ $\langle \Vector{n}_T, \pi_{z}(\Phi_h(u)) \rangle
        \to 0$.
        This means that small spherical areas a priori do not control the area
        of $\Omega_h^z$'s preimage since $\Omega_h^z$ compresses the area for
        the mentioned grazing configurations.
        We overcome this by exploiting that the integrand factor $f_{z,h}$
        vanishes for this grazing configuration at the same rate.
        So we bound $f_{z,h}$ for $u\in[0,1]^2$ with $\Phi_h(u) \in T \in
        \mathcal{T}_h$ for a fixed $T$,
        \begin{align}
            \begin{aligned}
            f_{z,h}(u) &= B_h(\Phi_h(u))\frac{(\langle \Vector{n}(z),
                \pi_{z}(\Phi_h(u))
                \rangle)^+ (\langle \Vector{n}_T,
                -\pi_{z}(\Phi_h(u))
                \rangle)^+}{\pi R^2}
            J_{\Phi_h}(u)\\
            &\leq \bar{B} \frac{\overbrace{|\langle \Vector{n}(z),
                \pi_{z}(\Phi_h(u))
                \rangle | }^{\leq 1} |\langle \Vector{n}_T,
                \pi_{z}(\Phi_h(u))
                \rangle |}{\pi R^2} J_{\Phi_h}(u) \leq
            \frac{\bar{B}}{\pi} J_{\Omega_h^z}(u),
            \eqnlab{bound_with_area_factor}
            \end{aligned}
        \end{align}
        holding for almost all $u \in [0,1]^2$.

        Applying the homeomorphism $\Phi_h^{-1}$ to the occlusion-boundary
        inclusion
        \eqnref{occ_incl} gives
        \begin{equation}
            \Phi_h^{-1}(\partial_{X_h}(O_h(z)\cap X_h)) \subset
            \Phi_h^{-1}( \pi_{z}^{-1}(\mathcal{K}_h(z)))
            \qquad \Longleftrightarrow \qquad
            \partial_{[0,1]^2}A_h(z) \subset
            (\Omega_h^z)^{-1}(\mathcal{K}_h(z)).
            \eqnlab{parameter_incl}
        \end{equation}
        Moreover, we have
        \begin{equation}
            (\partial_{[0,1]^2}A_h(z))_r^{[0,1]^2} \subset
            (\Omega_h^z)^{-1}((\mathcal{K}_h(z))_{L_\Omega(z)r}^{\Sph^2})
            \eqnlab{parameter_incl_tube}
        \end{equation}
        since by \eqnref{parameter_incl} for $u \in
        (\partial_{[0,1]^2}A_h(z))_r^{[0,1]^2}$ we can choose
        $v \in \partial_{[0,1]^2}A_h(z)$ such that $\Norm{u - v} < r$, and
        then it follows
        \begin{equation}
            \inf_{a\in \mathcal{K}_h(z)}
            \operatorname{dist}_{\Sph^2}\left(a,\Omega_h^z(u)\right)
            \overset{\mathrm{(I)}}{\leq}
            d_{\Sph^2} (\Omega_h^z(v), \Omega_h^z(u)) \leq
            L_\Omega(z)\Norm{u - v} < L_\Omega(z)r,
        \end{equation}
        where $\mathrm{(I)}$ holds because $\Omega_h^z(v) \in \mathcal{K}_h(z)$
        by \eqnref{parameter_incl}.
        Now we are in the position to show the weighted tube estimate
        \eqnref{pullback_tube},
        \begin{align}
            \begin{aligned}
            \int_{(\partial A_h(z))_r^{[0,1]^2}} f_{z, h}(u) \Diff{u}
            \overset{\eqnref{bound_with_area_factor}}&{\leq}
            \frac{\bar{B}}{\pi} \int_{(\partial A_h(z))_r^{[0,1]^2}}
            J_{\Omega_h^z}(u) \Diff{u}
            \overset{\eqnref{parameter_incl_tube}}{\leq}
            \frac{\bar{B}}{\pi}
            \int_{(\Omega_h^z)^{-1}
                ((\mathcal{K}_h(z))_{L_\Omega(z)r}^{\Sph^2})}
                J_{\Omega_h^z}(u) \Diff{u}\\
                \overset{\mathrm{(A)}}&{=}
                \frac{\bar{B}}{\pi}
            \int_{(\mathcal{K}_h(z))_{L_\Omega(z)r}^{\Sph^2}}
            \#\{u \in [0,1]^2 \colon \Omega_{h}^z(u) = \omega\}
            \Diff{\mathcal{H}^2(\omega)} \\
            &= %
            \frac{\bar{B}}{\pi}
            \int_{(\mathcal{K}_h(z))_{L_\Omega(z)r}^{\Sph^2}}
            \#\{x \in X_h\colon \pi_{z}(x) = \omega\}
            \Diff{\mathcal{H}^2(\omega)} \\
            &\leq
            \frac{\bar{B} M_z}{\pi}
            \mathcal{H}^2((\mathcal{K}_h(z))_{L_{\Omega}(z)r}^{\Sph^2})
            \overset{\eqnref{ray_occ_tube}}{\leq}
            \underbrace{\frac{\bar{B} M_z \kappa(z)
            L_\Omega(z)}{\pi}}_{\eqqcolon\kappa_\mathrm{vis}(z)} r,
            \eqnlab{weighted_bound}
            \end{aligned}
        \end{align}
        for $r\in (0,r_0^\ast]$ with $r_0^\ast \coloneqq r_0 / L_\Omega(z)$,
        and $\mathrm{(A)}$ being justified by the area formula for Lipschitz
        maps \cite{EvansGariepy15}.\\[1em]
        \textbf{3. Inclusion for weighted estimate}

        Before we proceed with the combined tube bound
        \eqnref{layer_cake_tube}, we must
        justify why we can use the weighted pullback estimate
        \eqnref{pullback_tube} to bound $\lambda_2((\partial_{[0,1]^2}
        E_{h,t}(z))_r^{[0,1]^2})$.
        To this end, we show
        \begin{equation}
            (\partial_{[0,1]^2}E_{h,t}(z))_r^{[0,1]^2} \subset
            (\partial_{[0,1]^2}
            G_{h,t}(z))_r^{[0,1]^2} \cup
            (G_{h,t}(z) \cap (\partial A_h(z))_r^{[0,1]^2}),
            \eqnlab{inclusion_weighted}
        \end{equation}
        since this means that we can consider the boundary tube of the
        occlusion set $A_h(z)$ intersected with $G_{h,t}(z)$, which is the
        super-level set of our desired weight function $f_{z,h}$.

        To prove \eqnref{inclusion_weighted}, we begin with
        \begin{equation}
            \partial_{[0,1]^2}(\underbrace{A_h(z) \cap
            G_{h,t}(z)}_{=E_{h,t}(z)}) \subset
            \partial_{[0,1]^2}G_{h,t}(z) \cup ((G_{h,t}(z))^\circ \cap
            \partial_{[0,1]^2} A_h(z)).
            \eqnlab{inclusion_intermed}
        \end{equation}
        Let us assume $u \in \partial_{[0,1]^2}(A_h(z) \cap G_{h,t}(z))$
        with $u \notin \partial_{[0,1]^2}G_{h,t}(z)$.
        Then we have $u \in \overline{A_h(z) \cap G_{h,t}(z)}\subset
        \overline{G_{h,t}(z)}$
        and thus $u\in (G_{h,t}(z))^\circ$.
        Additionally, we have $u \notin (A_h(z) \cap G_{h,t}(z))^\circ =
        (A_h(z))^\circ \cap (G_{h,t}(z))^\circ$ and therefore $u \notin
        (A_h(z))^\circ$.
        Hence, we obtain $u\in \partial_{[0,1]^2} A_h(z)$ due to
        $u\in\overline{A_h(z)}$, and thus \eqnref{inclusion_intermed} holds.

        Now we consider $v \in (\partial_{[0,1]^2}E_{h,t}(z))_r^{[0,1]^2}$ and
        choose $u \in \partial_{[0,1]^2} E_{h,t}(z)$ such that
        $\Norm{v - u} < r$.
        If $u \in \partial_{[0,1]^2}G_{h,t}(z)$, we have $v \in
        (\partial_{[0,1]^2}G_{h,t}(z))_r^{[0,1]^2}$ immediately.
        Otherwise, we have by \eqnref{inclusion_intermed} $u \in
        (G_{h,t}(z))^\circ \cap \partial_{[0,1]^2} A_h(z)$.
        From this we show the inclusion for $v \notin G_{h,t}(z)$ because
        $r_{[0,1]}(u,v)$ starts inside $G_{h,t}(z)$ and ends outside of it, and
        therefore crosses $\partial_{[0,1]^2} G_{h,t}(z)$ for some $w \in
        \partial_{[0,1]^2} G_{h,t}(z)$ with $\Norm{w - v} \leq \Norm{v - u} <
        r$.
        Hence, we have $v\in (\partial_{[0,1]^2} G_{h,t}(z))_r^{[0,1]^2}$.
        It remains the case $v \in G_{h,t}(z)$, where we directly have $v \in G_{h,t}(z)
        \cap (\partial A_h(z))_r^{[0,1]^2}$, which concludes the proof of
        \eqnref{inclusion_weighted}.
        Therefore, we obtain
        \begin{equation}
            \lambda_2((\partial_{[0,1]^2} E_{h,t}(z))_r^{[0,1]^2}) =
            \int_{(\partial E_{h,t}(z))_r^{[0,1]^2}} \Diff{u}
            \overset{\eqnref{inclusion_weighted}}{\leq}
            \int_{(\partial G_{h,t}(z))_r^{[0,1]^2}} \Diff{u} +
            \int_{(\partial A_h(z))_r^{[0,1]^2}} 1_{G_{h,t}(z)}(u) \Diff{u},
            \eqnlab{apply_weighted_incl}
        \end{equation}
        where we recover the weighted term by integrating over the layer cake
        parameter
        \begin{equation}
            \int_0^{M(z)} \int_{(\partial A_h(z))_r^{[0,1]^2}}
            1_{G_{h,t}(z)}(u) \Diff{u} \Diff{t} =
            \int_{(\partial A_h(z))_r^{[0,1]^2}}
            \underbrace{\int_0^{M(z)}1_{G_{h,t}(z)}(u) \Diff{t}}_{= f_{z,h}(u)}
            \Diff{u}
            \overset{\eqnref{weighted_bound}}{\leq}
            \kappa_\mathrm{vis}(z) r,
        \end{equation}
        which uses that $f_{z,h}$ is locally Lipschitz except on Lebesgue null
        sets, and thus is a Lebesgue-measurable function.
        \\[1em]
        \textbf{4. Tube bound for $G_{h,t}(z)$}

        Bounding the remaining integral in \eqnref{apply_weighted_incl}
        linearly in $r$ is the objective of this proof part.
        As preparation, we observe that the boundary point $v \in
        \partial_{[0,1]^2} G_{h,t}$ lies close to the level set of the limit
        integrand
        $f_z^\infty$, i.e.\
        \begin{equation}
            | f_z^\infty(v) - t | \leq C_F(z) h(v).
            \eqnlab{lvl_set_bd}
        \end{equation}
        where $h(v) \coloneqq \max \{h_T \colon v \in \Phi_h^{-1}(T)\
        \text{for}\ T\in\mathcal{T}_h(X)\}$ and $t\in(0,M(z))$.
        To prove \eqnref{lvl_set_bd}, we choose two sequences $\{x_j\}_{j\in\N}
        \subset G_{h,t}(z)$ and $\{y_j\}_{j\in\N} \subset [0,1]^2 \setminus
        G_{h,t}(z)$ with $x_j \to v$ and $y_j \to v$.
        Since there are finitely many triangles we can choose a subsequence
        that lies entirely in a single pulled-back triangle.
        By the definition of $G_{h,t}(z)$ \eqnref{tube_sets}, we have
        \begin{equation}
            f_{z,h}(x_j) > t \qquad \text{and} \qquad f_{z,h}(y_j) \leq t.
        \end{equation}
        Therefore, it holds
        \begin{equation}
            \underbrace{| f_{z,h}(x_j) -
            f_z^\infty(x_j)|}_{\overset{\eqnref{integrand_limit_est}}{\leq}
            C_F(z) h_{T(x_j)} \overset{\mathrm{(S)}}{\leq} C_F(z) h(v)} +
            f_z^\infty(x_j) >
            t \quad
            \Longrightarrow \quad
            f_z^\infty(x_j) > t - C_F(z) h(v),
        \end{equation}
        where $\mathrm{(S)}$ is justified by choosing a subsequence such that
        all $x_j$ are in the same pulled-back triangle, which is
        possible since there are only finitely many triangles, and
        since $\Phi_h^{-1}(T)$ for $T\in\mathcal{T}_h(X)$ is closed, we have
        $v\in
        \Phi_h^{-1}(T)$.
        Analogously, it follows $f_z^\infty(y_j) \leq t + C_F(z) h(v)$, and
        by the continuity of $f_z^\infty$, we conclude \eqnref{lvl_set_bd}.
        We now consider the integrand jumps across the mesh
        skeleton in the parameter space
        \begin{equation}
            \tilde{S}_h \coloneqq \bigcup_{T\in\mathcal{T}_h}
            \Phi_h^{-1}(\partial T),
        \end{equation}
        and consider $u \in (\partial_{[0,1]^2}G_{h,t}(z))_r^{[0,1]^2}$.

        The first case is that $v$ and $u$ lie
        inside the same triangle, i.e.\ $\operatorname{dist}_{[0,1]^2}(v,
        \tilde{S}_h) > r$.
        In particular, we have $v \in \Phi_h^{-1}(T^\circ)$, and thus
        $f_{z,h}(v) = t$ by the continuity of $f_{z,h}|_{\Phi_h^{-1}(T)}$.
        From this we obtain
        \begin{equation}
            | f_{z,h}(u) - t| = | f_{z,h}(u) - f_{z,h}(v) |
            \leq L_f(z) \Norm{u - v} < L_f(z) r.
        \end{equation}
        Hence, we have identified a superset for the considered case, i.e.\
        \begin{equation}
            \underbrace{(\{v\in \partial_{[0,1]^2}G_{h,t}(z)
            \colon
            \operatorname{dist}_{[0,1]^2}(v, \tilde{S}_h) >
            r\})_r^{[0,1]^2}}_{\eqqcolon C_{(1)}}
            \subset
            \underbrace{\{u \in [0,1]^2 \colon | f_{z,h}(u) - t | \leq L_f(z) r
            \}}_{\eqqcolon P_t(r)}.
        \end{equation}
        We integrate this tube superset and use Tonelli's theorem,
        \begin{align}
            \begin{aligned}
            \int_0^{M(z)} \lambda_2(P_t(r)) \Diff{t} &=
            \int_{0}^{M(z)} \int_{[0,1]^2} 1_{P_t(r)}(u) \Diff{u} \Diff{t} =
            \int_{[0,1]^2} \int_{0}^{M(z)} 1_{P_t(r)}(u) \Diff{t} \Diff{u}
            \\ &=
            \int_{[0,1]^2} \lambda_1 ([f_{z,h}(u)-L_f(z)r, f_{z,h}(u) +
            L_f(z)r] \cap [0,M(z)]) \Diff{u} \\
            &\leq \int_{[0,1]^2} 2 L_f(z)r \Diff{u}
            = 2L_f(z)r.
            \eqnlab{tube_case1}
            \end{aligned}
        \end{align}

        The second case is that $v$ lies near the mesh skeleton and that the
        local mesh is finer than $r$, i.e.\
        $\operatorname{dist}_{[0,1]^2}(v,\tilde{S}_h) \leq r$ and $h(v) < r$.
        Similar to the first case, we have an inequality defining a superset,
        \begin{equation}
            |f_z^\infty(u) - t| \leq \underbrace{| f_z^\infty(u) -
            f_z^\infty(v) |}_{\overset{\vphantom{\eqnref{lvl_set_bd}}}{\leq}
            L_F(z)
            \Norm{u -v}} +
            \underbrace{|f_z^\infty(v) -
            t|}_{\overset{\eqnref{lvl_set_bd}}{\leq}
            C_F(z) h(v) < C_F(z) r}
            \leq (\underbrace{L_F(z) +
            C_F(z)}_{{\overset{\vphantom{\eqnref{lvl_set_bd}}}{\eqqcolon}
                \bar{C}_F(z)}})r,
            \eqnlab{Lipschitz_loc}
        \end{equation}
        and therefore the second case tube
        \begin{equation}
            C_{(2)} \coloneqq (\{v\in \partial_{[0,1]^2}G_{h,t}(z) \colon
            \operatorname{dist}_{[0,1]^2}(v, \tilde{S}_h) \leq r\ \text{and}\
            h(v) < r\})_r^{[0,1]^2}
        \end{equation}
        satisfies
        \begin{equation}
            C_{(2)}
            \subset
            \underbrace{\{u \in [0,1]^2 \colon | f_z^\infty(u) - t | \leq
            \bar{C}_F(z)r \}}_{\eqqcolon Q_t(r)}.
        \end{equation}
        As in the first case, we integrate the tube superset and use Tonelli's
        theorem,
        \begin{align}
            \begin{aligned}
             \int_0^{M(z)} \lambda_2(Q_t(r)) \Diff{t} &=
             \int_{[0,1]^2} \int_{0}^{M(z)} 1_{Q_t(r)}(u) \Diff{t}
             \Diff{u}\\
             &= \int_{[0,1]^2} \lambda_1 ([f_z^\infty(u)-\bar{C}_F(z)r,
             f_z^\infty(u) + \bar{C}_F(z)r] \cap [0,M(z)]) \Diff{u}\\
             &\leq
             2 \bar{C}_F(z)r.
             \eqnlab{tube_case2}
           \end{aligned}
        \end{align}

        The third and final case is that $v$ lies near the mesh skeleton and a
        coarse pulled-back triangle is involved, i.e.\
        $\operatorname{dist}_{[0,1]^2}
        (v,\tilde{S}_h) \leq r$ and $h(v) \geq r$.
        Due to the involved coarse element we cannot invoke the
        bound as in the second case.
        Thus, we choose $T_v \in \mathcal{T}_h(X)$ with $v \in
        \Phi_h^{-1}(T_v)$ and $h_{T_v} = h(v)$.
        Now $v$ lies either on the
        skeleton $\tilde{S}_h$ or we use $\operatorname{dist}_{[0,1]^2}
        (v,\tilde{S}_h) \leq r$ such that in both cases there exists
        $x\in\Phi_h^{-1}(\partial T_v)$ with $\Norm{x - v} \leq r$.
        Then we can apply our Lipschitz argument for $x$ as in the second case
        \eqnref{Lipschitz_loc} but now to $x$, i.e.\
        \begin{equation}
            |f_{z}^\infty(x) - t| \leq \underbrace{|f_z^\infty(x) -
            f_z^\infty(v)|}_{\leq L_F(z) \Norm{x-v} \leq L_F(z)r\leq
            L_F(z)h_{T_v}} + | f_z^\infty(v) -t | \leq
            (\underbrace{L_F(z) + C_F(z)}_{=\bar{C}_F(z)}) h_{T_v}.
        \end{equation}
        Thus, we have identified a necessary condition on $t$ for being in the
        third case, namely
        \begin{equation}
            t \in I_{T_v} \coloneqq [\min_{\Phi_h^{-1}(\partial  T_v)}
            f_z^\infty
            -\bar{C}_F(z) h_{T_v},
            \max_{\Phi_h^{-1}(\partial  T_v)} f_z^\infty + \bar{C}_F(z)
            h_{T_v}].
            \eqnlab{necess_t}
        \end{equation}
        Since we want to use this interval as part of our tube bound, we
        estimate its length, and begin with
        \begin{align}
            \begin{aligned}
            \sup_{x,y\in\Phi_h^{-1}(\partial  T_v)} |f_z^\infty (x) -
            f_z^\infty(y)| &\leq
            \sup_{x,y\in\Phi_h^{-1}(\partial  T_v)} L_F(z) \Norm{x-y}\\
            &\leq
            L_F(z) \underbrace{\operatorname{diam} \Phi_h^{-1}(\partial
            T_v)}_{\leq L_- \operatorname{diam}
            \partial T_v }
            \leq
            L_F(z) L_- h_{T_v},
            \end{aligned}
        \end{align}
        which gives us $|I_{T_v}| \leq (L_F(z) L_- + 2 \bar{C}_F(z)) h_{T_v}$.
        To obtain a superset for the considered case as in the first two
        cases, it remains to find a condition on $u$, i.e.\ the point in the
        boundary tube of $G_{h,t}(z)$.
        To this end, we estimate
        \begin{equation}
            \operatorname{dist}_{[0,1]^2} (u, \Phi_h^{-1}(\partial  T_v))
            \leq \Norm{u - x} \leq
            \Norm{u-v} + \Norm{v -x} < 2r,
        \end{equation}
        and thus we have for the third case tube
        \begin{equation}
            C_{(3)} \coloneqq (\{v\in \partial_{[0,1]^2}G_{h,t}(z) \colon
            \operatorname{dist}_{[0,1]^2}(v, \tilde{S}_h) \leq r\ \text{and}\
            h(v) \geq r\})_r^{[0,1]^2},
        \end{equation}
        using the above observations and considering general $u$-$v$ pairs,
        \begin{equation}
            C_{(3)} \subset \bigcup_{\substack{T\in\mathcal{T}_h(X),\\h_T \geq
            r,\, t\in I_T}} (\Phi_h^{-1} (\partial T))_{2r}^{[0,1]^2}
            \eqqcolon R_t(r).
        \end{equation}
        Now we are in the position to estimate the remaining part of the
        integrated tube superset,
        \begin{align}
            \begin{aligned}
            \int_{0}^{M(z)} \lambda_2 ( R_t(r) ) \Diff{t} &\leq
            \sum_{\substack{T\in\mathcal{T}_h(X),\\h_T \geq r}} |I_T|
            \lambda_2((\Phi_h^{-1} (\partial T))_{2r}^{[0,1]^2})\\
            \overset{\mathrm{(C)}}&{\leq}
            C \sum_{\substack{T\in\mathcal{T}_h(X),\\h_T \geq r}}
            \underbrace{h_T (r h_T + r^2)}_{\leq2  rh_T^2 }
            \leq  Cr \sum_{\substack{T\in\mathcal{T}_h(X),\\h_T \geq r}}
            h_T^2 \\
            \overset{\eqnref{global_shape_reg}}&{\leq}
            C r c_\mathrm{sh}^{-1} \sum_{\substack{T\in\mathcal{T}_h(X),\\h_T
            \geq r}}
            |T|
            \overset{\mathrm{(A)}}{\leq} C r c_\mathrm{sh}^{-1}
            \sum_{T\in\mathcal{T}_h(X)}
            \int_{\Phi_h^{-1}(T)}
            J_{\Phi_h}(u) \Diff{u}\\
            &\leq C r c_\mathrm{sh}^{-1} C_J
            \sum_{T\in\mathcal{T}_h(X)}\lambda_2(\Phi_h^{-1}(T)) \leq
            C r c_\mathrm{sh}^{-1} C_J \underbrace{\lambda_2([0,1]^2)}_{=1},
            \eqnlab{tube_case3}
            \end{aligned}
        \end{align}
        where $t \mapsto \lambda_2(R_t(r))$ is measurable as a piece-wise
        constant Borel function since there are only finitely many triangles.
        Similar to \eqnref{radial_curve_bound} and \eqnref{fine_edges}
        $\mathrm{(C)}$ holds for a constant $C > 0$ independent of $h$ and the
        number of triangles.
        $\mathrm{(A)}$ uses in particular the area formula for Lipschitz maps
        as in \eqnref{weighted_bound}.\\[1em]
        \textbf{5. Combined integrated tube bound}

        To prove \eqnref{layer_cake_tube} it remains to combine the proof parts
        above and to argue why the bound holds also for general $r\in \R_{> 0}$.
        We start with the construction of the measurable function $D_{z,r,h}
        \colon [0,M(z)] \to [0,1]$. By \eqnref{apply_weighted_incl},
        \eqnref{tube_case1}, \eqnref{tube_case2} and \eqnref{tube_case3}, we
        have for $r\in(0,r_0^\ast]$,
        \begin{equation}
            D_{z,r,h}(t) \coloneqq \min \left(1, \lambda_2\left(G_{h,t}(z) \cap
            (\partial A_h(z))_r^{[0,1]^2}\right) + \lambda_2(P_t(r)) +
            \lambda_2(Q_t(r)) + \lambda_2(R_t(r))\right)
        \end{equation}
        with
       \begin{equation}
           \lambda_2((\partial_{[0,1]^2}
           E_{h,t}(z))_r^{[0,1]^2}) \leq D_{z,r,h}(t) \qquad \text{and} \qquad
           \int_0^{M(z)} D_{z,r,h}(t) \Diff{t} \leq C_E(z) r
       \end{equation}
       for a constant $C_E(z) > 0$ independent of $h$ and the number of
       triangles.
       If $r > r_0^\ast$, we set $D_{z,r,h}(t) \equiv 1$, and then
       $r / r_0^\ast > 1$ gives us
       \begin{equation}
           \int_0^{M(z)}\lambda_2((\partial_{[0,1]^2} E_{h,t}(z))_r^{[0,1]^2})
           \Diff{t} \leq
           M(z)\lambda_2([0,1]^2) = M(z) < \frac{M(z)r}{r_0^\ast}.
       \end{equation}
       After potentially enlarging the constant $C_E(z)$, we have proven the
       lemma.
    \end{proof}

    \subsubsection{Application of the Niederreiter-Wills theorem}
    To prove \thmref{qmc_bound}, it only remains to use \lemref{integrated_tube}
    to invoke the Niederreiter-Wills \thmref{tube}.
    We give the proof of \thmref{qmc_bound} below.

    \begin{proof}[Proof of \thmref{qmc_bound}]
        We invoke the Niederreiter-Wills \thmref{tube} for
        \begin{equation}
            B\coloneqq E_{h,t}(z)\qquad \text{and}\qquad
            b_{h,t}(\varepsilon) \coloneqq \varepsilon +
            \lambda_2\left(
            (\partial_{[0,1]^2}E_{h,t}(z))_{\varepsilon}^{[0,1]^2}\right).
        \end{equation}\\[0.125em]
        \textbf{1. Verify assumptions of Niederreiter-Wills}

        Thus, the goal is to show that this setup satisfies the assumptions of
        the Niederreiter-Wills \thmref{tube} for almost all $t\in[0,M(z)]$.
        We begin by showing that
        \begin{equation}
            E_{h,t}(z) = A_h(z) \cap G_{h,t}(z) =
            \Phi_h^{-1}(\{y\in S_h\, \colon z \in
            \mathcal{F}_{\hat{X},Y}(\varphi(y,z),y) \}) \cap \{u \in [0,1]^2
            \colon
            f_{z,h}(u) > t\}
        \end{equation}
        is Lebesgue measurable.
        Since $y \mapsto \varphi(y,z)$ \eqnref{dedup} is measurable, the
        discrete normal field is piece-wise constant on finitely many triangles,
        and the oriented half-space normals are defined using continuous
        operations \eqnref{halfspace}, the half spaces defining the shadow
        frustum are measurable, and thus their finite intersection, i.e.\
        the shadow frustum.
        Hence, $A_h(z)$ is measurable as the preimage of a measurable set under
        the Lipschitz continuous function $\Phi_h^{-1}$.
        This concludes the desired measurability statement on $E_{h,t}(z)$ for
        every $t \in [0,M(z)]$.

        Next we show that $b_{h,t}$ satisfies the assumptions.
        By the nonnegativity of measures we have $b_{h,t}(\varepsilon) \geq
        \varepsilon$.
        Moreover, $b_{h,t}$ is nondecreasing since the tubes form an inclusion
        chain and $\lambda_2$ is monotone.
        It remains to show $\lim_{\varepsilon \downarrow 0} b(\varepsilon) = 0$
        for almost all $t\in[0,M(z)]$.
        To this end, we use the measurable function
        $D_{z,\varepsilon,h}$ \eqnref{layer_cake_tube} from
        \lemref{integrated_tube}.
        By the inclusion chain of tubes, we have for all $n \in \N$,
        \begin{equation}
            \lambda_2 (\partial_{[0,1]^2} E_{h,t}(z))
            \leq \lambda_2 ((\partial_{[0,1]^2}
            E_{h,t}(z))_{\frac{1}{n}}^{[0,1]^2})
            \leq D_{z, \frac{1}{n},h}(t),
        \end{equation}
        and thus we have $\lambda_2 (\partial_{[0,1]^2} E_{h,t}(z)) \leq
        \liminf_{n\to\infty} D_{z, \frac{1}{n},h}(t)$.
        Using Fatou's lemma, we obtain
        \begin{align}
            \begin{aligned}
            0 &\leq
            \int_{0}^{M(z)} \liminf_{n\to \infty}
            D_{z, \frac{1}{n},h}(t)
            \Diff{t} \leq
            \liminf_{n\to \infty}
            \int_{0}^{M(z)} D_{z, \frac{1}{n},h}(t)
            \Diff{t}
            \overset{\eqnref{layer_cake_tube}}{\leq} \liminf_{n\to
            \infty}\frac{C_E(z)}{n}
            =0.
            \end{aligned}
        \end{align}
        That is why
        \begin{equation}
            \lambda_2 (\partial_{[0,1]^2} E_{h,t}(z)) = 0
        \end{equation}
        for almost all $t \in [0,M(z)]$.
        By continuity from above of $\lambda_2$, we obtain
        \begin{equation}
            \lim_{n\to\infty} \lambda_2 ((\partial_{[0,1]^2}
            E_{h,t}(z))_{\frac{1}{n}}^{[0,1]^2}) =
            \lambda_2\left(\bigcap_{n\in\N} (\partial_{[0,1]^2}
            E_{h,t}(z))_{\frac{1}{n}}^{[0,1]^2} \right) =
            \lambda_2 (\underbrace{\overline{\partial_{[0,1]^2}
            E_{h,t}(z)}}_{=\partial_{[0,1]^2}
            E_{h,t}(z)}) =
            0
        \end{equation}
        for almost all $t\in[0,M(z)]$.

        The last step to finally invoke the desired estimate is to show
        that $E_{h,t} \in \mathcal{M}_{b_{h,t}}$, cf.\ \eqnref{tube_set}.
        To this end, we observe that $B_\varepsilon$ and $B_{-\varepsilon}$ are
        the outer and inner $\varepsilon$ layers of $B$.
        Hence, it holds
        \begin{equation}
            B_{\varepsilon} \setminus B \subset
            (\partial_{[0,1]^2}B)_{\varepsilon}^{[0,1]^2} \qquad \text{and}
            \qquad
            B \setminus B_{-\varepsilon} \subset
            (\partial_{[0,1]^2}B)_{\varepsilon}^{[0,1]^2},
        \end{equation}
        and therefore
        \begin{equation}
            \lambda_2 (E_{h,t}(z)_{\varepsilon} \setminus E_{h,t}(z)) \leq
            \lambda_2 ( (\partial_{[0,1]^2}E_{h,t}(z))_{\varepsilon}^{[0,1]^2})
            \leq
            b_{h,t}(\varepsilon).
        \end{equation}
        Analogously, it follows $\lambda_2 (E_{h,t}(z) \setminus
        E_{h,t}(z)_{-\varepsilon}) \leq b_{h,t}(\varepsilon)$ and together with
        the measurability of $E_{h,t}(z)$ we have $E_{h,t}(z) \in
        \mathcal{M}_{b_{h,t}}$ for almost all $t\in[0,M(z)]$.\\[1em]
        \textbf{2. Application of Niederreiter-Wills and layer cake}

        By \eqnref{discrepancy_est} of \thmref{tube}, we have for
        $\rho_L \coloneqq 2 \sqrt{2} \sqrt{D_L(P_L)} > 0$,
        \begin{align}
            \begin{aligned}
            \left| L^{-1} N_{P_L}(E_{h,t}(z)) - \lambda_2(E_{h,t}(z))\right|
            &\leq
            4 b_{h,t}(\rho_L) =
            4 \rho_L + 4
            \lambda_2((\partial_{[0,1]^2}E_{h,t}(z))_{\rho_L}^{[0,1]^2})\\
            \overset{\eqnref{layer_cake_tube}}&{\leq}
            4 \rho_L + 4 D_{z,\rho_L,h}(t)
            \eqnlab{nw_bound}
            \end{aligned}
        \end{align}
        for almost all $t\in [0,M(z)]$.
        Now we integrate to exploit the layer cake representation,
        \begin{align}
            \begin{aligned}
            \int_0^{M(z)} &\left| L^{-1} N_{P_L}(E_{h,t}(z)) -
            \lambda_2(E_{h,t}(z))\right| \Diff{t} \\
            &\geq
            \left| L^{-1}\int_0^{M(z)} N_{P_L}(E_{h,t}(z))\Diff{t} -
            \int_0^{M(z)}  \lambda_2(E_{h,t}(z)) \Diff{t} \right|\\
            &=
            \left| L^{-1}\int_0^{M(z)} \sum_{l=1}^L 1_{E_{h,t}(z)}(u_l)
            \Diff{t} -
            \int_0^{M(z)} \int_{[0,1]^2} 1_{E_{h,t}(z)}(u) \Diff{u} \Diff{t}
            \right|\\
            &=
            \left| L^{-1} \sum_{l=1}^L \int_0^{M(z)} 1_{E_{h,t}(z)}(u_l)
            \Diff{t} -
            \int_{[0,1]^2} \int_0^{M(z)} 1_{E_{h,t}(z)}(u) \Diff{t} \Diff{u}
            \right|\\
            &=
            \left| Q_{L,h}(z) - I_h(z) \right|.
            \eqnlab{layer_cake_err}
            \end{aligned}
        \end{align}
        Using \eqnref{nw_bound} and \eqnref{layer_cake_err}, we have
        \begin{align}
            \begin{aligned}
            \left| Q_{L,h}(z) - I_h(z) \right| &\leq
            \int_0^{M(z)} 4 \rho_L + 4 D_{z,\rho_L,h}(t) \Diff{t}
            \overset{\eqnref{layer_cake_tube}}{\leq}
            4(M(z) + C_E(z)) \rho_L\\
            &=
            8 \sqrt{2} (M(z) + C_E(z))\sqrt{D_L(P_L)}
            \overset{\mathrm{(B)}}{\leq}
            \underbrace{16 \sqrt{2} (M(z) + C_E(z))}_{\eqqcolon
            C(z)}\sqrt{D^\ast_L(P_L)},
            \end{aligned}
        \end{align}
        where $\mathrm{(B)}$ uses $D_L(P_L) \leq 4 D_L^\ast (P_L)$, i.e.\
        the relation of the discrepancy for axis-parallel rectangles and
        origin-anchored rectangles.
        This concludes the proof of \thmref{qmc_bound}.
    \end{proof}

    \bibliography{./bibtex/group,./bibtex/ccgo_new}
\end{document}